\documentclass[reprint,aps,prd,nobibnotes,nofootinbib,onecolumn]{revtex4-2} 

\usepackage{amsmath}
\usepackage{amssymb}
\usepackage{graphicx}
\usepackage{fullpage}
\usepackage{physics}
\usepackage{hyperref}
\usepackage{color}
\definecolor{darkblue}{rgb}{0,0,0.5}

\DeclareRobustCommand{\Sec}[1]{Sec.~\ref{sec:#1}}
\DeclareRobustCommand{\Secs}[2]{Secs.~\ref{sec:#1} and \ref{sec:#2}}
\DeclareRobustCommand{\App}[1]{App.~\ref{app:#1}}

\DeclareRobustCommand{\Fig}[1]{Fig.~\ref{fig:#1}}
\DeclareRobustCommand{\Figs}[2]{Figs.~\ref{fig:#1} and \ref{fig:#2}}

\DeclareRobustCommand{\Eq}[1]{Eq.~(\ref{eq:#1})}
\DeclareRobustCommand{\Eqs}[2]{Eqs.~(\ref{eq:#1}) and (\ref{eq:#2})}

\newcommand{\M}{{\cal M}}
\newcommand{\cO}{{\cal O}}

\newcommand{\Var}{\text{Var}\,}

\begin{document}

\title{Positive Smeared Matrix Elements at Next-to-Leading Order}%

\author{Rikab Gambhir}%
\email{gambhirb@ucmail.uc.edu}
\affiliation{Department of Physics, The University of Cincinnati, Cincinnati, OH 45221, USA}

\author{Andrew J.~Larkoski}%
\email{larkoski@aps.org}
\affiliation{American Physical Society, Hauppauge, New York 11788, USA}


\date{\today}%

\begin{abstract}
\noindent Negative and high variance weights pose a challenge for the efficient simulation of particle collider events at higher orders in perturbation theory.
Several methods for reducing or even eliminating negative event weights have been proposed, including resampling techniques that involve summing or ``smearing over'' nearby events on phase space to ensure positivity.
We introduce an event smearing algorithm, based on the recently-introduced Spectral Energy Mover's Distance metric, that exploits the universality of soft and collinear divergences in quantum chromodynamics, explicitly calculating all necessary components for a next-to-leading order event generator.
Our method differs from past proposals which have typically used machine learning algorithms to perform the resampling of the data ensemble, but without directly enforced physics constraints, and our approach can be viewed as the theoretical limit of cell resampling techniques.  
We are able to show that, while the effect of this smearing does introduce small bias in the now-positive event weights, this bias is suppressed by powers of the smearing radius and expected to be comparable to or smaller than the NNLO correction.
We demonstrate this procedure in two- and three-jet events in $e^+e^-$ collisions, and provide first results for its extension to the smearing of events at next-to-next-to-leading order.
\end{abstract}

\maketitle

\tableofcontents

\section{Introduction}

Results in fixed-order perturbative quantum chromodynamics (QCD) have long been automated in fully exclusive event generators through next-to-leading order (NLO) \cite{Frixione:2002ik,Nagy:2003tz,Alioli:2010xd,Alwall:2014hca,Sherpa:2019gpd,Kilian:2007gr}, and current state-of-the-art for an increasing array of processes is automated and publicly available at the next-to-next-to-leading order (NNLO), e.g., Refs.~\cite{Campbell:2019dru,NNLOJET:2025rno}.  
Fully exclusive event generators that dominantly produce particles through the parton shower \cite{Bierlich:2022pfr,Bahr:2008pv,Sherpa:2019gpd}, are now themselves being pushed to high logarithmic precision, to next-to-leading logarithm (NLL) \cite{Dasgupta:2020fwr,Forshaw:2020wrq,Nagy:2020rmk,Herren:2022jej,Preuss:2024vyu} and beyond \cite{vanBeekveld:2024wws}.
These cutting edge theoretical tools have opened up the study of the Standard Model at the TeV scale through the Large Hadron Collider (LHC) at the per-cent level.

Beyond leading order, the application of fixed-order perturbative QCD to collider physics is subtle, owing to the presence of infrared divergences that must be properly and exactly canceled between real and virtual contributions, as well as indefinite-signed contributions due to virtual loop diagrams. 
There exist many solutions to cure these divergences~\cite{Ellis:1980wv,Mangano:1991jk,Frixione:1995ms,Catani:1996jh,Catani:1996vz,Frixione:1997np,Frixione:2002ik,Anastasiou:2003gr,Binoth:2004jv,Gehrmann-DeRidder:2005btv,Catani:2007vq,Czakon:2010td,Boughezal:2011jf,Boughezal:2015dva,Gaunt:2015pea,Cacciari:2015jma,DelDuca:2016ily}, such as subtraction and slicing methods, producing weighted events.
This complicates the use of Monte Carlo (MC) methods to sample events on phase space, as weights can be finite-but-large or negative, and these contributions live on disjoint phase spaces with different multiplicities.
A sample of $N$ events with weights $w_i$ has the statistical power of
\begin{equation}\label{eq:neff}
N_\text{eff} = \frac{\left(\sum_i w_i\right)^2}{\sum_i w_i^2}
\end{equation}
equivalent events of unit weight.
Even if all events had $|w_i| = 1$, the indefinite sign can further reduce the effective statistical power by a factor of:
    \begin{align}
\frac{\langle w\rangle^2}{\langle w^2\rangle} = (1-2f)^2\,,
\end{align}
where $f$ is the fraction of negative unit-weight events.
Even if only a quarter of the events are negative weight, the ensemble size must be increased by a factor of 4.

This negative weight problem has been identified as a major bottleneck to precision fixed-order predictions for LHC physics \cite{HSFPhysicsEventGeneratorWG:2020gxw,Campbell:2022qmc,ATLAS:2021yza,CMS:2022psv}.  
There are now many proposals for reduction of negative weights, e.g., Refs~\cite{Nason:2007vt,Borisyak:2019vbz,Nachman:2020fff,Frederix:2020trv,Andersen:2021mvw,Danziger:2021xvr,Frederix:2023hom,Andersen:2023cku,Andersen:2024mqh,Glazier:2024ogg,Drnevich:2024vfj,CMS:2024jdl,Janssen:2025zke,Shyamsundar:2025nzn,Shyamsundar:2025mfw,vanBeekveld:2025lpz,Palmer:2025jmb,Nachman:2025lid,Gambhir:2025lka,Andersen:2026ppe,Doherty:2026fli,Heimel:2026cxh,Assi:2026mzp}, but not all eliminate negative weights completely.  
Several recent approaches effectively resample distributions once positive and negative weights are generated to ``smear out'' negative weight events, e.g., Refs~\cite{Borisyak:2019vbz,Nachman:2020fff,Andersen:2021mvw,Andersen:2023cku,Andersen:2024mqh,Glazier:2024ogg,Drnevich:2024vfj,CMS:2024jdl,Janssen:2025zke,Shyamsundar:2025nzn,Shyamsundar:2025mfw,Palmer:2025jmb,Nachman:2025lid,Andersen:2026ppe,Doherty:2026fli}, and many of these employ machine learning to efficiently approximate the resulting smeared distribution on phase space.  While these methods show promise, they in general do not exploit any information about the structure of events in perturbative QCD, other than perhaps unitarity, that the total cross section is positive, and as such typically have unquantifiable theoretical uncertainties.  This lack of known physics encoded in these methods can result in inefficient sampling across ensembles of distinct event classes, and a breakdown of the smearing near phase space boundaries, where soft and collinear singularities dominate.
By contrast, the sources of both divergences and negative weights in QCD are well-known and are in many cases intimately related to one another.  
Additionally, infrared divergences are universal and process independent, and so can in principle be calculated once and for all and applied to any imaginable process.
Finite contributions in the infrared regions of phase space are process-dependent, but can be calculated once per process and applied to evaluate the distribution of any observable.

In this paper, we introduce a method to render fixed-order event weights positive by \emph{smearing} phase space with a resolution variable $d$, which is an infrared and collinear (IRC) safe metric, \emph{before any event is generated}.
Specifically, we use the Spectral Energy Mover's Distance (SEMD) \cite{Larkoski:2023qnv,Gambhir:2024ndc} because of its particularly simple form that enables exact analytic cancellation of divergences. 
Every real emission configuration that lies within a metric distance $d$ of the lower-multiplicity phase space is projected down to the nearest lower-multiplicity point, and it is integrated there together with the virtual contribution into a smeared divergence-free NLO matrix element. 
The opposite signs of these contributions will tend to cancel, drastically lowering the naive weight variance in \Eq{neff} relative to sampling the real and virtual contributions separately, and moreover, beyond a calculable critical radius $d_{\rm crit}$, this matrix element is expected to always be positive.
For small $d$, the real emission matrix elements factorize into universal soft and collinear pieces, and thus, the singular terms in $d$ of the smeared matrix elements are universal, with only non-singular terms requiring process-specific calculations.
This smearing induces only a small and quantifiable $\mathcal{O}(d^2/Q^2\,\log d^2/Q^2)$ bias in cross sections.
We calculate this for $e^+ e^- \to $ hadrons for 2 and 3 jets at NLO in the massless limit, and provide a Monte Carlo framework for these smeared matrix elements.

Our smearing is a phase space slicing with the metric distance to a lower multiplicity as the slicing variable.
%
%
It differs in two ways from other slicing methods used in fixed-order calculations, such as the transverse momentum of the color-singlet system~\cite{Catani:2007vq} or $N$-jettiness~\cite{Boughezal:2015dva,Gaunt:2015pea} methods.
First, the radius is not taken as small as possible, but rather is a parameter, that can be large enough that all weights are positive.
Second, each unresolved configuration is placed at its projection in the same metric that defines the slicing, so that it is moved by exactly its distance $d_{\min} < d$, which bounds the bias of an observable; in this the construction is close in spirit to projection-to-Born~\cite{Cacciari:2015jma}.

Our construction can be viewed as the limit of a cell resampler.
A cell resampler~\cite{Andersen:2021mvw,Andersen:2023cku,Andersen:2024mqh,Andersen:2026ppe,Doherty:2026fli} starts from a sample of weighted events and draws a ``cell'' surrounding negative weight events, including its nearest-neighbor events as measured by some ``metric'', which may not necessarily be a geometric metric.
The cells grow in size until the entire cell weight is non-negative, and then the weights are averaged or ``smeared'' over, eliminating the negative weights at the cost of a small cell-sized bias.
As the number of events in the sample grows, the cells shrink to the smallest neighborhood over which the cross section is non-negative, and the sum of weights approaches the integral over smeared matrix elements.
Our construction performs this smearing exactly at the matrix-element level with a genuine IRC-safe metric before any events are actually sampled.
There is no need for any learning or parameter estimation, allowing us to calculate properties such as the critical radius, bias estimates, and sample variance estimates in QCD. 

The rest of this paper is organized as follows.
\Sec{smearing} defines the smeared cross section at NLO and discusses its impact on generic observables and cross sections, with possible extensions to NNLO discussed.
\Sec{SEMD} computes the collinear and soft limits of the SEMD, from which \Sec{unresme} computes the smeared matrix elements in generality for $e^+e^- \to $ hadrons in specific limits.
\Sec{generator} applies the smeared matrix element to build a proof-of-concept Monte Carlo generator for the efficient sampling of $e^+e^- \to 2$ jet and 3 jet events at NLO, from which we compute smeared cross sections and distributions of a variety of observables.
\Sec{nnlo} gives first results for the smearing of two-jet events at NNLO, and we conclude in \Sec{conclusions}.  
Appendices collect explicit calculations, algorithms for phase space sampling, and expressions for all of the matrix elements we use in this paper.

\section{Smeared Matrix Elements}\label{sec:smearing}

We first define the smeared cross section at NLO for a generic IRC safe event metric and establish its salient properties. 
We then show how it can be extended to NNLO, and finally explain why a metric is a suitable choice for a resolution variable.

\subsection{Generic Smearing at NLO}

A fixed order prediction at next-to-leading order for a process with $n$ partons at Born level is the sum of two pieces of different phase space dimension: the leading order (LO) $n$-particle phase space, which we denote as $\Pi_0$, and the NLO emission $(n+1)$-particle phase space, which we denote $\Pi_1$.
The differential distribution for the cross section is then given by:
\begin{align}
    d\sigma^{\rm (NLO)} &= d\Pi_0 \left[\left|{\cal M}_\text{B}(\Pi_0)\right|^2 + 2\,\Re\left(
{\cal M}_\text{B}(\Pi_0) {\cal M}_\text{V}(\Pi_0)^*
\right) \right] + d\Pi_1 \left[\left|{\cal M}_\text{R}(\Pi_1)\right|^2\right].\label{eq:NLO}
\end{align}
Here, the subscript B denotes the Born amplitude, and each R or V in a subscript denotes one real emission or one virtual loop, respectively. The perturbative order of any given term is $\alpha_s^{\#V + \frac{1}{2}\#R}$, counting how many real emissions or virtual loops are present in the amplitudes, beyond the Born configuration.
$|{\cal M}_\text{B}(\Pi_0)|^2$ is the LO squared matrix element.  This is non-negative everywhere on LO phase space $\Pi_0$.
$2\,\Re(
{\cal M}_\text{B}(\Pi_0) {\cal M}_\text{V}(\Pi_0)^*) $ is the virtual contribution to the NLO matrix element.  This does not have a definite sign on $\Pi_0$, and is in general divergent on all of $\Pi_0$.
Finally, $\left|{\cal M}_\text{R}(\Pi_1)\right|^2$ is the real contribution to the NLO matrix element, which is non-negative on all NLO phase space $\Pi_1$ and divergent in the threshold (IRC) region of phase space.

If the matrix elements in square brackets in \Eq{NLO} are interpreted as weights for $n$- and $(n+1)$-parton phase space points in a Monte Carlo generator, each must first be made finite, by a method like subtraction or slicing.  The resulting finite weights have indefinite sign at generic phase space points, and potentially large, or even infinite, variance. This severely limits statistical power per unit compute time for downstream tasks. 
To alleviate these issues, we propose to reorganize \Eq{NLO} into a \emph{smeared cross section}, using an IRC safe event metric $d(\cdot, \cdot)$.
First, for each phase space point in $\Pi_1$, we define its projection onto $\Pi_0$ and the distance to said projection using the metric:
\begin{align}\label{eq:projection}
&\Pi_0^{\min}(\Pi_1) \equiv \underset{\Pi_0}{\text{arg}\min}\; d(\Pi_1,\Pi_0)\,,
&d_{\min}(\Pi_1) \equiv d\left(\Pi_1,\Pi_0^{\min}(\Pi_1)\right)\,.
\end{align}
A real emission event is \emph{unresolved} if for some chosen smearing radius $d$, we have $d_{\min} < d$, and \emph{resolved} otherwise.\footnote{We will commit notation abuse and use the symbol $d$ for both the smearing radius (a number) and the metric function $d(\cdot,\cdot)$ that returns said number.}

With these ingredients, we define the \emph{smeared differential cross section} for a smearing radius $d$:
\begin{align}
    d\sigma(d)^{\rm NLO} = \underbrace{d\Pi_0 \left[\left|{\cal M}_0(\Pi_0|d)\right|^2\right]}_{\text{``Unresolved''}} + \underbrace{d\Pi_1 \left[\left|{\cal M}_1(\Pi_1|d)\right|^2\right]}_{\text{``Resolved''}} \,,
    \label{eq:NLOsmear}
\end{align}
which consists of \emph{unresolved} and \emph{resolved} pieces:
\begin{align}\label{eq:nlosmear2}
\left|{\cal M}_0(\Pi_0|d)\right|^2&\equiv\left|{\cal M}_\text{B}(\Pi_0)\right|^2+2\,\Re\left(
{\cal M}_\text{B}(\Pi_0) {\cal M}_\text{V}(\Pi_0)^*
\right) +\int \frac{d\Pi_1}{d\Pi_0}\, \left|{\cal M}_\text{R}(\Pi_1)\right|^2\,\Theta\left(d-d_{\min}(\Pi_1)\right)\,,\\
\left|{\cal M}_1(\Pi_1|d)\right|^2&\equiv\left|{\cal M}_\text{R}(\Pi_1)\right|^2\,\Theta\left(d_{\min}(\Pi_1)-d\right)\,.\nonumber
\end{align}
The relative phase space $\frac{d\Pi_1}{d\Pi_0}$ refers to the measure of all events in $\Pi_1$ that are projected down to $\Pi_0$. More precisely, for any test function $F$ on $\Pi_1$:
\begin{align}
    \int \frac{d\Pi_1}{d\Pi_0}\, F(\Pi_1) \equiv \int d\Pi_1 \, \delta(\Pi_0 - \Pi_0^{\min}(\Pi_1))\, F(\Pi_1),  
\end{align}
where $\delta$ is the Dirac distribution on $n$-particle phase space.
In this paper, we will take $d$ to be the SEMD, which we will explore in more depth in \Sec{SEMD}, but in this section much of our discussion will be largely agnostic to the choice of IRC safe metric.

\begin{figure}
    \centering
    \includegraphics[width=0.5\linewidth]{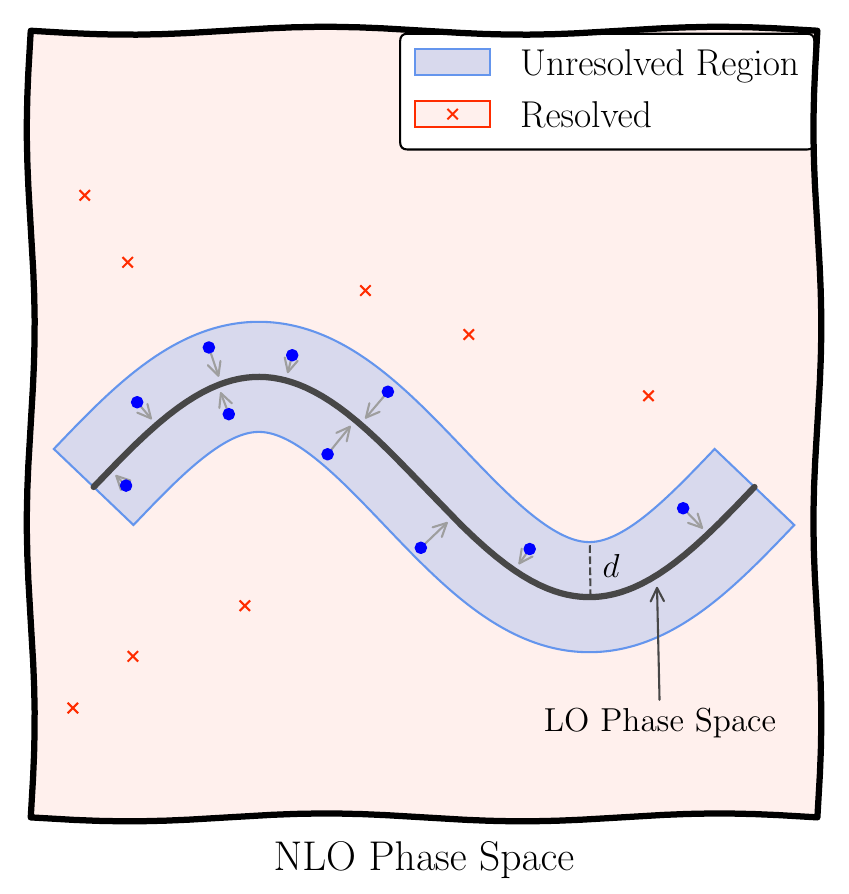}
    \caption{An illustration of the split between resolved and unresolved events following \Eqs{NLOsmear}{nlosmear2}. The LO phase space (gray curved line) is a submanifold of the NLO phase space (large red slab), representing the emission of an additional parton. Real emission events are considered unresolved (blue points) if they are within a metric distance $d$ of the LO phase space, represented by the blue band. Otherwise, they are resolved (red crosses). The small arrows represent the projection of unresolved events onto the LO phase space.}
    \label{fig:schematic}
\end{figure}

In \Eq{NLOsmear}, we have re-organized the NLO calculation into these unresolved and resolved pieces.
This is schematically represented in \Fig{schematic}.
The  divergent matrix elements of the unresolved real emissions can then cancel the divergent matrix elements of the virtual diagram, as one complete single ``smeared'' matrix element for $\Pi_0$.
Now, both the $\Pi_0$ and $\Pi_1$ pieces are individually finite (growing, at worst, with logarithms of $d$), and moreover, the smearing radius $d$ can be chosen such that the unresolved piece is always positive.
At sufficiently large $d$, the variance of the matrix elements (and therefore the corresponding Monte Carlo weights) are highly reduced.
Note that the smearing radius choice is itself allowed to depend on the Born-level phase space point, $\Pi_0$. 
This is a viable choice 
but we will show in \Sec{unresme} that there exists a natural process-dependent choice for the smearing radius, $d_{\rm crit}$, at which the unresolved piece becomes non-negative.

\subsection{Smeared Observables and Sample Variances}\label{sec:sample_variance}

Every real emission is either unresolved or resolved, and so the smeared matrix elements satisfy the total cross section sum rule:
\begin{align}\label{eq:sum_rule}
\sigma_0(d) = \int d\Pi_0\,\left|{\cal M}_0(\Pi_0|d)\right|^2\,,\qquad
\sigma_1(d) = \int d\Pi_1\,\left|{\cal M}_1(\Pi_1|d)\right|^2\,,\qquad
\sigma_0(d) + \sigma_1(d) = \sigma_\text{NLO}\,,
\end{align}
where $\sigma_\text{NLO}$ is the total cross section through next-to-leading order.
This remains exact for any choice of $d$, unless approximations are made in the calculation of $\sigma_0(d)$, as we will do in \Sec{unresme}.

Differential distributions of IRC safe observables do have non-trivial dependence on the smearing radius $d$ because some former $n+1$ parton events are treated as $n$ parton events, and $n$ parton events have a slightly modified matrix element.
We may quantify this by integrating \Eq{NLOsmear} against an IRC safe observable $\mathcal{O}$:\footnote{Note that moments also include arbitrary histogram bins.}
\begin{align}\label{eq:observable}
 \expval{\cal O}_d = \expval{\cal O}_\text{NLO} + \int d\Pi_1\,\left|{\cal M}_\text{R}(\Pi_1)\right|^2\,\Theta\left(d - d_{\min}(\Pi_1)\right)\left[{\cal O}\left(\Pi_0^{\min}(\Pi_1)\right) - {\cal O}(\Pi_1)\right]\,.
\end{align}
$\expval{\cal O}_d$ is the expectation value of the observable on smeared phase space, while $\expval{\cal O}_\text{NLO}$ is its exact expectation value through NLO.
The integral term is the cost of projecting unresolved events from $\Pi_1$ down to $\Pi_0$ --- it vanishes for $\mathcal{O} = 1$, the total cross section, as it does not care about which phase space any event lives on.
We make no claims about the calculability of non-IRC safe observables; they cannot be computed in fixed-order perturbation theory anyway, and at the minimum the smearing procedure explicitly does severe violence to multiplicity.

\Eqs{NLOsmear}{nlosmear2} suggest a strategy for building an NLO event generator with smearing, by assigning weights to $\Pi_0$ and $\Pi_1$ phase space points according to the matrix elements in \Eq{nlosmear2}.
The resolved $\Pi_1$ part is easy: one only needs the tree-level matrix elements  $|{\cal M}_\text{R}(\Pi_1)|^2$ for $n+1$ partons, which are readily available, and a computationally efficient way of computing $d_{\rm min}$ to check if the $\Pi_1$ is resolved.
The unresolved matrix element,  $\left|{\cal M}_0(\Pi_0|d)\right|^2$ is more nontrivial, as it involves the separately divergent virtual and unresolved real emissions.
However, this can be computed analytically for various processes, and can be approximated in the soft and collinear limits as $d \to 0$.
We perform these calculations in \Sec{unresme}.
With this, weighted $n$ and $n+1$ parton events can be produced via Monte Carlo, and then unweighted for a fixed choice of the smearing radius $d$.

A simple Monte Carlo event generator may be built by sampling $N_0$ $n$-parton events from a normalized density $p_0(\Pi_0)$, and $N_1$ $n+1$-parton events from a normalized density $p_1(\Pi_1)$, for a total of $N = N_0 + N_1$ events.
These normalized densities can be any phase space sampler, such as RAMBO \cite{Kleiss:1985gy} --- we discuss phase space samplers in more detail in \App{phase_space}.
Then, each point is assigned a weight $w$:
\begin{align}\label{eq:weights}
    &w_0 \equiv \frac{\left|{\cal M}_0(\Pi_{0}|d)\right|^2}{p_0(\Pi_0)}\,, &w_1 \equiv \frac{\left|{\cal M}_1(\Pi_{1}|d)\right|^2}{p_1(\Pi_1)}\,,
\end{align}
respectively, to produce a sample of weighted events.
From here, observables may be calculated over the entire sample, or the events may be unweighted by any standard unweighting procedure, such as vetoing.

We will be interested in studying how well observables can be estimated with smeared matrix elements, by quantifying the sample variance of estimated observables for a fixed sample size $N$.
Let $\hat{\expval{\cO}}_d$ denote the Monte Carlo estimator for the observable $\expval{\cO}_d$, calculated as:
\begin{align}
    \hat{\expval{\cal{O}}}_d \equiv \frac{1}{N_0}\sum_{i = 1}^{N_0} w_{0,i} \,{\cal{O}}(\Pi_{0,i}) +  \frac{1}{N_1}\sum_{i = 1}^{N_1} w_{1,i} \,{\cal{O}}(\Pi_{1,i})\,.
\end{align}
This is an unbiased estimator of $\expval{\cO}_d$, meaning that  $\hat{\expval{\cO}}_d \to \expval{\cO}_d$ on average.
There is still a residual bias in estimating $\expval{\cO}_{\rm NLO}$, as in \Eq{observable}, but this vanishes as $d \to 0$.
We denote the two terms of this sum (the observable evaluated on a single multiplicity slice) $\hat{\expval{\cO}}_0$ and $\hat{\expval{\cO}}_1$, which are estimators for the true ${\expval{\cO}}_{0, d}$ and ${\expval{\cO}}_{1,d}$.

The variance of this estimator is:\footnote{The variance of the estimator should not be confused with the variance of the observable itself.}
\begin{align}\label{eq:variance}
\text{Var}\,\widehat{\expval{\cal O}}_d &= \frac{1}{N_0}\left[\int d\Pi_0\,\frac{\left|\M_0(\Pi_0|d)\right|^4}{p_0(\Pi_0)}\,{\cal O}(\Pi_0)^2 - \expval{\cal O}_{0,d}^2\right] + \frac{1}{N_1}\left[\int d\Pi_1\,\frac{\left|\M_1(\Pi_1|d)\right|^4}{p_1(\Pi_1)}\,{\cal O}(\Pi_1)^2 - \expval{\cal O}_{1,d}^2\right] \\
&= \frac{1}{N_0}\Var_{p_0}[w_0 \cO] + \frac{1}{N_1}\Var_{p_1}[w_1\cO]\nonumber\,.
\end{align}
We will name these two terms $\Var_0^\cO$ and $\Var_1^\cO$, respectively.
The smearing radius enters \Eq{variance} only through the matrix elements.
Our ultimate goal (and indeed, the goal of any good Monte Carlo generator) is to minimize this sample variance.

We will find it useful to define the \emph{signed} unresolved cross sections:
\begin{align}
    \sigma_\pm(d) \equiv \int d\Pi_0\,\max\left[0,\,\pm\left|\M_0(\Pi_0|d)\right|^2\right].
\end{align}
Here, $\sigma_+(d)$ is the positive-only part of the unresolved term, and $\sigma_-(d)$ is the negative-only part, such that $\sigma_0(d) = \sigma_+(d) - \sigma_-(d)$.
Because the unresolved weight is monotonic in $d$, $\sigma_-(d)$ falls with $d$ and  $\sigma_+(d)$ increases with $d$.
In the case where there exists a $d_{\rm crit}$ at which all weights are positive, $\sigma_-(d)$ is always zero for $d \geq d_{\rm crit}$.

Suppose, for simplicity, we had access to a perfect phase space sampler (equivalently, any method of producing unweighted events), with densities:
\begin{align}\label{eq:densities}
p_0(\Pi_0) = \frac{\big|\left|\M_0(\Pi_0|d)\right|^2\big|}{\sigma_+(d)+\sigma_-(d)}\,,\qquad p_1(\Pi_1) = \frac{\left|\M_1(\Pi_1|d)\right|^2}{\sigma_1(d)}\,,
\end{align}
in which every $n$-parton weight is $w_0 = \pm\left[\sigma_+(d)+\sigma_-(d)\right]$ and every $(n+1)$-parton weight is $ w_1 = \sigma_1(d)$.
Note the absolute value on the unresolved matrix element.
For any observable, the total sample variance is then given by:
\begin{align}
\label{eq:variance_separate}
\text{Var}\,\widehat{\expval{\cal O}}_d = \frac{1}{N_0}\left\{\left[\sigma_+(d)+\sigma_-(d)\right]\int d\Pi_0\,\big|\left|\M_0(\Pi_0|d)\right|^2\big|\,{\cal O}(\Pi_0)^2 - \expval{\cal O}_{0,d}^2\right\} + \frac{1}{N_1}\left\{\sigma_1(d)\expval{{\cal O}^2}_{1,d} - \expval{\cal O}_{1,d}^2\right\}\,.
\end{align}

As an example, we choose $\cO = 1$, for which $\expval{\cO}_d$ is the smeared total cross section $\hat\sigma(d)$ with estimator $\hat{\sigma}(d)$.
The variance of our estimator is:
\begin{align}\label{eq:variance_cross_section}
    \Var\, \hat{\sigma}(d) &= \frac{4\sigma_+(d)\sigma_-(d)}{N_0}
\end{align}
Here, we have made use of the fact that $\sigma_0(d) = \sigma_+(d) - \sigma_-(d)$ to simplify \Eq{variance_separate}.
With a perfect phase space sampler, the sample variance of the cross section is dominated by an irreducible ``sign term'' that only turns on if some matrix elements are negative.
Above $d_{\rm crit}$, the cross section is perfectly estimated --- this should not be surprising, as for a perfect sampler, each event already carries the total cross section as its weight. 
Below $d_{\rm crit}$, $\sigma_-(d)$ is nonzero and thus variance accrues.

Of course, imperfect phase space samplers will add to this variance, and one must use the full \Eq{variance} to account for this:
\begin{align}
    \Var\, \hat{\sigma}(d) = \frac{1}{N_0}\Var[w_0] + \frac{1}{N_1}\Var[w_1].
\end{align}
This variance is minimized when $N_0$ and $N_1$ are chosen in the ratio:
\begin{align}\label{eq:variance_split}
    \frac{N_0}{N_1} = \sqrt{\frac{\Var[w_0]}{\Var[w_1]}}.
\end{align}

It is useful to repackage this information into a single scalar summary, $N_{\rm eff}$, defined in \Eq{neff}.
This describes the number of unweighted events that would achieve the same variance on $\hat{\sigma}(d)$.
We can calculate (for any phase space samplers $p_0$ and $p_1$):
\begin{align}\label{eq:neff_def}
    \frac{N}{N_{\rm eff}} &= 1 + \frac{N \,\Var\hat{\sigma}(d)}{\sigma(d)^2} = 1 + \frac{\left(\sqrt{\Var[w_0]} + \sqrt{\Var[w_1]}\right)^2}{\sigma(d)^2}\,.
\end{align}

As an aside, we make the choice to sample \emph{exactly} $N_0$ events from $\Pi_0$ and $N_1$ events from $\Pi_1$ (stratified sampling), rather than each of $N$ events having a probability $\frac{N_0}{N}$ to be picked from $\Pi_0$ and probability $\frac{N_1}{N}$ to be picked from $\Pi_1$ (single stream sampling).
For any samplers $p_0$ and $p_1$, single stream sampling adds the binomial fluctuation of the number of events in each phase space to \Eq{variance},
\begin{align}\label{eq:variance_binomial}
\text{Var}_\text{single}\,\hat\sigma(d) - \text{Var}_\text{strat}\,\hat\sigma(d) = \frac{\left[N_1\sigma_0(d)-N_0\sigma_1(d)\right]^2}{N\,N_0\,N_1} \geq 0\,,
\end{align}
which vanishes only when an $n$-parton and an $(n+1)$-parton event have the same mean weight, $\sigma_0(d)/N_0 = \sigma_1(d)/N_1$, and never when $\sigma_0(d) < 0$.
The advantage of single-stream sampling is that when generating \emph{unweighted} events through an accept-reject algorithm where one desires to generate $N'$ unweighted events, the number of events generated $N$ is unknown in advance.
For simplicity, we use the stratified sampler for all results shown in this paper, though qualitatively similar results hold for the single stream sampler and it is trivial to switch between them.

\subsection{Generic Smearing at NNLO}\label{sec:nnlo_smearing}

A major upside of using event metrics is that they easily generalize to arbitrary parton counts, making the extension to NNLO simple.
At NNLO, the differential cross section is the sum of $n$, $n+1$, and $n+2$ parton contributions with terms to $\alpha_s^2$ beyond leading order:
\begin{align}
    d\sigma^{(\text{NNLO})} &= d\Pi_0\left[\left|{\cal M}_\text{B}(\Pi_0)\right|^2+2\,\Re\left(
{\cal M}_\text{B}(\Pi_0) {\cal M}_\text{V}(\Pi_0)^*
\right) + \left|{\cal M}_\text{V}(\Pi_0)\right|^2 +2\,\Re\left(
{\cal M}_\text{B}(\Pi_0) {\cal M}_\text{VV}(\Pi_0)^*
\right)\right]  \\
    &\,+ d\Pi_1\left[\left|{\cal M}_\text{R}(\Pi_1)\right|^2+2\,\Re\left(
{\cal M}_\text{R}(\Pi_1) {\cal M}_\text{RV}(\Pi_1)^*
\right)\right]\nonumber \\
        &\,+ d\Pi_2\left[\left|{\cal M}_\text{RR}(\Pi_2)\right|^2\right]\,.\nonumber
\end{align}
As before, subscripts denote real/virtual structure (i.e., ``VV'' means the two-loop virtual diagrams).

\begin{figure}
    \centering
    \includegraphics[width=0.49\linewidth]{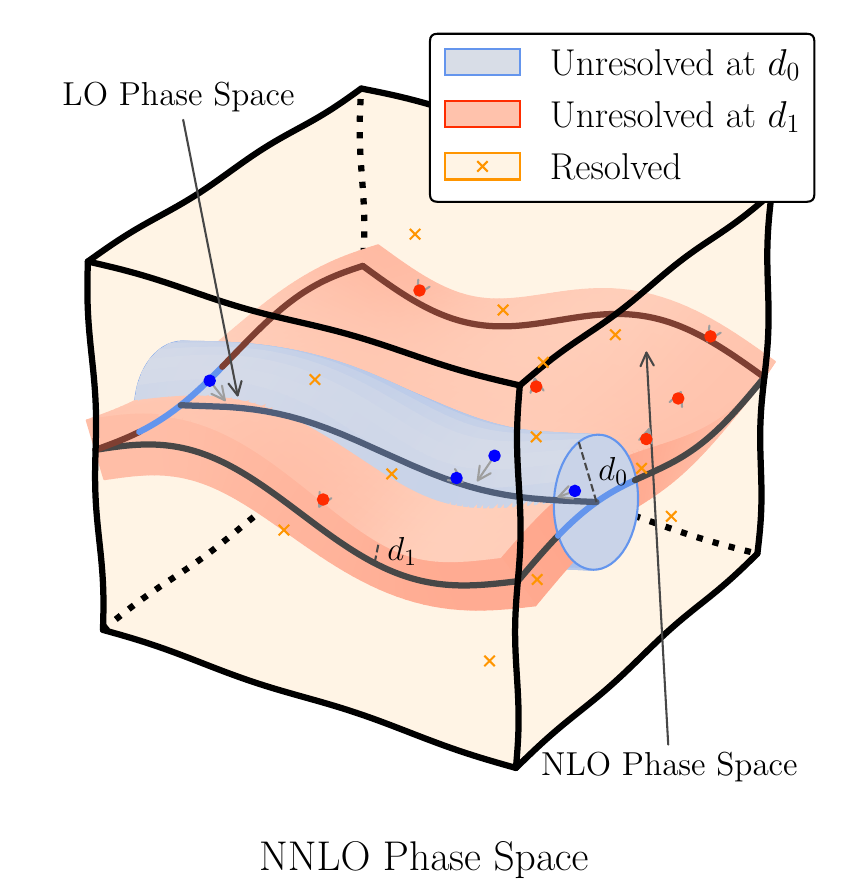}
     \includegraphics[width=0.45\linewidth]{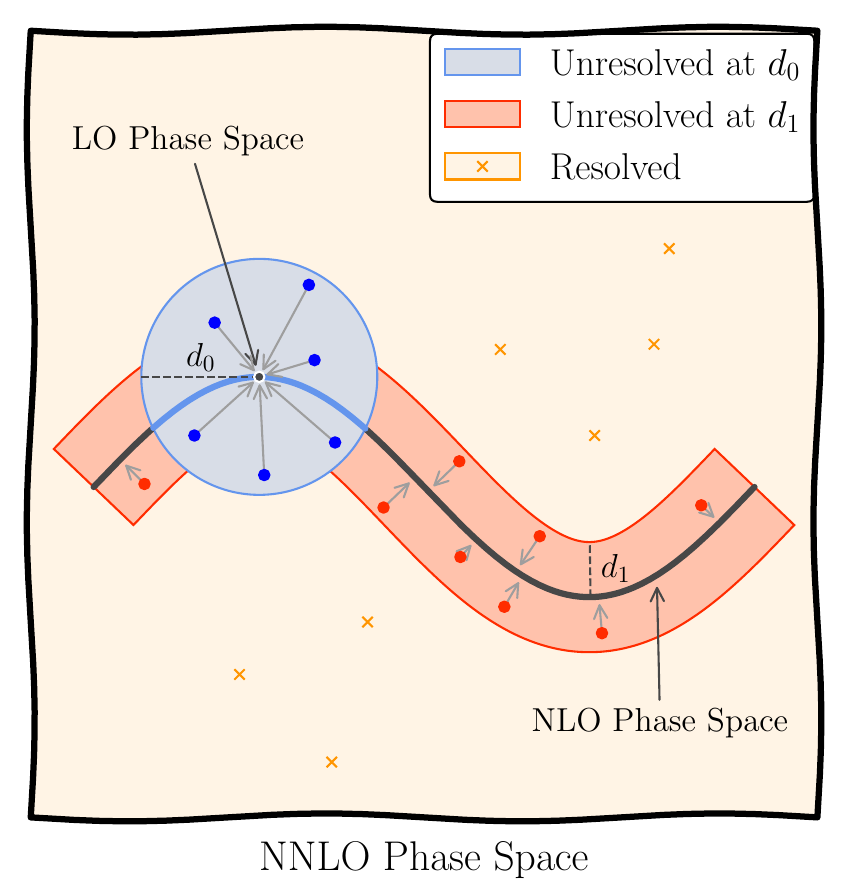}
    \caption{Illustrations of the split between events resolved to $\Pi_2$ (yellow), partially resolved to $\Pi_1$ (red), and completely unresolved on $\Pi_0$ (blue) to NNLO, analogous to the NLO split of \Fig{schematic}. These three manifolds are nested: $\Pi_1$ is drawn as a two-dimensional slab inside $\Pi_2$, and $\Pi_0$ is drawn as a line within $\Pi_1$, with the colored thicknesses representing the resolution distances $d_1$ and $d_0$ respectively. Note that the NLO \Fig{schematic} corresponds to looking at the red  slab from the top. The right figure is a lower-dimensional projection of the cube, as viewed from the right side. }
    \label{fig:schematic_nnlo}
\end{figure}

We may define smeared matrix elements to cure divergences and negative weights analogously to the NLO case in \Eq{NLOsmear}.
However, unlike the NLO case, which had a single distance scale $d$ characterizing the scale at which real emissions are unresolved, we now need two scales $d_0$ and $d_1$: the former characterizing when no emissions can be resolved, and the latter characterizing when at most 1 emission can be resolved:
\begin{align}
    d\sigma_{d_0,d_1}^{\rm NNLO} = \underbrace{d\Pi_0 \left[\left|{\cal M}_0(\Pi_0|d_0)\right|^2\right]}_{\text{``Unresolved''}} + \underbrace{d\Pi_1 \left[\left|{\cal M}_1(\Pi_1|d_0,d_1)\right|^2\right]}_{\text{``Resolved at $d_0$''}} + \underbrace{d\Pi_2 \left[\left|{\cal M}_2(\Pi_2|d_0,d_1)\right|^2\right]}_{\text{``Resolved at $d_0$ and $d_1$''}}, \label{eq:NNLOsmear}
\end{align}
with
\begin{align}
\left|{\cal M}_0(\Pi_0|d_0)\right|^2&\equiv\left|{\cal M}_\text{B}(\Pi_0)\right|^2+2\,\Re\left({\cal M}_\text{B}(\Pi_0) {\cal M}_\text{V}(\Pi_0)^*\right) + \left|{\cal M}_\text{V}(\Pi_0)\right|^2 +2\,\Re\left({\cal M}_\text{B}(\Pi_0) {\cal M}_\text{VV}(\Pi_0)^*\right)\nonumber\\
&\hspace{1cm}+\int \frac{d\Pi_1}{d\Pi_0}\left[\left|{\cal M}_\text{R}(\Pi_1)\right|^2+2\,\Re\left({\cal M}_\text{R}(\Pi_1) {\cal M}_\text{RV}(\Pi_1)^*\right)\right]\Theta\left(d_0-d_{0,\min}(\Pi_1)\right)\nonumber\\
&\hspace{1cm}+\int \frac{d\Pi_2}{d\Pi_0}\left|{\cal M}_\text{RR}(\Pi_2)\right|^2\,\Theta\left(d_0-d_{0,\min}(\Pi_2)\right)\,,\nonumber\\
\left|{\cal M}_1(\Pi_1|d_0,d_1)\right|^2&\equiv\left[\left|{\cal M}_\text{R}(\Pi_1)\right|^2+2\,\Re\left({\cal M}_\text{R}(\Pi_1) {\cal M}_\text{RV}(\Pi_1)^*\right)\right]\Theta\left(d_{0,\min}(\Pi_1)-d_0\right)\nonumber\\
&\hspace{1cm}+\int \frac{d\Pi_2}{d\Pi_1}\left|{\cal M}_\text{RR}(\Pi_2)\right|^2\,\Theta\left(d_{0,\min}(\Pi_2)-d_0\right)\Theta\left(d_1-d_{1,\min}(\Pi_2)\right)\,,\nonumber\\
\left|{\cal M}_2(\Pi_2|d_0,d_1)\right|^2&\equiv\left|{\cal M}_\text{RR}(\Pi_2)\right|^2\,\Theta\left(d_{0,\min}(\Pi_2)-d_0\right)\Theta\left(d_{1,\min}(\Pi_2)-d_1\right)\,,\label{eq:nnlosmear2}
\end{align}
where $d_{0,\min}(\Pi)$ and $d_{1,\min}(\Pi)$ are the SEMDs from $\Pi$ to the closest point of LO phase space $\Pi_0$ and of NLO phase space $\Pi_1$.
The relative phase spaces $\frac{d\Pi_2}{d\Pi_0}$ and $\frac{d\Pi_2}{d\Pi_1}$ collect the emissions by their projections onto $\Pi_0$ and onto $\Pi_1$, as in \Eq{nlosmear2}.
There are now different ``levels'' of resolution, based on what manifold an event is closest to.
This is schematically represented in \Fig{schematic_nnlo}.
As at NLO, every real emission falls in exactly one of the three pieces, for any $d_0$ and $d_1$: a single emission is unresolved if $d_{0,\min}(\Pi_1) < d_0$, and a double emission is unresolved if $d_{0,\min}(\Pi_2) < d_0$, single-resolved at $d_0$ only if $d_{0,\min}(\Pi_2) > d_0$ but $d_{1,\min}(\Pi_2) < d_1$, and fully resolved otherwise.

\subsection{Why a metric at all?}

Many slicing schemes rely on separating emissions using an IRC safe observable, such as $p_T^2$, the squared transverse momentum of the color-singlet system~\cite{Catani:2007vq}, $N$-jettiness~\cite{Boughezal:2015dva,Gaunt:2015pea}, or, in $e^+e^-$ annihilation, a jet resolution parameter~\cite{JADE:1986kta,JADE:1988xlj,Giele:1991vf}.
Why use a metric, or in particular the SEMD, over any of these simpler choices?

First, a proper IRC safe metric can make it easier to place bounds on the error induced while calculating observables.
In \Eq{observable}, the error at NLO is directly related to the difference between $\mathcal{O}$ at $\Pi_1$ and $\mathcal{O}$ at the corresponding projected phase space point, $\Pi_0^{\min}(\Pi_1)$.
If the observable is \emph{Lipschitz} (or more generally, H\"older continuous for some power $\beta$), then this difference is bounded by the metric by the definition of Lipschitz (H\"older) continuity:
\begin{align}
    |\mathcal{O}(\Pi) - \mathcal{O}(\Pi')|^\beta \leq K d(\Pi, \Pi')\,,\label{eq:lipschitz}
\end{align}
for some constant $K>0$.
Many common observables are Lipschitz --- indeed, many IRC safe observables can themselves already be written as metric projections \cite{Komiske:2020qhg, Ba:2023hix}.
The bracketed term in \Eq{observable} is thus simply bounded by $K d_{\min} (\Pi_1)$, giving us the bound:
\begin{align}\label{eq:observable_bound}
\left|\expval{\cal O}_d - \expval{\cal O}_\text{NLO}\right| \leq K^{1/\beta}\int d\Pi_1\left|{\cal M}_\text{R}(\Pi_1)\right|^2\Theta\left(d-d_{\min}(\Pi_1)\right)d_{\min}^{1/\beta}(\Pi_1)\,.
\end{align}
The right hand side is simply the matrix-element-weighted-average projected distance (in the right units) of unresolved events (the cost of transporting their cross section onto $\Pi_0$), and does not depend on the observable, only the process.
There is no analogue to \Eq{lipschitz} if $d$ is not a metric, but instead some other IRC safe observable.
That is to say, a metric is the most ``discerning'' measure of how far apart two phase space points can be, and thus is useful for providing an upper limit to how much violence smearing can wreak on an observable.\footnote{Not all observables are H\"older continuous. Observables like integrated jet rates are defined by whether or not an individual event passes a cut, which is not continuous.}

Second, a metric also satisfies the triangle inequality, and this can help in potential extensions to NNLO with multiple emissions.
For any double emission and any $\Pi_1$, the triangle inequality enforces
\begin{align}
\left|d_{0,\min}(\Pi_2) - d_{0,\min}(\Pi_1)\right| \leq d(\Pi_2,\Pi_1)\,,
\end{align} and every double emission collected at $\Pi_1$ in \Eq{nnlosmear2} lies within $d_1$ of it.
Therefore $\left|{\cal M}_1(\Pi_1|d_0,d_1)\right|^2$ vanishes for $d_{0,\min}(\Pi_1) < d_0 - d_1$, a neighborhood of $\Pi_0$ that exists because $d_1 < d_0$, while for $d_{0,\min}(\Pi_1) > d_0 + d_1$ it is the NLO smeared matrix element of the $(n+1)$-parton process at radius $d_1$, in which the poles of ${\cal M}_\text{RV}$ cancel against the double emissions within $d_1$ as at NLO.
The two radii of \Sec{nnlo_smearing} thus interact only in the shell $\left|d_{0,\min}(\Pi_1) - d_0\right| < d_1$.
A resolution variable that is not a metric has no triangle inequality, and gives no such control over how the two thresholds interact.

\section{The Spectral Energy Mover's Distance And Its Limits}\label{sec:SEMD}

What metric $d$ should we use for smearing?
We choose the Spectral Energy Mover's Distance (SEMD), introduced in Refs.~\cite{Larkoski:2023qnv,Gambhir:2024ndc}. 
The SEMD is (almost always)\footnote{Except in a measure-zero case of degeneracies, where select pairs of distinct events can be zero distance apart, see Refs.~\cite{Larkoski:2023qnv,Gambhir:2024ndc} for details.} an IRC safe metric between events $\Pi$ and $\Pi'$, and is also invariant to isometries.
Notably, unlike the ordinary Energy Mover's Distance (EMD) \cite{Komiske:2019fks}, which involves solving a relatively expensive linear programming problem, the $p = 2$ SEMD can be computed in closed-form for arbitrary particle configurations with a simple algorithm.
In this section, we begin with a brief review of the SEMD and establish notation.
We then compute the SEMD in the collinear and then soft limits, which are necessary ingredients for the smeared matrix element.

\subsection{Review of the SEMD}\label{sec:semd_review}

The SEMD compares two events through their \emph{spectral functions} \cite{Larkoski:2023qnv}. 
For an event $\Pi$ with massless particles with energies $E_i$ and traveling in the lightlike direction $n_i = (1,\hat n_i)$, the spectral function is defined as the energy-weighted density over the pairwise angular variable $\omega$:
\begin{align}\label{eq:spectral_function}
s(\omega) = \sum_i E_i^2\,\delta(\omega) + \sum_{i<j} 2E_iE_j\,\delta\left(\omega - \omega_{ij}\right)\,,
\qquad
\omega_{ij} = \sqrt{\frac{1-\cos\theta_{ij}}{2}} = \sqrt{\frac{n_i\cdot n_j}{2}}\,,
\end{align}

Then, given the spectral functions of two events $\Pi$ and $\Pi'$, the SEMD is the minimal cost for rearranging one spectral function into the other, where the ``work'' to do this is the height or squared energy strength of the $\delta$-function peak times the square of the distance moved in $\omega$.  This optimal transport plan proceeds in a single dimension, energy peaks moved along $\omega$ values, and therefore this minimal cost can be expressed in closed form.  
The SEMD is thus

\begin{align}
\text{SEMD}(\Pi,\Pi') \equiv \sum_{i<j \in \Pi}2E_iE_j\omega_{ij}^2+\sum_{i<j \in \Pi'}2E_iE_j\omega_{ij}^2-2\sum_{\substack{n\in \Pi^2,\,\ell\in \Pi'^2\\ \omega_n < \omega_{n+1}\\ \omega_\ell < \omega_{\ell+1}}} \omega_n\omega_\ell\, \text{ReLU}({\cal S}_{n\ell})\,.
\end{align}
Here, ReLU is the rectified linear unit, $\text{ReLU}(x) = x\,\Theta(x)$, where $\Theta(x)$ is the Heaviside step function.  $n$ and $\ell$ denote peaks in the spectral functions for events $\Pi$ and $\Pi'$, respectively, ordered in their location in $\omega$.  Note that the number of peaks away from the origin in the spectral function for an event with $N$ particles is ${N\choose 2}$, which is why we write that the index $n$, say, is drawn from $\Pi^2$.  Finally, the square energy difference ${\cal S}_{n\ell}$ is
\begin{align}
{\cal S}_{n\ell} &= \min\left[
\sum_{i\in \Pi}E_i^2 + \sum_{\substack{n\geq m\in\Pi^2}}(2EE)_m,\sum_{i\in \Pi'}E_i^2 + \sum_{\substack{\ell\geq m\in\Pi'^2}}(2EE)_m
\right]  \\
&\hspace{3cm}- \max\left[
\sum_{i\in \Pi}E_i^2 + \sum_{\substack{n> m\in\Pi^2}}(2EE)_m,\sum_{i\in \Pi'}E_i^2 + \sum_{\substack{\ell> m\in\Pi'^2}}(2EE)_m
\right]\,.\nonumber
\end{align}
Here, pairs are always ordered such that $\omega_m < \omega_{m+1}$.
A very efficient algorithm can be constructed to evaluate the SEMD in practice \cite{Gambhir:2024ndc}.

We will only compare events that have the same total energy $Q$ in the center-of-mass frame.  As such, with our choice of angular factor $\omega_{ij}$, the first two terms in the SEMD are proportional to the total squared invariant mass.  The SEMD then simplifies to 
\begin{align}\label{eq:semddef}
\text{SEMD}(\Pi,\Pi') = Q^2-2\sum_{\substack{n\in \Pi^2,\,\ell\in \Pi'^2\\ \omega_n < \omega_{n+1}\\ \omega_\ell < \omega_{\ell+1}}} \omega_n\omega_\ell\, \text{ReLU}({\cal S}_{n\ell})\,.
\end{align}
We note that the SEMD, as defined, is the square of a metric.  That is, the metric distance $d(\Pi,\Pi')$ between two events $\Pi$ and $\Pi'$ that we study in this paper is
\begin{align}
d(\Pi,\Pi') = \sqrt{\text{SEMD}(\Pi,\Pi')}\,.
\end{align}
It is this square-root of the SEMD that satisfies all the properties of a metric, like the triangle inequality. 

In the evaluation of the minimal distance from a point on NLO phase space to the LO phase space manifold to define the smeared matrix element $|{\cal M}_1(\Pi_1|d)|^2$, we use this complete expression for the SEMD. 
However, in the analytic evaluation of the smeared matrix element on LO phase space $|{\cal M}_0(\Pi_0|d)|^2$, we need the expression for the SEMD to leading power in the collinear and soft limits.  
We turn to this now.

\subsection{Collinear Limit of the SEMD}

Suppose, in an event with $n$ partons,  parton $k$ undergoes a $1 \to 2$ splitting, where the daughter partons 1 and 2 have energy fractions $z$ and $1-z$ of the original energy and are separated by an angle $\theta$.
This angle $\theta$ is much smaller than any other angular scale in the event. 
This new event has $n+1$ partons and lives in $\Pi_1$.
Let $\phi$ be the azimuthal angle of daughter 1 relative to the original axis of parton $k$, and (by momentum conservation), $\phi + \pi$ the azimuthal angle of daughter 2.
Finally, let $s$ be the total invariant mass of the pair.

Then, to leading power in the collinear limit, the \emph{minimal} distance of this new event to the closest event in $\Pi_0$ is given by:
\begin{align}\label{eq:coll_semd}
&d_{\min}^2 = \frac{s}{2}\Big[A_k+{\cal V}_k\cos(2\phi-\phi_k^0)\Big]\,, &A_k=\frac{Q+2E_k}{4E_k}\,,
\end{align}
where
\begin{align}\label{eq:invvfac}
\mathcal{V}_k&=\frac{1}{2E_k}\sqrt{\Big(\frac{Q-2E_k}{2}\Big)^2-2\sum_{i,j\ne k}E_iE_j\cos^2\frac{\theta_{ik}}{2}\cos^2\frac{\theta_{jk}}{2}\sin^2(\phi_{ik}-\phi_{jk})}\,,\\
\phi_k^0 &= \arg\sum_{i\ne k}E_i\cos^2\frac{\theta_{ik}}{2}\,e^{2{\rm i}\phi_{ik}}\,. 
\end{align}
Here, $E_k$ is the energy of parton $k$ before splitting, $\theta_{ik}$ is the angle between partons $i$ and $k$, and $\phi_{ik}$ is the azimuthal angle of parton $i$ about the axis of parton $k$.  In the exponent, we write the imaginary unit as ${\rm i}$, to distinguish it from the index $i$.

\begin{figure}
    \centering
    \includegraphics[width=0.50\linewidth]{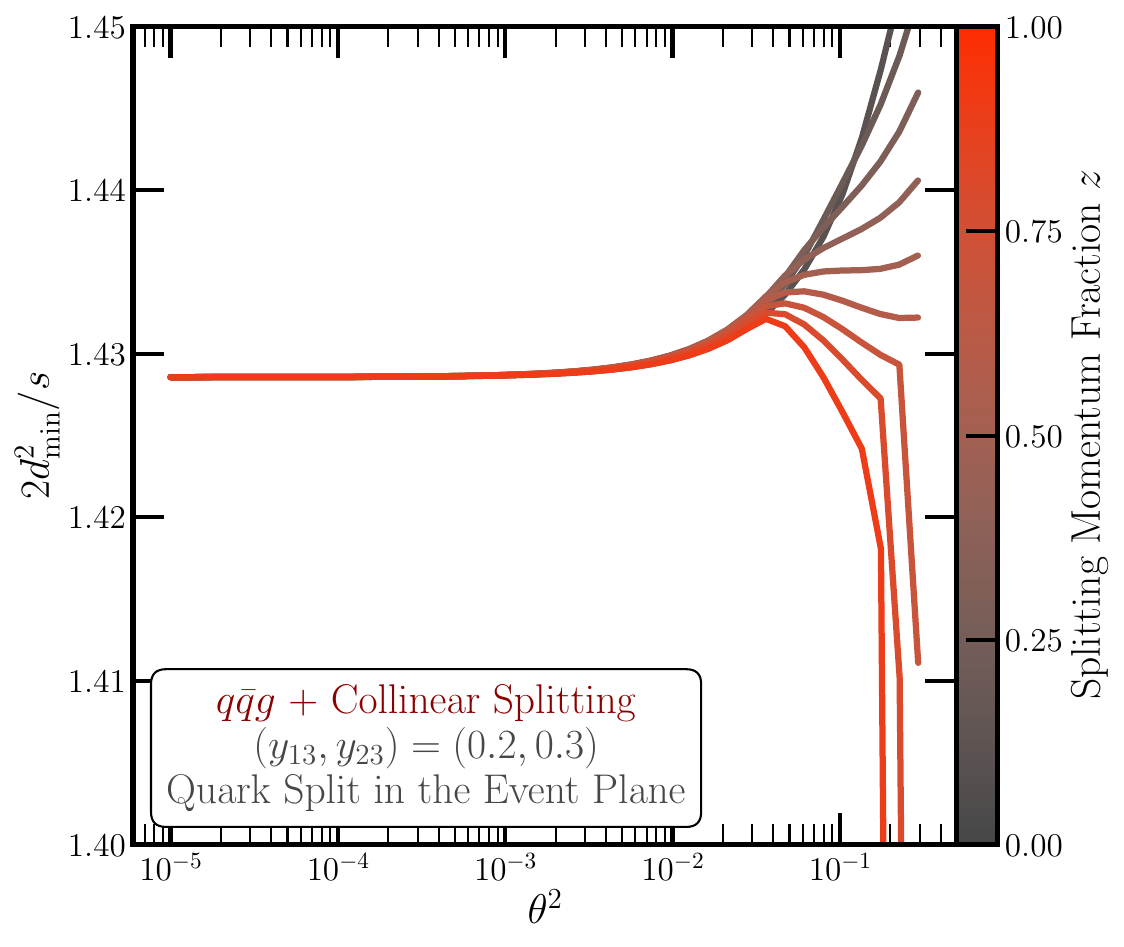}
    \includegraphics[width=0.44\linewidth]{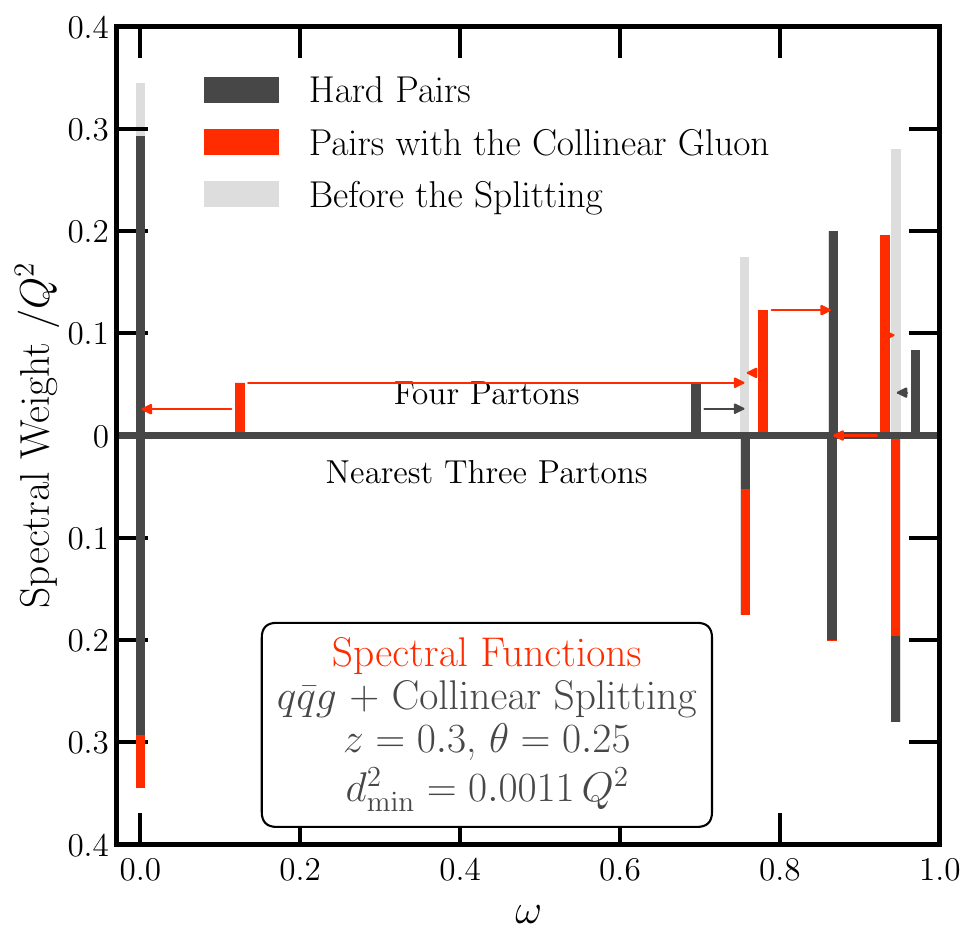}
    \caption{(Left) The projected distance between a $q\Bar{q}g$ event with a collinear splitting and its closest possible event, normalized by the pair invariant mass.
    The event has generic hard kinematics, and the collinear splitting is due to the quark $q$ in the event plane. 
    The color, from dark gray to red, is the momentum fraction $z$ of the splitting.
    The curves are flat for $\theta^2 < 10^{-2}$, as predicted by \Eq{coll_semd}.
    (Right) An example of the spectral optimal transport plan. The top shows the 4 parton spectral function, with collinear pairs highlighted in red.
    The bottom shows the resultant closest 3 parton event, with the collinear pieces highlighted.
    The original 3 parton event that split into the 4 parton event is shown in light gray --- notice that it matches nearly perfect with the final 3 parton event.
    }
    \label{fig:collinear_response}
\end{figure}

\Eq{coll_semd} follows from the optimal transport between the spectral functions of an $(n+1)$-parton event and that of the $n$-parton event it split from.
We illustrate this in \Fig{collinear_response}.
If $\theta$ is small, every particle $i$ that shared a peak with the parent parton $k$ now has two peaks at approximately the same separation $\omega$ as the original peak: $\omega  = \sin(\theta_{ik}/2)$.
The optimal transport plan is therefore to simply recombine these split peaks into the parent peak.
The two daughters themselves also have their own peak at $\omega \sim \theta^2$, which gets transported onto the $\omega = 0$ self-energy peak.

With this in mind, we can compute \Eq{coll_semd} explicitly. 
The spectral function of the event before the splitting is:
\begin{align}\label{eq:collspec0}
s_{\Pi_0}(\omega) = \sum_{i\in \Pi_0} E_i^2\,\delta(\omega) + \sum_{i<j\in \Pi_0}2E_iE_j\,\delta(\omega - \omega_{ij})\,,
\end{align}
and, with $\omega = \sin\frac{\theta}{2}$ and the angles of the daughters to parton $i$ to first order in $\theta$, the spectral function after the splitting is
\begin{align}\label{eq:collspec1}
s_{\Pi_1}(\omega) &= \sum_{i\in \Pi_0}E_i^2\,\delta(\omega)-2z(1-z)E_k^2\,\delta(\omega)+2z(1-z)E_k^2\,\delta\left(\omega - \sin\frac{\theta}{2}\right)+\sum_{i<j\neq k}2E_iE_j\,\delta(\omega-\omega_{ij})\\
&\hspace{1cm}+\sum_{i\neq k}2zE_kE_i\,\delta\left(\omega - \sin\frac{\theta_{ik}-(1-z)\theta\cos(\phi-\phi_{ik})}{2}\right)\nonumber\\
&\hspace{1cm}+\sum_{i\neq k}2(1-z)E_kE_i\,\delta\left(\omega - \sin\frac{\theta_{ik}+z\theta\cos(\phi-\phi_{ik})}{2}\right)\,.\nonumber
\end{align}
The transport moves the peak at $\sin\frac{\theta}{2}$ to the origin and each pair of split peaks back to $\omega_{ik}$, at the cost
\begin{align}
\text{SEMD}_\text{coll} &= 2z(1-z)E_k^2\sin^2\frac{\theta}{2}+\sum_{i\neq k}2E_kE_i\bigg[z\left(\sin\frac{\theta_{ik}-(1-z)\theta\cos(\phi-\phi_{ik})}{2}-\sin\frac{\theta_{ik}}{2}\right)^2\\
&\hspace{6cm}+(1-z)\left(\sin\frac{\theta_{ik}+z\theta\cos(\phi-\phi_{ik})}{2}-\sin\frac{\theta_{ik}}{2}\right)^2\bigg]\,.\nonumber
\end{align}
Then, expanding to first order in $\theta^2 \sim s$:
\begin{align}\label{eq:expanded_coll}
    \text{SEMD}_\text{coll} &= \frac{s}{2}\left(
1+\frac{1}{E_k}\sum_{i\neq k\in \Pi_0}E_i\cos^2\frac{\theta_{ik}}{2}\,\cos^2(\phi_{ik} - \phi)\right)\,.
\end{align}
\Eq{coll_semd} is a simple rewriting of this expression, using trigonometric identities and energy-momentum conservation.

Lastly, we must justify why this is the \emph{minimum} distance across all $n$-parton events.
No other $n$-parton event is closer at leading power.
If any parton in this event has its direction tilted by an amount $\delta$, the cost of transporting the two daughter peaks is proportional to:
\begin{align}\label{eq:coll_semd_tilt}
    \Delta \text{SEMD} &\propto z(\delta - (1-z)\, \theta\cos(\phi - \phi_{ik}))^2 + (1-z) (\delta + z\, \theta\cos(\phi - \phi_{ik}))^2 \nonumber \\
    & \propto z(1-z)\theta^2 \cos^2(\phi - \phi_{ik}) + \delta^2.
\end{align}
There is no linear term in $\delta$ by momentum conservation: $p_1 + p_2 = p_k$ forces $\frac{1}{1-z}\theta_1 = \frac{1}{z}\theta_2 = \theta$, so the energy-weighted offsets in the cross terms of \Eq{coll_semd_tilt} are both $\pm z(1-z)\theta$.
This is minimized when $\delta = 0$, so tilting any parton axis increases the SEMD.
Similarly, if any particle energy is modified by an amount $\delta E$, the two spectral functions will no longer carry matching weight at each peak, and the excess must move somewhere.
If the excess sits at a peak between hard partons, it must move a distance of order one in $\omega$, which costs of order $Q|\delta E|$.
At best, this energy shift can modify the collinear peaks, which can lower the distance \emph{at most} by $Q|\delta E|\mathcal{O}(\theta^2)$, but this will never overcome the shifts in the hard peaks.
Therefore any change in the $n$-parton event can only increase the SEMD.

\subsection{Soft Limit of the SEMD}\label{sec:soft_limit}

In the soft limit, there is unfortunately no simple association of peaks in calculating the SEMD, unlike the collinear limit.
This is because a soft emission can lie at an arbitrary angle from any other particle.
This will make it more challenging to find a simple form for the soft limit of the SEMD.

Additionally, the construction of the soft limit for the smeared matrix element is backward from what is more typical with other IRC safe observables.  The LO smeared matrix element is defined on the LO phase space, $\Pi_0$.  An event with a soft emission lives on the soft limit of NLO phase space, $\Pi^{\text{(soft)}}_1$.  For consistency of the LO/NLO smeared matrix element partition, we consider the event with the soft emission as primary, and then map it to the closest point on LO phase space according to the SEMD.  It is this minimal distance map to lower dimensional phase space that appears in the NLO smeared matrix element, Eq.~\ref{eq:nlosmear2}, and so it must also appear in LO smeared matrix element, in the soft limit.  We note that this is rather distinct from considering a fixed hard particle configuration at LO, and then determining the SEMD to the event in which a soft emission is added. 

\begin{figure}
    \centering
    \includegraphics[width=0.50\linewidth]{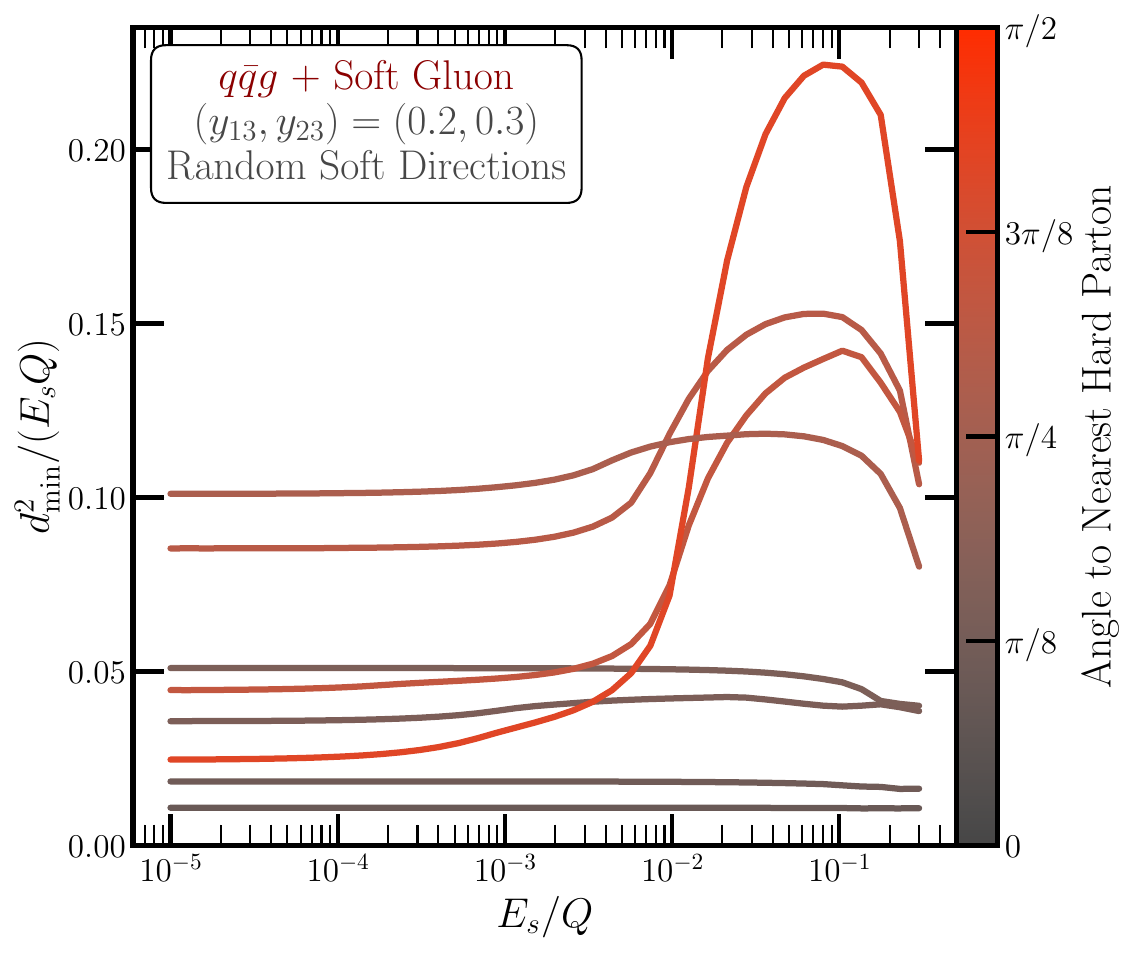}
    \includegraphics[width=0.44\linewidth]{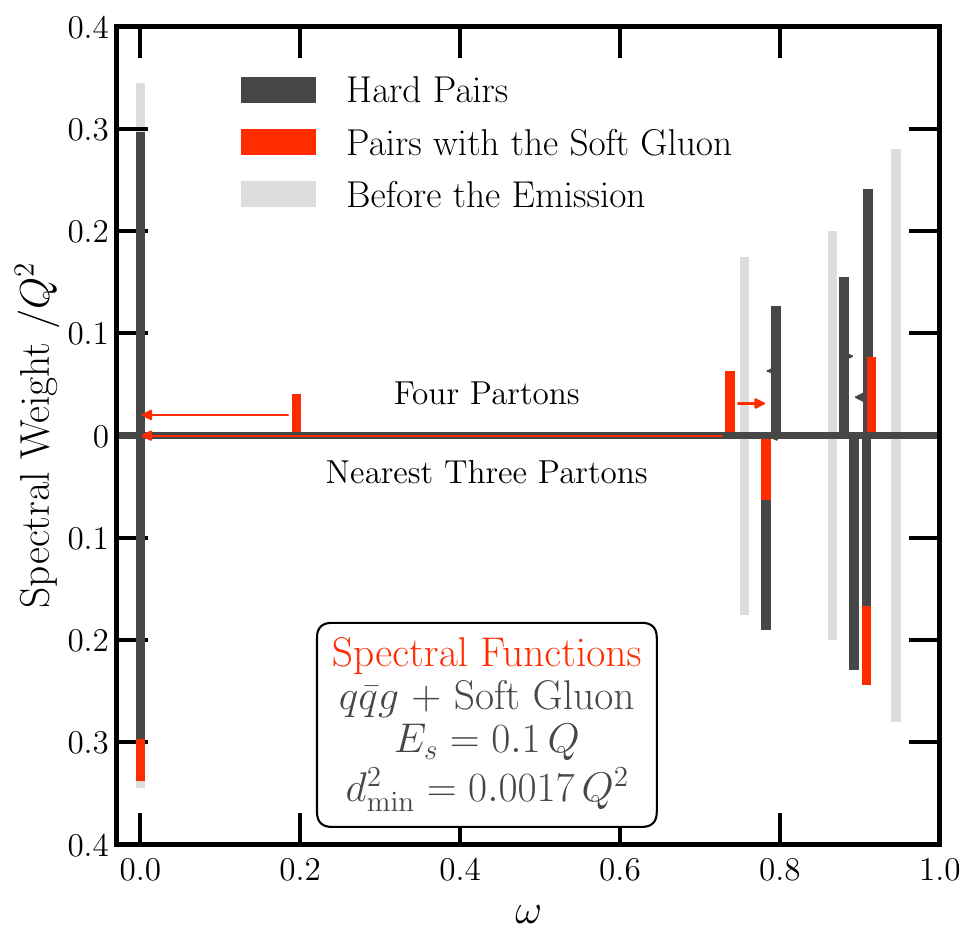}
    \caption{(Left) The projected distance between a $q\Bar{q}g$ event with a soft gluon and its closest possible event, normalized by the soft energy.
    The event has generic hard kinematics, and the soft gluon is at a random angle: the color runs from dark gray, for gluons nearly collinear to a hard particle, to red, for gluons far from any hard particle.
    The curves are flat for $E_s / Q < 10^{-4}$, as predicted by \Eq{soft_response}.
    (Right) An example of the spectral optimal transport plan. The top shows the 4 parton spectral function, with soft pairs highlighted in red.
    The bottom shows the resultant closest 3 parton event, with the soft pieces highlighted.
    The original 3 parton event that split into the 4 parton event is shown in light gray --- notice that it \emph{does not} match with the final 3 parton event, unlike \Fig{collinear_response}.
    }
    \label{fig:soft_response}
\end{figure}

As this requires an explicit minimization step, we are unfortunately unable to write this soft limit for completely general events. 
Specifically, we will take the soft limit of the SEMD as needed for the smeared matrix element as
\begin{align}
\text{SEMD}_\text{soft}=d\left(\Pi_1^\text{(soft)},\Pi_0^{\min}\right)^2
\end{align}
In our implementation of the SEMD smearing, we perform the identification of the minimal LO phase space point $\Pi_0^{\min}$ from the NLO soft phase space point $\Pi_1^\text{(soft)}$ numerically, as discussed in \App{numerics}. 
Though we are unable to present a closed form for the SEMD in this limit, we do note that it is homogeneous in the energy of the soft emission, $E_s$.  Then, in generality, we can write the soft limit of the SEMD as
\begin{align}
\text{SEMD}_\text{soft} = E_s\sum_{i\in \Pi_0} 2E_i\, \Omega_{i,s}\,. \label{eq:soft_response}
\end{align}
Here, the sum runs over all hard particles on LO phase space $\Pi_0$ as identified through minimization and $\Omega_{i,s}$ is an appropriate angular factor.
We show this scaling in \Fig{soft_response}, where $d_{\min}^2$ indeed scales linearly with $E_s$ for $E_s$ small for a variety of emission angles, with higher deviations for wider emissions.
Unlike the collinear response of \Fig{collinear_response}, the closest projected event is \emph{not} the same as the original Born event that initiated the soft splitting. 

\section{Unresolved Smeared Matrix Elements}\label{sec:unresme}

It remains to compute $\left|{\cal M}_0(\Pi_0|d)\right|^2$, the unresolved matrix element as a function of $d$, as given by \Eq{nlosmear2}.
The corresponding resolved matrix elements, $\left|{\cal M}_1(\Pi_1|d)\right|^2$, are trivial, as they are simply the tree-level matrix elements with a phase space cut.

In general, the unresolved smeared matrix element may be written as an expansion in logarithms of the smearing radius $d$.
Define:
\begin{align}\label{eq:log_variables}
 &x \equiv \frac{2d^2}{Q^2}\,, &L \equiv \log\frac{1}{x}\,.
\end{align}
Then, for any process with a colorless initial state and massless final state partons, the matrix element can be written in the form: 
\begin{align}
\label{eq:nlo_logs}
\frac{|{\cal M}_0(\Pi_0|d)|^2}{|{\cal M}_\text{B}(\Pi_0)|^2} = 1+\frac{\alpha_s}{2\pi}\left[c_2(\Pi_0)L^2+c_1(\Pi_0)L+c_0(\Pi_0, d)\,\right]+\mathcal{O}(\alpha_s^2)\,,
\end{align}
where $c_2$ and $c_1$ are $d$-independent coefficients, and $c_0$ is a \emph{nonsingular} function of $d$.
We write $c_0(\Pi_0)$ for its $d\to 0$ value.
Moreover, for $e^+e^- \to n$ jet processes at NLO, $c_2$ and $c_1$ are universal, and furthermore, $c_2$ is universal across all possible choices of IRC safe event metric $d$ (up to overall dependence on the angular scaling of the metric in the collinear limit).
The $c_0$ piece needs to be calculated for each process, and typically represents either constant or $d$-dependent corrections. 
All three coefficients, in principle, depend on the phase space point $\Pi_0$.

For the SEMD as we have defined it in the previous section, the universal coefficients $c_2$ and $c_1$ are:
\begin{align}\label{eq:nlo_c2c1}
&c_2 = -\sum_iC_i = -(N_qC_F+N_gC_A)\,, &c_1 = \sum_i\gamma_i+2\sum_{i\neq j}{\bf T}_i\cdot{\bf T}_j\log\frac{s_{ij}}{Q^2}-4\sum_iC_i\log b_i\,,
\end{align}
for $N_q$ quarks and $N_g$ gluons in the Born level process, $C_i$ the corresponding Casimirs, $s_{ij} = 2p_i\cdot p_j$ the invariant mass of the pair of hard partons $i$ and $j$, and $\gamma_i$ and $b_i$ defined as:
\begin{align}
    &\gamma_i = \frac{3}{2}C_F\ \text{for a quark or antiquark}\,, &\gamma_i = \frac{11}{6}C_A-\frac{2}{3}n_fT_R\ \text{for a gluon}\,, \label{eq:gammas}\\
    &b_i = \frac{\sqrt{\frac{Q+2E_i}{4E_i}+{\cal V}_i}+\sqrt{\frac{Q+2E_i}{4E_i}-{\cal V}_i}}{2}\,,\label{eq:b_average}
\end{align}
with ${\cal V}_i$ from \Eq{invvfac}.
Note that $c_2$ is just a constant, while $c_1$ has phase space dependence. 

While the unresolved matrix element is generically of indeterminate sign, there may exist a critical radius $d_{\rm crit}$ at which it is strictly zero, and above which it is strictly positive.
To solve for the critical radius, we set the expression of the smeared matrix element in \Eq{nlo_logs} to 0.
With only logarithmic and constant terms in $d$ kept, ignoring power corrections in $d$, the equation for the critical radius is quadratic in the logarithm $L$, with solution
\begin{align}
    &L_{\rm crit} = \frac{-c_1-\sqrt{c_1^2-4c_2(c_0 + 2\pi/\alpha_s)}}{2c_2} = \sqrt{\frac{2\pi}{\alpha_s |c_2|}} + \frac{c_1}{2|c_2|} + \mathcal{O}(\sqrt{\alpha_s}) \,,\label{eq:critical_radius}
    \end{align}
    with
    \begin{align}
    &d_{\rm crit} = \frac{Q}{\sqrt{2}}\,e^{-L_{\rm crit}/2}\,, &x_\text{crit} = \frac{2d_\text{crit}^2}{Q^2} = e^{-L_\text{crit}}\,.
\end{align}
The leading term, $\sqrt{\frac{2\pi}{\alpha_s |c_2|}}$, is a simple constant, while the subleading term in $c_1$ is in principle $\Pi_0$-dependent. 
This implies the critical radius scales roughly as:
\begin{align}
d_\text{crit} \sim Q\, e^{-\frac{1}{\sqrt{\alpha_s}}} \sim \frac{Q}{20},
\end{align}
assuming $\alpha_s \sim 0.1$ around typical energy scales.
Note that these coefficients depend on the parton flavor (quark or gluon) --- for projected events, the flavor assignment, and therefore $d_{\rm crit}$, may be ambiguous.
For these cases, we use the ``flavor-$k_T$'' algorithm~\cite{Banfi:2006hf} to choose a flavor assignment to evaluate $d_{\rm crit}$ with, though we note that any reasonable choice of flavor assignment should only affect our results at subleading power in $d$. 

We can also generically estimate sample variances of observables.
Because $c_2$ is constant on phase space, as well as the $\gamma_1$ terms in $c_1$, then in the small $d$ limit (ignoring $c_0$) we may write the variance of unresolved weights $w_0$ for a generic phase space sampler: 
\begin{align}\label{eq:variance_born}
\text{Var}[w_0] = \left(\frac{\alpha_s}{2\pi}\right)^2L^2\left[\int d\Pi_0\,|{\cal M}_B(\Pi_0)|^2\right]^2\,\text{Var}\left[2\sum_{i\neq j}{\bf T}_i\cdot{\bf T}_j\log\frac{s_{ij}}{Q^2}-4\sum_iC_i\log b_i\right]+{\cal O}(\alpha_s^2L)\,,
\end{align}
which scales with $L^4$ (from $L^2$ in front and $L^2$ for a generic sampling of $|{\cal M}_B|^2$) and is zero for two partons.
The variance of the resolved weights, $w_1$, cannot be computed in generality:
\begin{align}
    \Var[w_1] &= \expval{w_1^2} - \sigma_1(d)^2.
\end{align}
The total $N_{\rm eff}$ can be computed from these using \Eq{neff_def}.
Because $\sigma_1(d)$ must cancel the $d$-dependence of $\sigma_0(d)$, we can say that it must at least scale as $L^2$.
The total variance, and therefore $N/N_{\rm eff} - 1$, also scales as $L^4$ for a generic sampler, though cancellations can be induced by specific samplers to make this better: a phase space sampler that matches the double-log emission structure knocks this down to $L^3$, and a phase space sampler that can also get single logs correct can knock this down to $L^2$.

In the rest of this section, we show how to arrive at \Eq{nlo_logs} and derive $c_2$ and $c_1$ in the soft and collinear limits.
This enables estimations of the differential cross section up to power corrections in $d$.
We then present, for a limited selection of processes, calculations of the coefficient $c_0$, allowing for exact matrix elements to be used for these processes.
We will generally refer to calculations that contain only $c_2$ and $c_1$ as ``Logs Only'' (where the only logs considered are $L = \log(1/x)$), and refer to calculations that also contain the $d$-independent pieces of $c_0$ as ``Leading Power''. 
Exact computations of the $d$-dependent power corrections to $c_0$ are outside the scope of this work.

\subsection{Power Corrections and Factorization Accuracy}\label{sec:power_corrections}

The exact differential cross section at NLO is approximated by the smeared differential cross section up to power corrections in the smearing radius $d^2$.  
Of course, for $d\to 0$, the smeared cross section becomes the exact NLO cross section, but the rate of approach to that limit is necessary for establishing uncertainties introduced by this method. 
In this section, we establish the general scaling of the leading power corrections that are missed by the smearing prescription.
The argument can be generalized, but for illustration we consider how higher order terms in the soft limit affect the smearing.

The real NLO matrix element is a rational function of all particle momenta, and as such, is a Laurent series in the energy of any given particle.
The leading power soft limit is the first term in that Laurent series, of order $E_s^{-2}$ in the energy $E_s$ of the soft particle \cite{Low:1958sn,Burnett:1967km}.
The next term, the next-to-leading power matrix element $|{\cal M}_\text{NLP}|^2$, is of order $E_s^{-1}$.
Phase space for a soft emission is flat in the squared energy,
\begin{align}
d\Pi_s\propto d^4p_s\, \delta(p_s^2) \propto E_s\, dE_s\, dS^{2}\,,
\end{align}
where $dS^2$ is the angular measure on a 2-sphere.
The product of the next-to-leading power matrix element and the phase space is therefore flat in the soft energy, but may still have a collinear divergence.  The general form of the product of phase space with the next-to-leading power soft matrix element is 
\begin{align}
d\Pi_s\, |{\cal M}_\text{NLP}|^2 \propto dE_s\,\frac{d\theta^2}{\theta^2}\,,
\end{align}
up to terms at higher power in the collinear limit.
The smearing restricts the soft energy to $E_s < d^2/\sum_{k\in \Pi_0}2E_k\Omega_{k,s}$, by \Eq{soft_response}, and so
\begin{align}\label{eq:soft_nlp}
\text{Soft}_\text{NLP}&\supseteq \int d\Pi_s\, |{\cal M}_\text{NLP}|^2 \propto \int dE_s \,\frac{d\theta^2}{\theta^2}\,\Theta\left(d^2 - E_s\sum_{k\in \Pi_0}2E_k\Omega_{k,s}\right) \propto \frac{d^2}{Q^2}\log\frac{d^2}{Q^2}+{\cal O}(d^2/Q^2)\,,
\end{align}
up to terms suppressed by $d^2$ with no logarithmic enhancement.

There is a second contribution at NLP due to corrections to the soft SEMD itself at the leading power matrix element, which scales as:
\begin{align}
    \text{Soft}_{\rm NLP} &\supseteq \int d \Pi_s \,  |{\cal M}|^2 \, \left[\Theta\left(d^2 - E_s\sum_{k\in \Pi_0}2E_k\Omega_{k,s} + \mathcal{O}(E_s^2)\right)  - \Theta\left(d^2 - E_s\sum_{k\in \Pi_0}2E_k\Omega_{k,s} \right) \right] \nonumber \\ &\propto \frac{d^2}{Q^2}\log\frac{d^2}{Q^2}+{\cal O}(d^2/Q^2)\,,
\end{align}
which is of the same order.
These corrections to the soft SEMD are precisely the nonlinearities seen in \Fig{soft_response} at intermediate $E_s$ values.

At the critical radius estimated above, 
\begin{align}
\frac{d_\text{crit}^2}{Q^2}\log\frac{Q^2}{d_\text{crit}^2}\sim \frac{e^{-\frac{2}{\sqrt{\alpha_s}}}}{\sqrt{\alpha_s}}
\end{align}
is much smaller than $\alpha_s$, and so the next-to-leading power terms are comparable or smaller than the expected size of contributions at NNLO.\footnote{We could, in principle, explicitly calculate all contributions at subleading power in the smearing radius, for a given process.  This lies beyond the scope of this paper.  Subleading power corrections have been calculated and incorporated into other IR subtraction schemes, e.g, Refs.~\cite{Moult:2016fqy,Boughezal:2016zws,Moult:2017jsg,Boughezal:2018mvf,Ebert:2018lzn,Boughezal:2019ggi}.}
Finally, we note that, by \Eq{critical_radius}, the $\alpha_s L^2$ terms are of order one at $d_{\rm crit}$, so resummation is potentially relevant if incorporating into matching with a parton shower, though we do not perform this here.

\subsection{General Smearing in the soft and collinear limit at NLO}

To evaluate the general smeared matrix element, we will need to evaluate both the real-emission term and the hard-virtual term.
We will work in $D = 4 - 2\epsilon$ dimensional regularization in the $\overline{\text{MS}}$ scheme with renormalization scale $\mu = Q$, dropping factors of $(4\pi)^\epsilon$ and Euler-Mascheroni constants $\gamma_E$.
We will work to leading power in the smearing radius $d$.

First, the real emission piece. 
In the limit of small smearing radius $d$, the real emission cross section factorizes and we can write, for a given $\Pi_0$:
\begin{align}\label{eq:factformula}
&\lim_{d\to 0}\int \frac{d\Pi_1}{d\Pi_0} \left|{\cal M}_\text{R}(\Pi_1)\right|^2\Theta\left(d-d_{\min}(\Pi_1)\right)\\
&\hspace{2cm} =\left|{\cal M}_\text{B}(\Pi_0)\right|^2 \int  \frac{d\Pi_1}{d\Pi_0} \left[
\sum_{i\in\Pi_0}P_i(\Pi_1)+\sum_{i,j\in\Pi_0}{\bf T}_i\cdot {\bf T}_j\, {\cal A}_{ij}(p_s)
\right]\,\Theta\left(d-d_{\min}(\Pi_1)\right)\nonumber\,.
\end{align}
Here, $P_i(\Pi_1)$ is the full polarized splitting function. The SEMD in the collinear limit has explicit dependence on the azimuthal orientation of the splitting with respect to the hard particles in the rest of the event. The polarization of a gluon that splits collinearly has non-trivial dependence on azimuth, and this will in turn affect the cumulative distribution of the SEMD. While the general polarized splitting functions can be evaluated, they do depend on the process.  Here, we will separate our calculation into the unpolarized splitting function, whose contribution to the SEMD can be calculated in any process, and a pure polarized piece, relevant only for the processes we consider later.\footnote{We thank Sophia Vent for identifying an error in an earlier draft of this paper.}

The unpolarized splitting function $P_i(z,s)$ for parton $i$ in $D$ dimensions, where \cite{Altarelli:1977zs} 
\begin{align}
P_q(z,s)&=\frac{\alpha_s}{2\pi}\frac{16\pi^2}{s} \mu^{2\epsilon} C_F\left[
\frac{1+z^2}{1-z}-\epsilon(1-z)
\right]\,,\\
P_g(z,s)&=\frac{\alpha_s}{2\pi}\frac{16\pi^2}{s}\mu^{2\epsilon}\left[
2 C_A\left(
\frac{z}{1-z}+\frac{1-z}{z}+z(1-z)
\right)+n_f T_R\left(
1-\frac{2z(1-z)}{1-\epsilon}
\right)
\right]\,,
\end{align}
for massless quarks $q$ and gluons $g$, respectively, that split collinearly. 
$\mu$ is the renormalization scale and also the scale at which the running coupling $\alpha_s = \alpha_s(\mu)$ is evaluated. 
$C_F = 4/3$ and $C_A = 3$ are the fundamental and adjoint quadratic Casimirs of QCD, respectively, $T_R = 1/2$ is the normalization of the fundamental representation of SU(3) color, and $n_f$ is the number of active light quarks.
$s$ is the invariant mass of the splitting and $z$ is one collinear particle's energy fraction.  The soft gluon emission matrix element is:
\begin{align}
{\cal A}_{ij}(p_s) = -\frac{\alpha_s}{2\pi}8\pi^2\mu^{2\epsilon}\frac{n_{i}\cdot n_j}{E_s^2(n_i\cdot n_s)(n_j\cdot n_s)}\,.
\end{align}
$n_i = (1,\hat n_i)$ is a unit lightlike four-vector in the direction of particle $i$, and $n_s$ is the corresponding four-vector for the soft particle.
${\bf T}_i$ is the color matrix of hard particle $i$.  We assume in this paper that the initial state is colorless, and so conservation of color is expressed as
\begin{align}
\sum_{i\in  \Pi_0} {\bf T}_i = 0\,.
\end{align}

We can break up \Eq{factformula} into an unpolarized collinear piece summed over each hard parton, and a soft piece for each pair of hard partons:
\begin{align}
\text{Coll}^\text{(unpol)} &= \int  \frac{d\Pi_1}{d\Pi_0}
\left[\sum_{i\in\Pi_0}P_i(z,s)\right]\Theta\left(d-d_{\min}(\Pi_1)\right) \label{eq:collinear_factorization}\\
\text{Soft} &= \int  \frac{d\Pi_1}{d\Pi_0} \left[
\sum_{i,j\in\Pi_0}{\bf T}_i\cdot {\bf T}_j\, {\cal A}_{ij}(p_s)
\right]\,\Theta\left(d-d_{\min}(\Pi_1)\right)\label{eq:soft_factorization},
\end{align}
where we specify that this is only the unpolarized collinear contribution.

Lastly, we also need the hard-virtual piece, normalized by the Born cross section:
\begin{align}
    \text{Hard-Virtual} &= 1 + \frac{2\,\Re\left(
{\cal M}_\text{B}(\Pi_0) {\cal M}_\text{V}(\Pi_0)^*
\right)}{\left|{\cal M}_\text{B}(\Pi_0)\right|^2} .
\end{align}

Then, the total smeared matrix element is the sum of the Hard-Virtual, Soft and Coll terms, multiplied by the Born matrix element:
\begin{align}\label{eq:schematic_smear}
    \frac{|{\cal M}_0(\Pi_0|d)|^2}{|{\cal M}_\text{B}(\Pi_0)|^2} = \text{Hard-Virtual} + \text{Coll} + \text{Soft}.
\end{align}
All poles in $\epsilon$ will cancel out, and we may read off \Eq{nlo_logs} with the $c_2$ and $c_1$ of \Eq{nlo_c2c1}.

The constant $c_0(\Pi_0)$ is the term of order $\epsilon^0L^0$ of this sum, collecting the contributions from all three pieces, and the process-dependent polarized collinear splitting piece.
The soft constant is particularly nontrivial, and requires a numerical integral to evaluate once-per-process.
In \Secs{two_jets}{three_jets}, we compute it for $e^+e^-\to$ two and three jet processes.


\subsubsection{Collinear Pieces}

It is relatively straightforward to compute \Eq{collinear_factorization} in the collinear limit.
We quote the result here (separately for quarks and gluons), and refer the calculation to \App{collcalc}:

\begin{align}
\label{eq:collquark}\text{Coll}_q^\text{(unpol)} &= \frac{\alpha_s C_F}{2\pi}\left(
\frac{\mu^2}{2d^2}
\right)^\epsilon \left(
\frac{\sqrt{\frac{Q+2E_i}{4E_i}+{\cal V}_i}+\sqrt{\frac{Q+2E_i}{4E_i}-{\cal V}_i}}{2}
\right)^{2\epsilon}\\
&\hspace{1cm}\times\left[
\frac{2}{\epsilon^2}+\frac{3}{2}\frac{1}{\epsilon}+\frac{7}{2}-\frac{\pi^2}{2}
+4\,\text{Li}_2\left(
\frac{\sqrt{\frac{Q+2E_i}{4E_i}+{\cal V}_i}-\sqrt{\frac{Q+2E_i}{4E_i}-{\cal V}_i}}{\sqrt{\frac{Q+2E_i}{4E_i}+{\cal V}_i}+\sqrt{\frac{Q+2E_i}{4E_i}-{\cal V}_i}}
\right)
\right]\,,\nonumber\\
\text{Coll}_g^\text{(unpol)} &=\frac{\alpha_s C_A}{2\pi}\left(
\frac{\mu^2}{2d^2}
\right)^\epsilon \left(
\frac{\sqrt{\frac{Q+2E_i}{4E_i}+{\cal V}_i}+\sqrt{\frac{Q+2E_i}{4E_i}-{\cal V}_i}}{2}
\right)^{2\epsilon}\\
&\hspace{1cm}\times\left[
\frac{2}{\epsilon^2}+\frac{1}{\epsilon}\left(
\frac{11}{6}-\frac{2}{3}\frac{n_fT_R}{C_A}
\right)+\frac{67}{18}-\frac{\pi^2}{2}-\frac{10}{9}\frac{n_f T_R}{C_A}+4\,\text{Li}_2\left(
\frac{\sqrt{\frac{Q+2E_i}{4E_i}+{\cal V}_i}-\sqrt{\frac{Q+2E_i}{4E_i}-{\cal V}_i}}{\sqrt{\frac{Q+2E_i}{4E_i}+{\cal V}_i}+\sqrt{\frac{Q+2E_i}{4E_i}-{\cal V}_i}}
\right)
\right]\,,\nonumber
\end{align}
where $\text{Li}_2(z)$ is the dilogarithm function.

With $\mu = Q$, this generically simplifies to:
\begin{align}
    \text{Coll}_i &= \frac{\alpha_s}{2\pi}\left\{\frac{2C_i}{\epsilon^2} + \frac{1}{\epsilon}\left[2C_i (L + 2\log b_i) + \gamma_i\right]+{\cal O}(\epsilon^0)\right\}. \label{eq:coll_main}
\end{align}
The pure polarized part of the collinear piece only contributes a constant, which we calculate when relevant below; all logarithms and divergences arise from the unpolarized splitting functions.

\subsubsection{Soft Pieces}

By \Eq{soft_response}, the step function $\Theta(d - d_{\min}(\Pi_1))$ imposes an upper bound on the energy of the soft emission:
\begin{align}
    E_s < \frac{d^2}{\sum_{k \in \Pi_0} 2E_k \Omega_{k,s}}
\end{align}
We must integrate \Eq{soft_factorization} over this region:
\begin{align}\label{eq:soft_dipole}
\text{Soft} &= -\frac{\alpha_s}{2\pi}8\pi^2\mu^{2\epsilon}\sum_{i,j\in\Pi_0}{\bf T}_i\cdot{\bf T}_j\int \frac{d^Dp_s}{(2\pi)^{D-1}}\,\delta(p_s^2)\,\frac{n_{i}\cdot n_j}{E_s^2(n_i\cdot n_s)(n_j\cdot n_s)}\,\Theta\left(
d^2 - E_s\sum_{k\in\Pi_0}2E_k\Omega_{k,s}
\right)\\
&=\frac{\alpha_s}{2\pi}\frac{1}{2\pi}\frac{\sqrt{\pi}}{\Gamma(1/2-\epsilon)}\left(\frac{\mu^{2}}{d^4}\right)^\epsilon\frac{1}{2\epsilon}\sum_{i,j\in\Pi_0}{\bf T}_i\cdot{\bf T}_j\int \frac{d\eta}{\cosh^{2-2\epsilon}\eta}\,|\sin\phi|^{-2\epsilon}\,d\phi\,\frac{n_{i}\cdot n_j}{(n_i\cdot n_s)(n_j\cdot n_s)}\left[\sum_{k\in\Pi_0}2E_k\Omega_{k,s}
\right]^{2\epsilon}\nonumber\,.
\end{align}
In the second line, we have performed the integration over $E_s$, giving the factor of $-\frac{1}{2\epsilon}(d^2/\sum_k 2E_k \Omega_{k,s})^{-2\epsilon}$.

Because it is involved, we present the rest of this calculation in \App{softfct}.
The final result is
\begin{align}\label{eq:soft_main}
\text{Soft}&=\frac{\alpha_s}{2\pi}\left(
\frac{\mu^2Q^2}{4d^4}
\right)^\epsilon \left[-\sum_{i\in\Pi_0}C_i
\left(\frac{2E_i}{Q}\right)^{2\epsilon}\left(
\frac{\sqrt{\frac{Q+2E_i}{4E_i}+{\cal V}_i}+\sqrt{\frac{Q+2E_i}{4E_i}-{\cal V}_i}}{2}
\right)^{4\epsilon}\right.\\
&\hspace{0cm}\times\left(
\frac{1}{\epsilon^2}+\frac{\pi^2}{12}+8\,\text{Li}_2\left(
\frac{\sqrt{\frac{Q+2E_i}{4E_i}+{\cal V}_i}-\sqrt{\frac{Q+2E_i}{4E_i}-{\cal V}_i}}{\sqrt{\frac{Q+2E_i}{4E_i}+{\cal V}_i}+\sqrt{\frac{Q+2E_i}{4E_i}-{\cal V}_i}}
\right)+4\,\text{Li}_2\left(-
\frac{\sqrt{\frac{Q+2E_i}{4E_i}+{\cal V}_i}-\sqrt{\frac{Q+2E_i}{4E_i}-{\cal V}_i}}{\sqrt{\frac{Q+2E_i}{4E_i}+{\cal V}_i}+\sqrt{\frac{Q+2E_i}{4E_i}-{\cal V}_i}}
\right)\right)\nonumber\\
&\hspace{1cm}\left.+\sum_{i\neq j}{\bf T}_i\cdot {\bf T}_j\left(\frac{1}{\epsilon}
\left(
\frac{2E_i}{Q}
\right)^{2\epsilon}
\log\frac{n_i\cdot n_j}{2}-\text{Li}_2\left(
1-\frac{n_i\cdot n_j}{2}
\right)
+\frac{\log^2\frac{n_i\cdot n_j}{2}}{2}+\frac{I_\epsilon^{(ij)}}{2\pi}\right)
\right]\nonumber\,.
\end{align}

There is one residual numerical integral that depends on the orientation of the hard particles.
It is defined as
\begin{align}\label{eq:soft_remainder}
I_\epsilon^{(ij)}&\equiv \int_0^1 \frac{dz}{z}\int_0^{2\pi}d\phi\left[\frac{(1-z)n_i\cdot n_j-\sqrt{z(1-z)}\sqrt{2n_i\cdot n_j-(n_i\cdot n_j)^2}\cos\phi}{n_i\cdot n_j+2z(1-n_i\cdot n_j)-2\sqrt{z(1-z)}\sqrt{2n_i\cdot n_j-(n_i\cdot n_j)^2}\cos\phi}\log\frac{\sum_{k\in\Pi_0}2E_k\Omega_{k,s}}{2zE_i}\right.\nonumber\\
&\hspace{4cm}\left.
-\log\left(
1+\frac{1}{E_i}\sum_{k\neq i}E_k\cos^2\frac{\theta_{ik}}{2}\,\cos^2(\phi_{ki}-\phi)
\right)
\right]+(i\leftrightarrow j)\,.
\end{align}
Here, we have defined $z = \frac{1}{2} n_i \cdot n_s$.
We evaluate $\sum_k2E_k\Omega_{k,s}$ and $I_\epsilon^{(ij)}$ numerically, as described in \App{numerics}.

With $\mu = Q$, $s_{ij} = 2E_iE_j\,n_i\cdot n_j$ and color conservation, the poles of \Eq{soft_main} are
\begin{align}
\text{Soft} = \frac{\alpha_s}{2\pi}\left\{-\frac{\sum_iC_i}{\epsilon^2}+\frac{1}{\epsilon}\left[\sum_{i\neq j}{\bf T}_i\cdot{\bf T}_j\log\frac{s_{ij}}{Q^2}-2\sum_iC_i\left(L+2\log b_i\right)\right]+{\cal O}(\epsilon^0)\right\}\,.
\end{align}

\subsubsection{Hard-Virtual Pieces}\label{sec:virtual_pieces}

The hard virtual contribution to the smeared matrix element, $2\,\Re\left(
{\cal M}_\text{B}(\Pi_0) {\cal M}_\text{V}(\Pi_0)^*
\right)$, cannot be written down in complete generality, as it depends on the process.  While we will later consider some specific processes and correspondingly will have the complete matrix elements, we can nevertheless make some progress now.  While the complete hard virtual contribution is process-dependent, its infrared divergences are universal (see, e.g., Refs.~\cite{Giele:1991vf,Kunszt:1994np,Catani:1996vz,Catani:1998bh}), and at $\mu = Q$ they are
\begin{align}\label{eq:virt_main}
\frac{2\,\Re\left({\cal M}_\text{B}(\Pi_0) {\cal M}_\text{V}(\Pi_0)^*\right)}{|{\cal M}_\text{B}(\Pi_0)|^2} = \frac{\alpha_s}{2\pi}\left\{-\frac{\sum_iC_i}{\epsilon^2}-\frac{1}{\epsilon}\Big[\sum_i\gamma_i+\sum_{i\neq j}{\bf T}_i\cdot{\bf T}_j\log\frac{s_{ij}}{Q^2}\Big]+{\cal O}(\epsilon^0)\right\}\,,
\end{align}
which do not depend on $d$.
Finite contributions, those terms at order $\epsilon^0$ in the expansion, are process-dependent.

Then, we have:
\begin{align}
    \text{Hard-Virtual} = 
    1 + \frac{\alpha_s}{2\pi}\left\{-\frac{\sum_iC_i}{\epsilon^2}-\frac{1}{\epsilon}\Big[\sum_i\gamma_i+\sum_{i\neq j}{\bf T}_i\cdot{\bf T}_j\log\frac{s_{ij}}{Q^2}\Big]+{\cal O}(\epsilon^0)\right\}\,.
\end{align}

With this, we now have all terms necessary to compute \Eq{schematic_smear}.
All poles in $\epsilon$ cancel, and we may extract the coefficients $c_2$ and $c_1$ of \Eq{nlo_c2c1} as the coefficients of $L^2$ and $L$.

\subsection{$e^+e^- \to 2$ Jets at NLO}\label{sec:two_jets}

For the process $e^+e^-\to $ two jets, the Born event is a back-to-back $q\Bar{q}$ pair.  Focusing on the QCD dynamics of this process, we will average over the orientation of the event on the celestial sphere.
This simplifies the analysis greatly, as $\Pi_0$ is just a single point with this averaging.
At NLO, there is a single emission of a gluon.

It is trivial to compute the universal logarithms using \Eq{nlo_c2c1}:
\begin{align}
    c_2 = -2C_F, \qquad\qquad c_1 = 3C_F,
\end{align}
leaving only the process-dependent nonsingular piece $c_0$ to compute.
Since $\Pi_0$ is trivial, $c_0$ can be at most a constant plus a nonsingular function that vanishes as $d \to 0$.

We can compute the $d$-independent piece $c_0$ by considering the $\mathcal{O}(\epsilon^0)$ pieces of the Hard-Virtual, Coll, and Soft pieces.
The Hard-Virtual piece is well-known:
\begin{align}
2\,\Re\left(
{\cal M}_\text{B}(\Pi_0) {\cal M}_\text{V}(\Pi_0)^*
\right) = \frac{\alpha_s C_F}{2\pi}\left(
\frac{\mu^2}{Q^2}
\right)^\epsilon\left(
-\frac{2}{\epsilon^2}-\frac{3}{\epsilon}-8+\frac{7}{6}\pi^2
\right)\,.
\end{align}
Similarly, we can read off the collinear pieces easily from \Eq{collquark}, adding both the $q$ and the $\Bar{q}$:
\begin{align}
\text{Coll}_{e^+e^-\to q\bar q} = \frac{\alpha_s C_F}{2\pi}\left(
\frac{\mu^2}{2d^2}
\right)^\epsilon\left(
\frac{4}{\epsilon^2}+\frac{3}{\epsilon}+7-\pi^2
\right)\,.
\end{align} 
With only two hard particles, the invariant factor from azimuthal integration vanishes, ${\cal V}_i = 0$, vastly simplifying the calculation.  We also note that there is no pure polarized piece for $e^+e^-\to 2$ jets.

The soft piece is nontrivial.
First, the product of color matrices is
\begin{align}
{\bf T}_q\cdot {\bf T}_{\bar q} = \frac{({\bf T}_q+{\bf T}_{\bar q})^2-{\bf T}_q^2-{\bf T}_{\bar q}^2}{2} = -C_F\,,
\end{align}
as the total color of the final state vanishes. 
While the soft SEMD is generically intractable, it is easy to do in the two parton limit, as the minimization is trivial.
By explicit computation of the two-parton SEMD (equivalently, the ``sThrust'' of Ref.~\cite{Gambhir:2024ndc}, which is closed-form), we find:
\begin{align}
\text{SEMD}_\text{soft} 
&=2QE_s\left(
1-\max\left[\sqrt{\frac{n_q\cdot n_s}{2}},\sqrt{\frac{n_{\bar q}\cdot n_s}{2}}\right]
\right)\,.\nonumber
\end{align}
We also note that, in the soft limit, the hard $q$ and $\bar q$ lie back-to-back and so 
\begin{align}
\frac{n_q\cdot n_s}{2}+\frac{n_{\bar q}\cdot n_s}{2}=1\,.
\end{align}
With these  results, the soft contribution to the smeared matrix element is then
\begin{align}
\text{Soft}_{e^+e^-\to q\bar q} = \frac{\alpha_s C_F}{2\pi}\left(
\frac{\mu^2Q^2}{4d^4}
\right)^\epsilon\left(
-\frac{2}{\epsilon^2}-\frac{\pi^2}{6}-\frac{I_\epsilon^{(q\bar q)}}{\pi}
\right)\,,
\end{align}
and the remaining integral is
\begin{align}
\frac{I_\epsilon^{(q\bar q)}}{\pi} &= 4\int_0^1\frac{dz}{z}\,\log\frac{2\min[1-\sqrt{z},1-\sqrt{1-z}]}{z} \\
&=-\pi^2+6\log^2 2-2\log^2\left(
\frac{1}{2}+\frac{1}{2\sqrt{2}}
\right)+8\,\text{Li}_2\left(
\frac{1}{\sqrt{2}}
\right)+4\,\text{Li}_2\left(
\frac{1}{2}-\frac{1}{2\sqrt{2}}
\right)-\frac{\pi^2}{3}\nonumber\\
&= 0.78500019563\dotsc-\frac{\pi^2}{3}\,.\nonumber
\end{align}

Then, combining all of these results, the smeared matrix element on LO phase space is\footnote{Had we chosen $d$ to be the ordinary EMD \cite{Komiske:2019fks} rather than the SEMD, then in the 2 jet case, $d$ would be exactly the event thrust \cite{Brandt:1964sa,Farhi:1977sg}.
In this case, it would have been possible to derive $c_0$ exactly, including nonsingular $d$-dependence, as the entire unresolved piece is simply the well-known thrust distribution at LO \cite{Ellis:1996mzs}.}
\begin{align}\label{eq:unresolved_2j_me}
|{\cal M}_0(\Pi_0|d)|^2 =1+ \frac{\alpha_sC_F}{2\pi}\left(
-2\log^2\frac{Q^2}{2d^2}+3\log\frac{Q^2}{2d^2}-1+\frac{\pi^2}{3}-0.78500019563\dotsc
\right)\,.
\end{align}
All divergences cancel, and the coupling is evaluated at the renormalization scale, $\alpha_s=\alpha_s(\mu)$.  

We can also evaluate the critical radius using the full quadratic form of \Eq{critical_radius}, since $c_0$ is known:
At the $Z$ pole, where $\alpha_s(m_Z) = 0.118$, this critical logarithm value is very large, 
\begin{align}
L_\text{crit} \approx 5.36\,.
\end{align}This then corresponds to a squared smearing radius about 430 times smaller than the squared $Z$ boson mass:
\begin{align}
d_\text{crit}^2 \approx \frac{m_Z^2}{430}\,.
\end{align}
The $\cO(\sqrt{\alpha_s})$ correction due to $c_0$ in \Eq{critical_radius} does not change the scale of this answer, as expected.
Had we neglected it, we would have found $L_{\rm crit} \approx 5.2$, and $d_{\rm crit} \approx m_Z^2 /360$.

The resolved matrix element is straightforward.
The matrix element for a real emission is well known:
\begin{align}\label{eq:ee3jme}
\left|{\cal M}_\text{R}(\Pi_1)\right|^2 = \frac{8\pi\alpha_s C_F}{Q^2}\frac{x_1^2+x_2^2}{(1-x_1)(1-x_2)},
\end{align}
where the phase space coordinates are
\begin{align}
x_i = \frac{2Q\cdot p_i}{Q^2} = \frac{2E_i}{Q}\,.
\end{align}
All we must do is dress this matrix element with a theta function: $\Theta(d_{\min}(\Pi_1)- d)$.
Because projection onto two partons is trivial, it is straightforward to compute $d_{\min}(\Pi_1)$ in closed form:
\begin{align}
    \frac{d^2_{\min}(\Pi_1)}{Q^2} &= 1-(1-x_k)^2\sqrt{\frac{1-x_k}{x_ix_j}} - x_ix_k\sqrt{\frac{1-x_j}{x_ix_k}}-x_jx_k\sqrt{\frac{1-x_i}{x_jx_k}}\,,
\end{align}
where the energy fractions are ordered such that $x_i<x_j<x_k$.
With the resolved and unresolved matrix elements in hand, we can declare victory and calculate observables.

Following \Sec{sample_variance}, we can calculate the sample variance of the total cross section as estimated in a Monte Carlo generator as a function of $d$, where these matrix elements are used as weights.
Because $\Pi_0$ is trivial, $\Var[w_0] = 0$.
The variance of $w_1$ depends on the sampler choice. 
For the log-sampler of \App{phase_space}, which is ``almost perfect'' in that it gets the double-log structure of the resolved matrix element correct, the weight of a resolved event is $w_1 = \frac{\alpha_s C_F}{2\pi}\log^2(\frac{1}{y_{\min}})(x_1^2 + x_2^2)$.
Here, $y_{\min}$ is the sampler cutoff, which we chose to be $y_{\rm min} = 0.1\frac{2d^2}{Q^2}$, and the poles of the matrix element have been absorbed into the sampler.
We may calculate the normalized variance of the resolved weights:
\begin{align}\label{eq:variance_integral}
    \frac{\expval{w_1^2}}{\sigma_1(d)^2} &= \log^2\frac{1}{y_{\min}} \frac{\int d\log(1-x_1)d\log(1-x_2)\Theta(d_{\min}(\Pi_1) - d)(x_1^2 + x_2^2)^2}{\left[\int d\log(1-x_1)d\log(1-x_2)\Theta(d_{\min}(\Pi_1) - d)(x_1^2 + x_2^2)\right]^2}
\end{align}
The denominator integral is just the same resolved cross section, and scales as $2L^2 - 3L$ (the opposite of the smeared unresolved matrix element of \Eq{unresolved_2j_me}).
The resolved region is approximately a square in $\frac{2d^2}{Q^2} < (1-x_1), (1-x_2) < 1$ for small $d$, on which the integral can be directly evaluated to $4L^2 - \frac{61}{6}L$, ignoring subleading terms.
Then, combining and expanding in $L$, 
\begin{align}
    \frac{\expval{w_1^2}}{\sigma_1(d)^2} - 1 &= \frac{1}{L}\left[2\log \frac{2d^2}{Q^2y_{\min}} + \frac{11}{24}\right] + \cO(L^{-2}).
\end{align}
Multiplying by $\sigma_1(d)^2$ and dividing by the square of the total cross section $\sigma(d)$ yields the total $N_{\rm eff}$:
\begin{align}\label{eq:n_eff_2jet}
    \frac{N_{\rm eff}}{N} = 1 - \left(\frac{\alpha_sC_F}{\pi}\right)^2 \frac{L^3}{\sigma(d)^2}\left[2\log \frac{2d^2}{Q^2y_{\min}} + \frac{11}{24} + \cO(L^{-1}) \right].
\end{align}
In contrast a flat sampler has a weight of $w_1 = \frac{\alpha_s C_F}{2\pi}\frac{x_1^2 + x_2^2}{(1-x_1)(1-x_2)}$, which replaces the numerator in \Eq{variance_integral}, where a similar analysis may be performed.
\Fig{two_jet_neff} of \Sec{generator} shows these estimated sample variance sizes against the empirical variance of the generator.

Finally, by integrating $\sigma_1(d)$ fully, we may study the difference between $\sigma_0(d) + \sigma_1(d)$ and the known $\sigma_{\rm NLO}$, which should agree up to power corrections in the approximation of $c_0$.
This difference is:
\begin{align}\label{eq:two_jet_power}
    \sigma_0(d) + \sigma_1(d) - \sigma_{\rm NLO} = \frac{\alpha_s C_F}{2\pi} \frac{2d^2}{Q^2}\left[\frac{7}{2}L + \mathcal{O}(L^0)\right] + \text{higher powers},
\end{align}
which scales as $d^2 \log d^2$, as anticipated in \Sec{power_corrections}.

\subsection{$e^+e^- \to 3$ Jets at NLO}\label{sec:three_jets}

For $e^+e^-\to $ three jets, the Born event is a $q\bar{q}g$ configuration.
In this case, the leading-order matrix element is the same as Eq.~\ref{eq:ee3jme}, with
\begin{align}\label{eq:LOqqg}
|{\cal M}_\text{B}(\Pi_0)|^2 = \frac{8\pi\alpha_s C_F}{Q^2}\frac{x_1^2+x_2^2}{(1-x_1)(1-x_2)}\,,
\end{align}
on phase space $\Pi_0$ where
\begin{align}
d\Pi_0 = \frac{Q^2}{16\pi^2}\, dx_1\,dx_2\, \Theta(1-x_1)\,\Theta(1-x_2)\,\Theta(x_1+x_2-1)\,.
\end{align}
This Born matrix element itself has soft and collinear divergences, which smearing does not regulate. 
We regulate them by placing a cut $x_{\rm cut}$ on the minimum distance of the Born event to the two jet phase space, which we keep implicit in our analytic expressions.

At NLO, a gluon can be emitted from any of the three Born partons, or the gluon can split into a $q\bar{q}$ pair.
We can easily calculate the universal logarithms of the smeared matrix elements using \Eq{nlo_c2c1}:
\begin{align}
    c_2 &= -2C_F - C_A\,,\\
    c_1(\Pi_0) &= 3C_F + \frac{11}{6}C_A - \frac{2}{3}n_fT_R + (2C_A - 4C_F)\log(x_1+x_2-1) - 2C_A\log\big((1-x_1)(1-x_2)\big)\\
    &\hspace{2cm} - 4C_F\log\left(\frac{1+\sqrt{x_1}}{2\sqrt{x_1}}\,\frac{1+\sqrt{x_2}}{2\sqrt{x_2}}\right) - 4C_A\log\frac{1+\sqrt{2-x_1-x_2}}{2\sqrt{2-x_1-x_2}}\,.\nonumber
\end{align}
Here, note $c_1$ is a nontrivial function of phase space.

To calculate $c_0(\Pi_0)$, we will need to look at the hard-virtual, collinear, and soft pieces individually.
The virtual contribution to $e^+e^-\to q\bar q g$ has been known for a long time
\cite{Ellis:1980wv}, and the result is
\begin{align}\label{eq:virtqqg}
&2\,\Re\left(
{\cal M}_\text{B}(\Pi_0) {\cal M}_\text{V}(\Pi_0)^*
\right) \\
&\hspace{1cm}= \left|{\cal M}_\text{B}(\Pi_0)\right|^2\frac{\alpha_s}{2\pi}\frac{1}{\Gamma(1-\epsilon)}\left(
\frac{\mu^2}{Q^2}
\right)^\epsilon\left[
-\frac{1}{\epsilon^2}\left(
(2C_F-C_A)y_{12}^{-\epsilon}+C_A(y_{13}^{-\epsilon}+y_{23}^{-\epsilon})
\right)\right.\nonumber\\
&\hspace{2cm}\left.-\frac{1}{\epsilon}\left(
3C_F+\frac{11}{6}C_A-\frac{2}{3}n_fT_R
\right)+\frac{\pi^2}{2}(2C_F+C_A)-8C_F
\right]+\frac{16\pi^2}{Q^2}\left(\frac{\alpha_s}{2\pi}\right)^2C_F\,F(y_{12},y_{13},y_{23})\,.
\nonumber
\end{align}
Here,
\begin{align}
y_{ij} = \frac{s_{ij}}{Q^2} = 1-x_k = 1-\frac{2E_k}{Q}\,.
\end{align}
The function $F(y_{12},y_{13},y_{23})$ is finite in four dimensions and is presented in App.~\ref{app:matrix_elements}.

The sum of unresolved, unpolarized collinear splittings from the quark, anti-quark, or gluon is
\begin{align}\label{eq:collqqg}
\text{Coll}_{e^+e^-\to q\bar q g}^\text{(unpol)} &= \frac{\alpha_s C_F}{2\pi}\left(
\frac{\mu^2}{2d^2}
\right)^\epsilon \left(
\frac{1+\sqrt{x_1}}{2\sqrt{x_1}}
\right)^{2\epsilon}\left[
\frac{2}{\epsilon^2}+\frac{3}{2}\frac{1}{\epsilon}+\frac{7}{2}-\frac{\pi^2}{2}
+4\,\text{Li}_2\left(
\frac{1-\sqrt{x_1}}{1+\sqrt{x_1}}
\right)
\right]\\
&\hspace{-1cm}+\frac{\alpha_s C_F}{2\pi}\left(
\frac{\mu^2}{2d^2}
\right)^\epsilon \left(
\frac{1+\sqrt{x_2}}{2\sqrt{x_2}}
\right)^{2\epsilon}\left[
\frac{2}{\epsilon^2}+\frac{3}{2}\frac{1}{\epsilon}+\frac{7}{2}-\frac{\pi^2}{2}
+4\,\text{Li}_2\left(
\frac{1-\sqrt{x_2}}{1+\sqrt{x_2}}
\right)
\right]\nonumber\\
&\hspace{-1cm}+\frac{\alpha_s C_A}{2\pi}\left(
\frac{\mu^2}{2d^2}
\right)^\epsilon \left(
\frac{1+\sqrt{x_3}}{2\sqrt{x_3}}
\right)^{2\epsilon}\left[
\frac{2}{\epsilon^2}+\frac{1}{\epsilon}\left(
\frac{11}{6}-\frac{2}{3}\frac{n_fT_R}{C_A}
\right)+\frac{67}{18}-\frac{\pi^2}{2}-\frac{10}{9}\frac{n_f T_R}{C_A}+4\,\text{Li}_2\left(
\frac{1-\sqrt{x_3}}{1+\sqrt{x_3}}
\right)
\right]
\nonumber\,.
\end{align}
The $\mathcal{O}(\epsilon^0)$ terms can be easily read off of these three terms. The pure polarized contribution for $e^+e^-\to q\bar q g$ events is calculated in App.~\ref{app:collcalc}. It is
\begin{align}\label{eq:purepolqqg}
\text{Coll}_{e^+e^-\to q\bar qg}^{\text{(pol)}} = \frac{\alpha_s}{2\pi}\frac{2n_f T_R-C_A}{6}\frac{2(1-x_3)}{x_1^2+x_2^2}\frac{1-\sqrt{x_3}}{1+\sqrt{x_3}}\,.
\end{align}
Note that this vanishes in supersymmetric QCD, when $n_f=C_A$, which it must because collinear gluino splittings, like quark splittings,  do not exhibit this effect. Additionally, this vanishes in the $x_3\to 1$ limit, when the gluon is back-to-back with the quark--anti-quark pair. In this limit, the event plane degenerates, and there is no preferred orientation for the gluon's polarization.

As with the two jet case, the soft piece is nontrivial.
We will need the product of color matrices, ${\bf T}_i\cdot{\bf T}_j$.  With only three colored particles, these products can still be evaluated with color conservation and related to quadratic Casimirs.  For example, we have that
\begin{align}
&{\bf T}_1\cdot {\bf T}_2 = \frac{({\bf T}_1+{\bf T}_2)^2-{\bf T}_1^2-{\bf T}_2^2}{2}=\frac{{\bf T}_3^2-{\bf T}_1^2-{\bf T}_2^2}{2}=\frac{C_A}{2}-C_F\,.
\end{align}
The other color matrix products are
\begin{align}
{\bf T}_1\cdot {\bf T}_3 = {\bf T}_2\cdot {\bf T}_3 = -\frac{C_A}{2}\,.
\end{align}

The contribution to the smeared matrix element from unresolved soft emissions is
\begin{align}\label{eq:softqqg}
\frac{\text{Soft}_{e^+e^-\to q\bar q g}}{|{\cal M}_\text{B}(\Pi_0)|^2} &=\frac{\alpha_s}{2\pi}\left(
\frac{\mu^2Q^2}{4d^4}
\right)^\epsilon \left[-\sum_{i\in\Pi_0}C_i
\left(
\frac{1+\sqrt{x_i}}{2}
\right)^{4\epsilon}\left(
\frac{1}{\epsilon^2}+\frac{\pi^2}{12}+8\,\text{Li}_2\left(
\frac{1-\sqrt{x_i}}{1+\sqrt{x_i}}
\right)+4\,\text{Li}_2\left(-
\frac{1-\sqrt{x_i}}{1+\sqrt{x_i}}
\right)\right)\right.\nonumber\\
&\hspace{0.5cm}+\left(
\frac{C_A}{2}-C_F
\right)\left(\frac{x_1^{2\epsilon}+x_2^{2\epsilon}}{\epsilon}
\log\frac{1-x_3}{x_1x_2}-2\,\text{Li}_2\left(
\frac{(1-x_1)(1-x_2)}{x_1x_2}
\right)
+\log^2\frac{1-x_3}{x_1x_2}+\frac{I_\epsilon^{(12)}}{\pi}\right)\nonumber\\
&\hspace{0.5cm}-\frac{C_A}{2}\left(\frac{x_1^{2\epsilon}+x_3^{2\epsilon}}{\epsilon}
\log\frac{1-x_2}{x_1x_3}-2\,\text{Li}_2\left(
\frac{(1-x_1)(1-x_3)}{x_1x_3}
\right)
+\log^2\frac{1-x_2}{x_1x_3}+\frac{I_\epsilon^{(13)}}{\pi}\right)\nonumber\\
&\hspace{0.5cm}\left.-\frac{C_A}{2}\left(\frac{x_2^{2\epsilon}+x_3^{2\epsilon}}{\epsilon}
\log\frac{1-x_1}{x_2x_3}-2\,\text{Li}_2\left(
\frac{(1-x_2)(1-x_3)}{x_2x_3}
\right)
+\log^2\frac{1-x_1}{x_2x_3}+\frac{I_\epsilon^{(23)}}{\pi}\right)
\right]\,.
\end{align}
The integrals $I_{\epsilon}^{(ij)}$, given by \Eq{soft_remainder}, must be performed numerically for each point $\Pi_0$; we describe this procedure in \App{numerics}.

The total LO smeared matrix element in the $d \to 0$ limit (that is, $c_2$, $c_1(\Pi_0)$, and $c_0(\Pi_0)$) is the sum of Eqs.~\ref{eq:LOqqg}, \ref{eq:virtqqg}, \ref{eq:collqqg}, \ref{eq:purepolqqg}, and \ref{eq:softqqg}, which, for brevity, we will not write out explicitly here.

The smeared matrix element on NLO phase space, $|{\cal M}_1(\Pi_1|d)|^2$ is defined through an SEMD cutoff applied to the LO matrix element for $e^+e^-\to $ four partons, $|{\cal M}_\text{R}(\Pi_1)|^2$.  This matrix element has also long been known \cite{Ellis:1980wv}, which we present in App~\ref{app:matrix_elements} to make this analysis self-contained.  To our knowledge, there is no simple expression for the SEMD, or its projections, on final states with four or more particles, so for evaluating this matrix element with a cutoff, we will just numerically evaluate the complete, general expression, Eq.~\ref{eq:semddef}.

\begin{figure}
    \centering
    \includegraphics[width=0.49\linewidth]{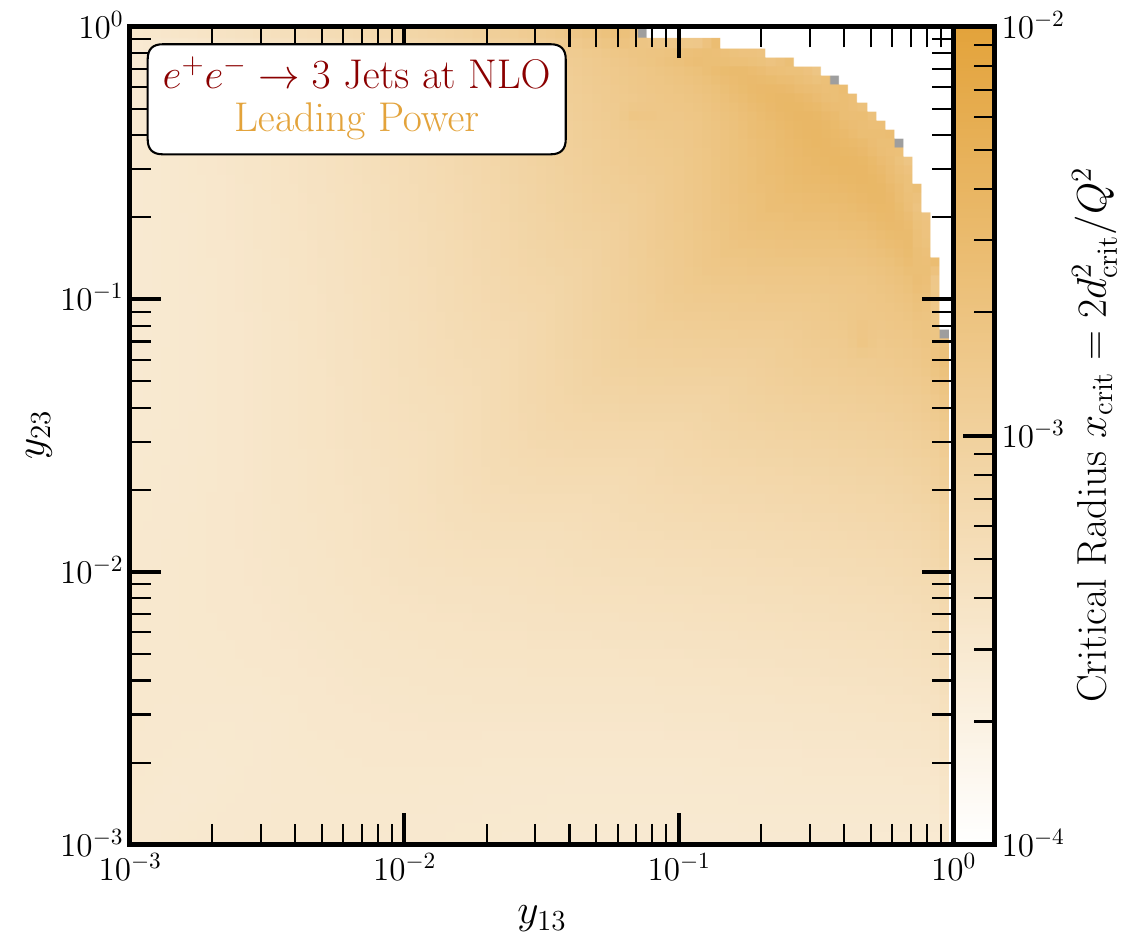}
\includegraphics[width=0.49\linewidth]{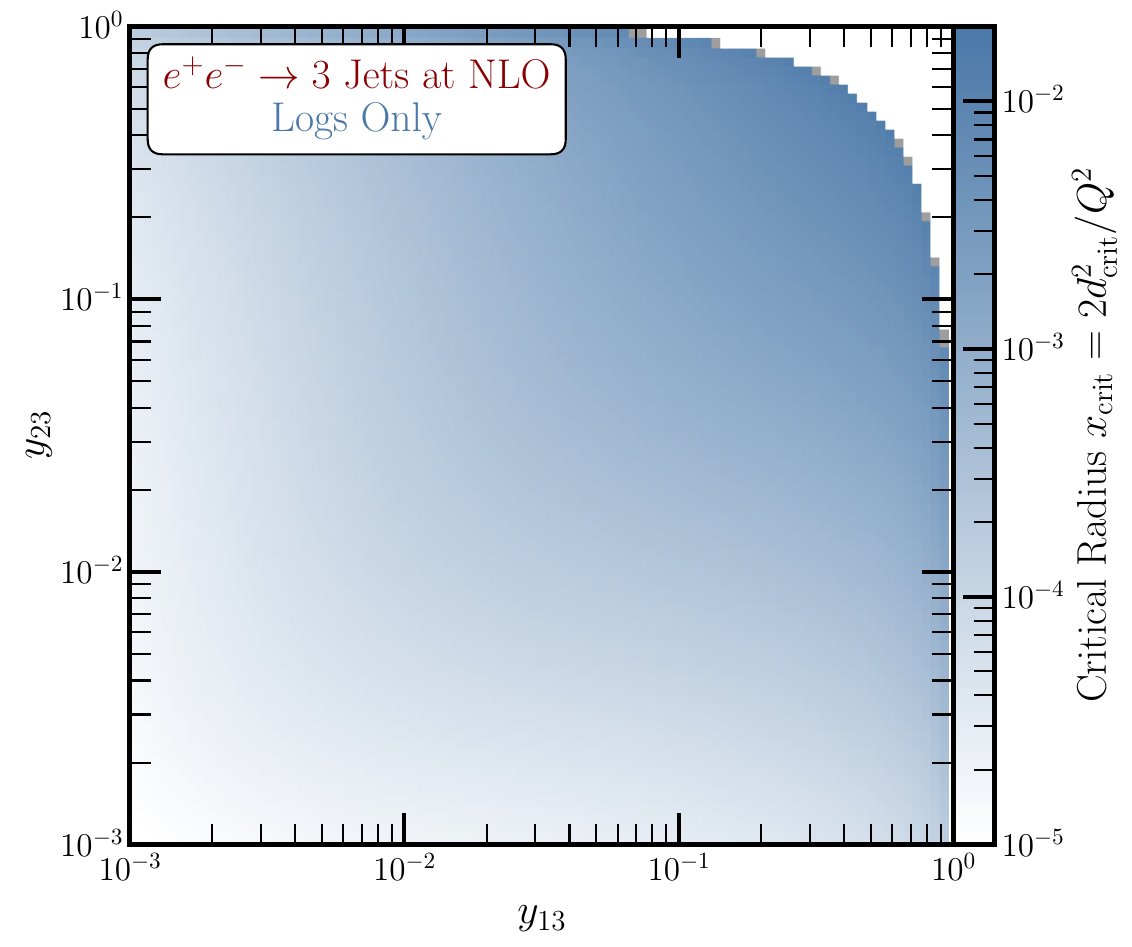}
\includegraphics[width=0.49\linewidth]{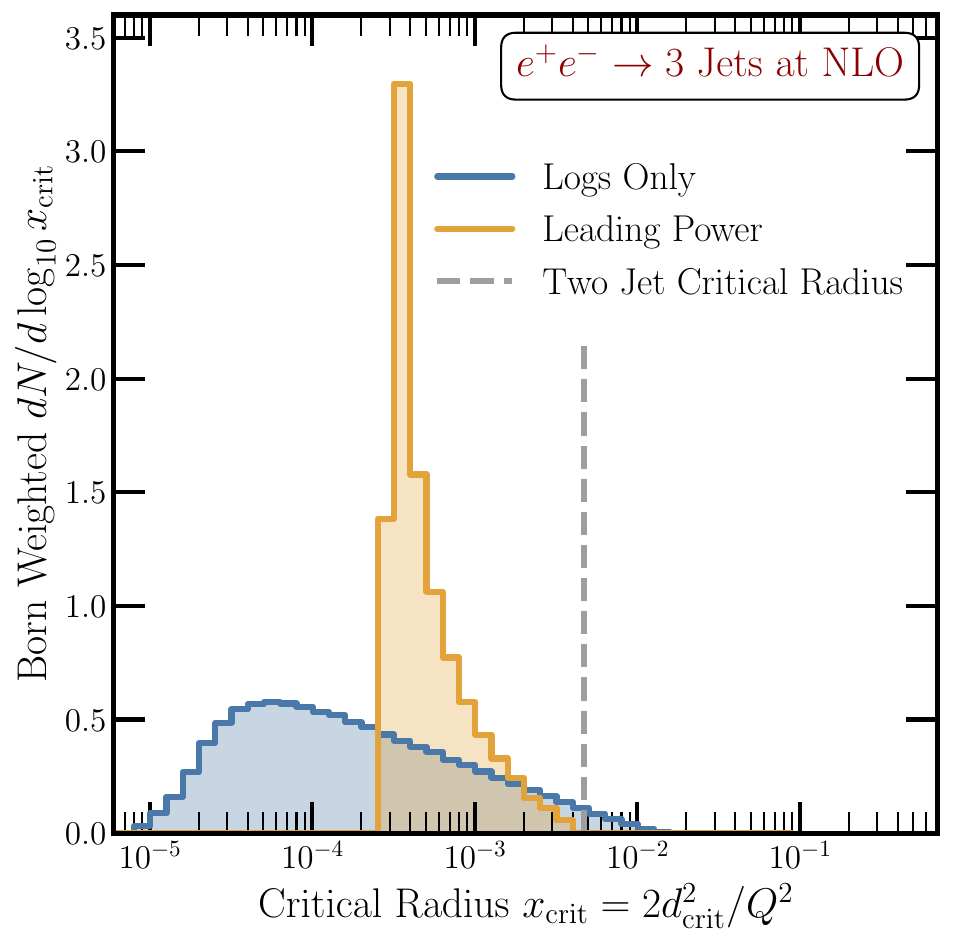}    \caption{(Top) The critical radius $x_{\rm crit} = 2d_{\rm crit}^2/Q^2$ of three jets over the Born phase space, as defined in \Eq{critical_three_jets} at leading power (left) and with logs only (right). (Bottom) The distribution of $x_{\rm crit}$ for Born events over phase space, with the $2-$jet critical radius marked.}
\label{fig:critical_maps}
\end{figure}

Unlike for two jets, the critical radius of three jets depends on where in $\Pi_0$ the event lies, through $c_1(\Pi_0)$ and $c_0(\Pi_0)$.
To the order of \Eq{critical_radius} at which the kinematic dependence first enters,
\begin{align}\label{eq:critical_three_jets}
\log\frac{Q^2}{2d_\text{crit}^2} &=\frac{1}{\sqrt{\alpha_s}}\sqrt{\frac{2\pi}{2C_F+C_A}}+\frac{\frac{3}{2} C_F+\frac{11}{12}C_A-\frac{n_fT_R}{3}}{2C_F+C_A} \\
&\hspace{0.5cm}+\frac{(C_A-2C_F)\log(1-x_3)-C_A\log(1-x_1)(1-x_2)-2C_F\log\frac{1+\sqrt{x_1}}{2\sqrt{x_1}}\frac{1+\sqrt{x_2}}{2\sqrt{x_2}}-2C_A\log\frac{1+\sqrt{x_3}}{2\sqrt{x_3}}}{2C_F+ C_A}\nonumber\\
&\hspace{0.5cm}+{\cal O}(\sqrt{\alpha_s})\,.\nonumber
\end{align}
\Fig{critical_maps} shows $x_\text{crit} = 2d_\text{crit}^2/Q^2$ over the Dalitz plane from the exact root of \Eq{critical_radius}, with the full leading power calculation and with logs only ($c_0$ set to zero).
The critical radius for $3$-jet events is lower than for 2-jet events.
Notably, the logs-only calculation underestimates the critical radius for many events. 

\section{A Smeared NLO Monte Carlo Event Generator}\label{sec:generator}

This formalism, and in particular, the generic NLO smeared differential cross section of \Eq{NLOsmear}, can be straightforwardly adapted into an event generator. 
Given a Born process on a phase space $\Pi_0$, we select a smearing radius $d$, which itself could possibly be different at each point in $\Pi_0$.
Then, to generate events:
\begin{enumerate}
    \item Sample $N_0$ $n$-parton points $\Pi_0$ from a phase space generator $p_0$. To each point, assign  
    \begin{align}
    w_0 = \frac{|\mathcal{M}_0(\Pi_0|d)|^2}{p_0(\Pi_0)}\,,
    \end{align}
    as in \Eq{weights}, as a weight.  This requires the universal coefficients $c_2$ and $c_1$ to be logarithmically correct, and requires a one-time calculation of $c_0$ to be fully correct in the soft and collinear limits.
    \item Sample $N_1$ $(n+1)$ parton points $\Pi_1$ from a phase space generator $p_1$. To each point, assign  
    \begin{align}
    w_1 = \frac{|{\cal M}_\text{R}(\Pi_1)|^2 \, \Theta(d_{\min}(\Pi_1)-d)}{ p_1(\Pi_1)}\,,
    \end{align}
    as a weight. This requires the ability to efficiently calculate and minimize distances in phase space.
    \item If desired, unweight the events using a standard accept-reject algorithm.
\end{enumerate}
The optimal ratio of $N_0$ to $N_1$ may be estimated from \Eq{variance_split}, using a short pilot run.

We have two simple phase space samplers: a ``flat sampler'' (RAMBO \cite{Kleiss:1985gy}) and a ``log sampler'', which is aware of pole and multichannel structure. Both of these samplers are described in more detail in \App{phase_space}.

\subsection{2-Jets at NLO}

\begin{figure}
    \centering
    \includegraphics[width=0.49\linewidth]{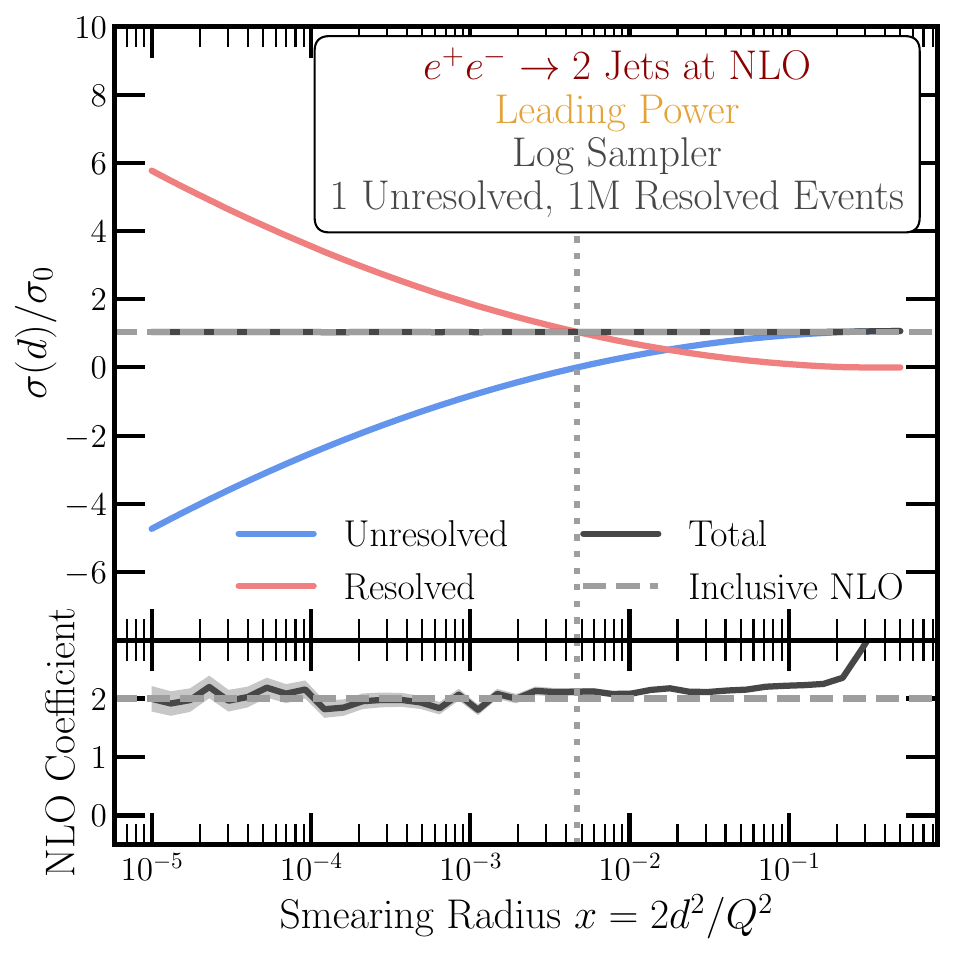}
    \includegraphics[width=0.49\linewidth]{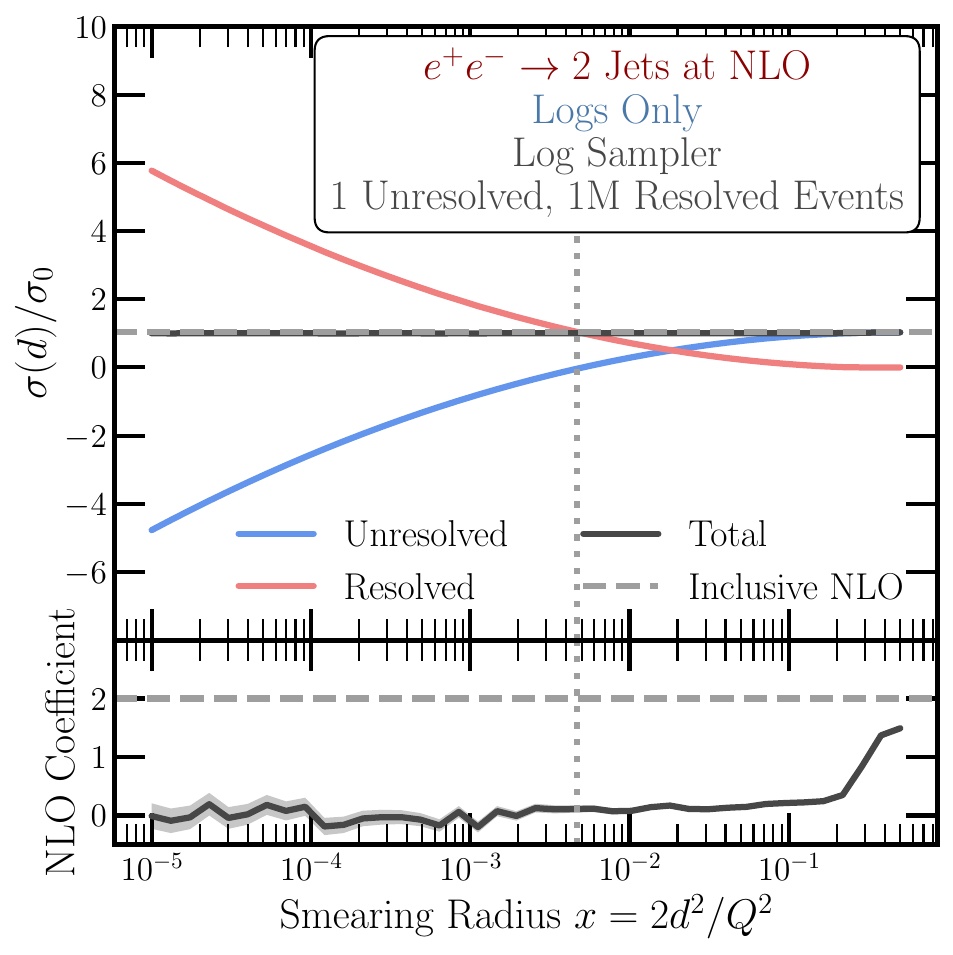}
    \includegraphics[width=0.49\linewidth]{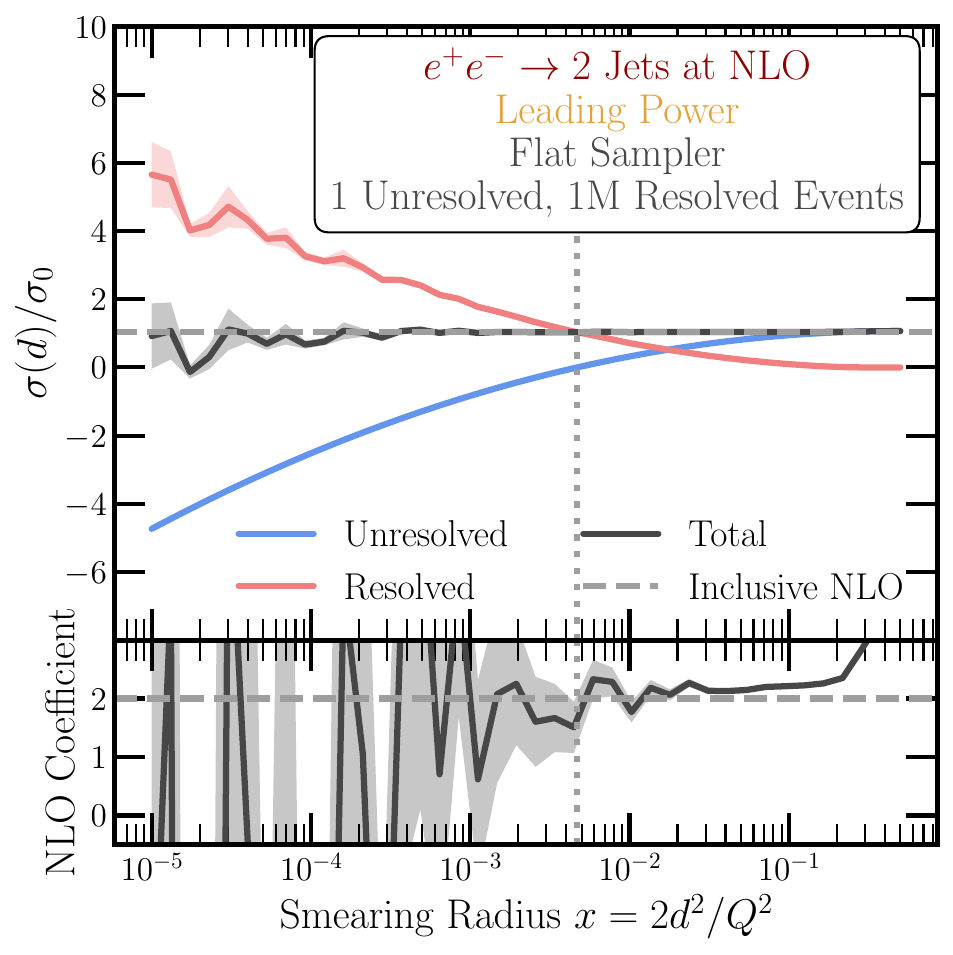}
    \includegraphics[width=0.49\linewidth]{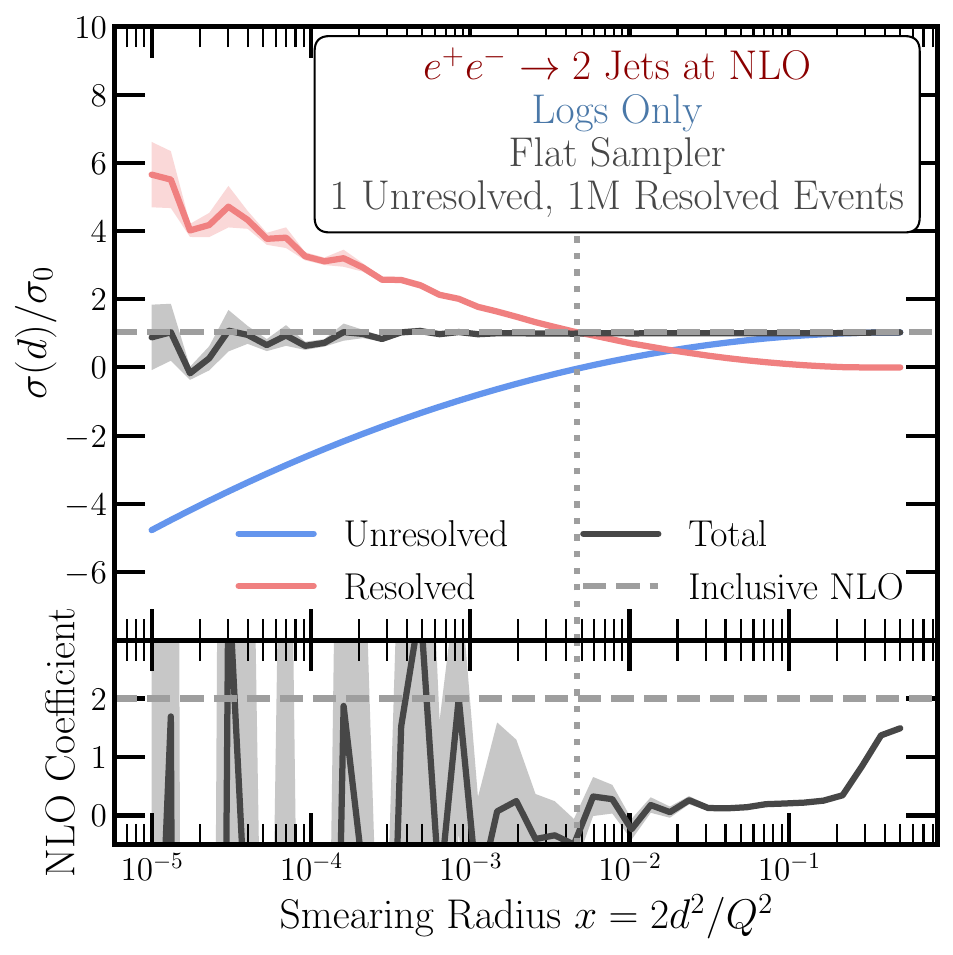}
    \caption{The smeared two-jet cross section at NLO over the Born cross section against the smearing radius $x = 2d^2/Q^2$: the unresolved piece (blue), the resolved piece (red) and their sum (black), against $1+\alpha_s/\pi$ (dashed), with the coefficient of $\alpha_s/2\pi$ in the sum below. Left: leading power (including $c_0$); right: logs only (no $c_0$). Top: log sampler; bottom: flat sampler. The dotted line is the critical radius of Leading Power. With logs-only the sum lies below $1+\alpha_s/\pi$.}
    \label{fig:two_jet_cross_section}
\end{figure}

We build this generator first for $e^+e^- \to 2$ jets at $Q = m_Z$ and $\alpha_s(m_Z) = 0.118$.
We show the two pieces of \Eq{sum_rule} against the smearing radius in \Fig{two_jet_cross_section}.
When $c_0$ is included (the left column), their sum over the Born cross section is $\sigma_\text{NLO} = 1+\alpha_s/\pi$ at every radius by \Eq{sum_rule}, up to a power correction at large $d$, with the cost being that the sample variance increases as $d \to 0$ (though barely so, with the log sampler).
Without $c_0$, the convergence is off by a constant.
Below the critical radius the unresolved piece is negative, and above it both pieces are positive.

\begin{figure}
    \centering
    \includegraphics[width=0.49\linewidth]{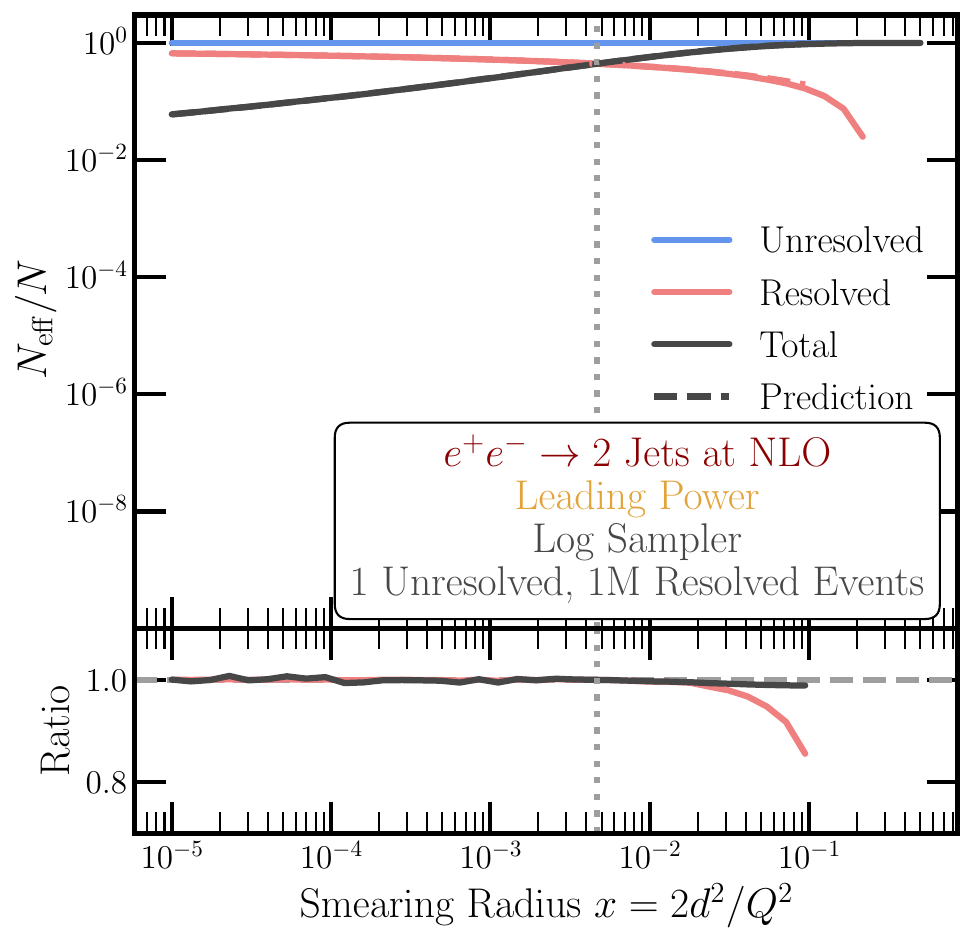}
    \includegraphics[width=0.49\linewidth]{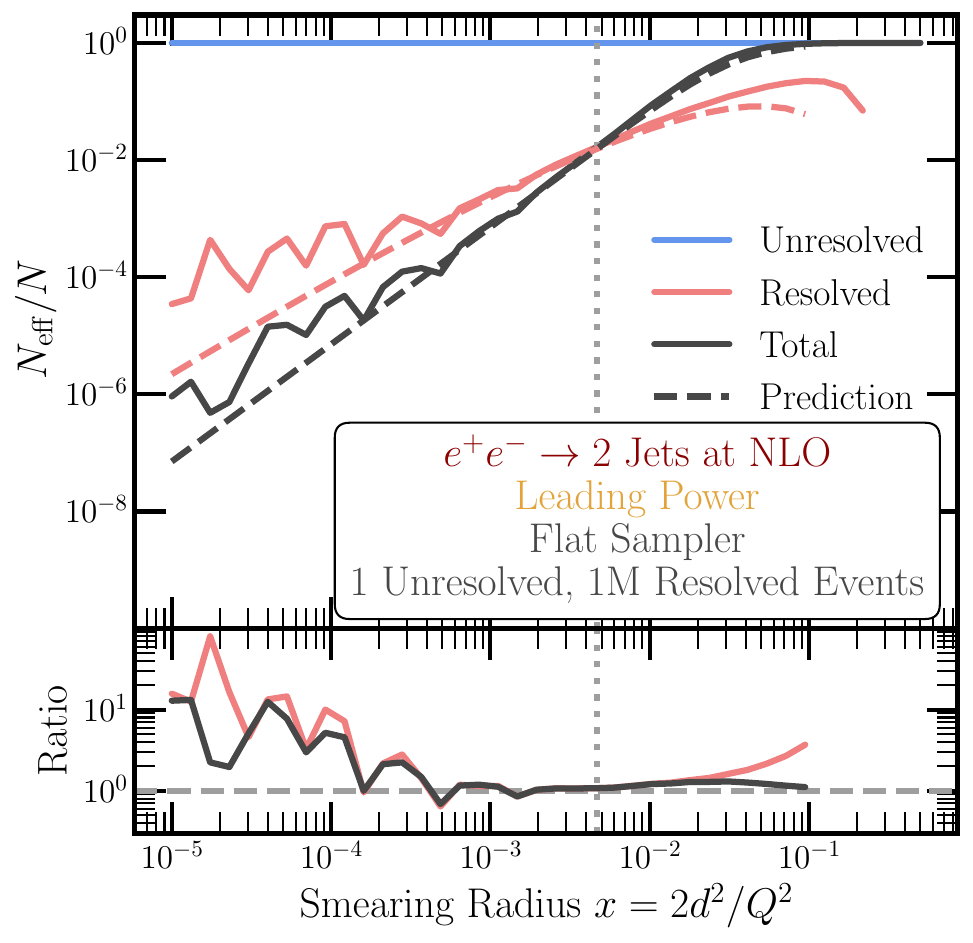}
    \caption{The effective sample size over the number of events for the two-jet pieces of \Fig{two_jet_cross_section} at leading power: \Eq{neff} of the unresolved sample of one event (blue), of the resolved sample of $10^6$ events (red), and the total NLO 2-jet sample (black). These are empirical distributions corresponding to the errorbands of \Fig{two_jet_cross_section}. Left: log sampler; right: flat sampler. The dotted line is the critical radius. The predictions of \Sec{two_jets} are shown as dashed lines. }
    \label{fig:two_jet_neff}
\end{figure}

Beyond the cross section itself, we are interested in how efficiently the generator estimates it.
\Fig{two_jet_neff} shows the effective sample size $N_{\rm eff}/N$ for the unresolved sample (blue), the resolved sample (red), and the generator as a whole (black).
These correspond to the empirical errorbands of \Fig{two_jet_cross_section}.
For two jets the unresolved sample is a single point, so its weight is known exactly and $\text{Var}[w_0] = 0$.
Following \Eq{variance_split}, we therefore spend only 1 event on it, with the rest coming from the resolved piece.
The generator therefore is dominated by the resolved sample's variance: at large radius, where almost nothing is resolved, it is nearly perfect, while below the critical radius, where $\sigma_1(d)$ exceeds $\sigma(d)$, it falls below the resolved sample.
How fast it falls depends on the sampler.
The log sampler is almost a perfect sampler for the resolved emission, missing it only at relative order $1/L$, so the generator's deficit $N/N_\text{eff} - 1$ grows only as $L^3$, as in \Eq{n_eff_2jet}.
The flat sampler captures no structure and falls significantly faster.

\subsection{3-Jets at NLO}

We next build our generator for $e^+e^-\to3$ jets, at the same $Q$ and $\alpha_s$ and with $n_f = 5$, with the matrix elements normalized as in \App{matrix_elements}.
The three-parton weight is \Eq{nlo_logs} with the coefficients of \Sec{three_jets}, and the four-parton weight is the matrix element of \App{matrix_elements} outside the radius, with $d_{\min}(\Pi_1)$ found by minimizing \Eq{semddef} over $\Pi_0$ numerically (\App{numerics}).
As in any NLO three-jet calculation, the Born level needs a resolution cut.
We remove the ball $x_\text{cut} = 2d_\text{cut}^2/Q^2 = 10^{-2}$ around the back-to-back $q\bar q$ pair, and draw $10^7$ events of each multiplicity with the log sampler.  We note that in practice, this is a very large cut value.  Here, we use this cut value to more clearly illustrate various observables' sensitivity to it, and not as a recommendation for a high precision study.

We compare nine event shapes and observables with EVENT2~\cite{Catani:1996vz,Catani:1996jh}: thrust $\tau$ \cite{Brandt:1964sa,Farhi:1977sg}, the $C$-parameter \cite{Parisi:1978eg,Donoghue:1979vi}, heavy jet mass $\rho_H$, total and wide jet broadenings $B_T$ and $B_W$ \cite{Rakow:1981qn,Ellis:1986ig,Catani:1992jc}, the JADE three-jet resolution $y_3$ \cite{JADE:1986kta}, the energy-energy correlator (EEC) \cite{Basham:1978bw}, the event-wide Les Houches angularity~\cite{Larkoski:2014pca,Gras:2017jty,Banfi:2004yd} about the thrust axis, and the event isotropy~\cite{Cesarotti:2020hwb,Atzori:2026blf}.
EVENT2 has a very small resolution cut to define $3$-jet events, on the  order of $x_{\rm cut} \sim 10^{-8}$, far below any resolution we consider, so it serves as an NLO baseline for comparison.
We emphasize that we only use EVENT2 as a point of comparison and nothing more; smearing and subtraction are physically different, and we do not claim that our method is a replacement for the EVENT2 generator or similar generators.

\begin{figure}
    \centering
    \includegraphics[width=0.49\linewidth]{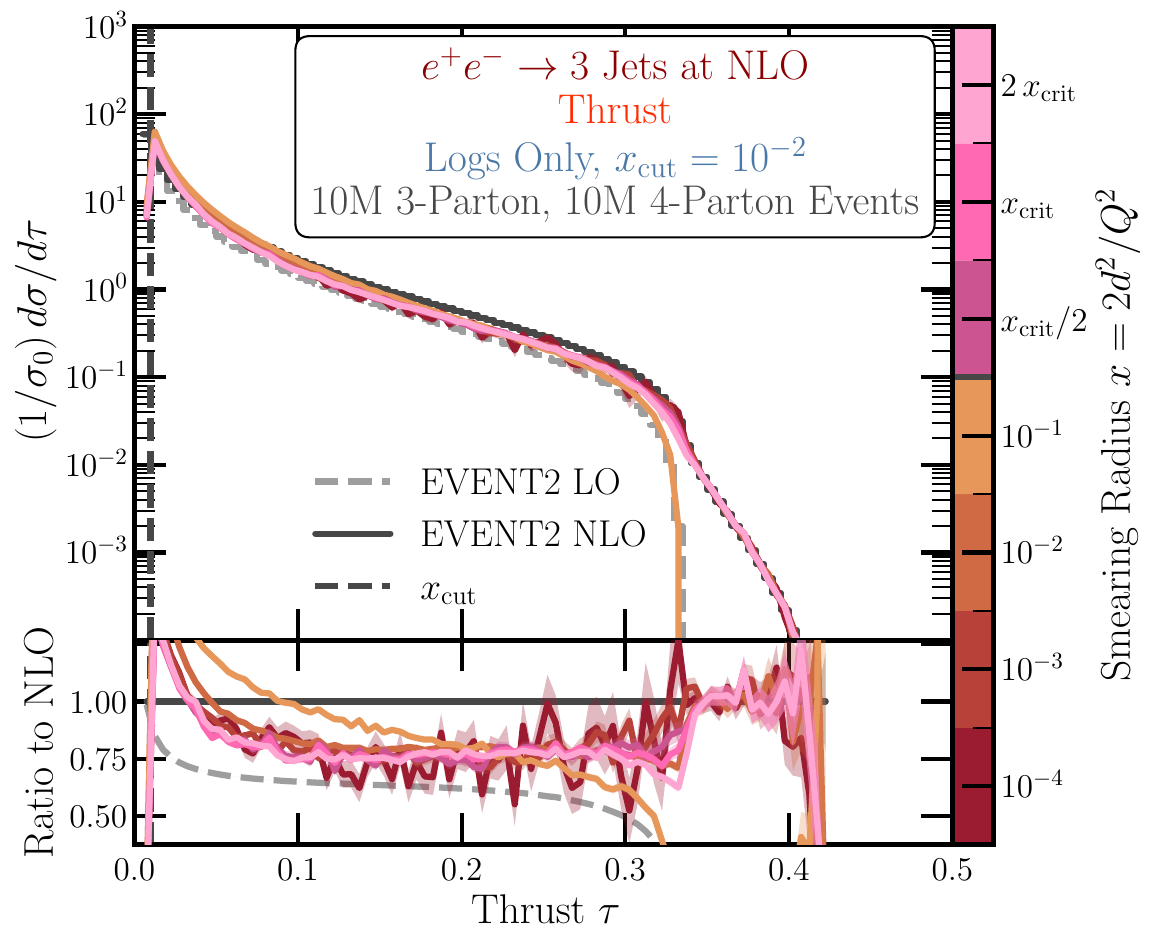}
    \includegraphics[width=0.49\linewidth]{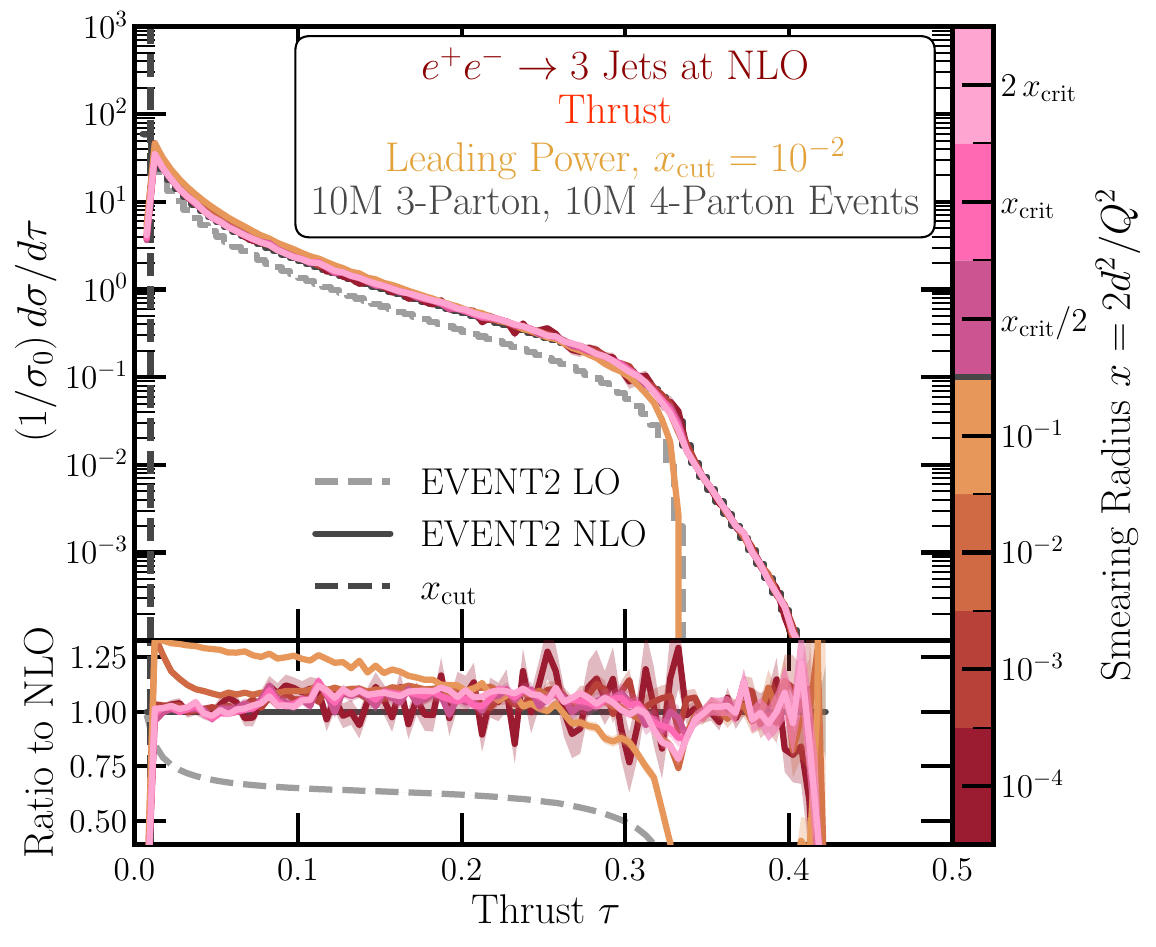}
    \caption{The NLO thrust distribution of the smeared three-jet generator, normalized to the Born cross section, against EVENT2 at LO and NLO, with its ratio to EVENT2 at NLO below, where the light gray curve is EVENT2 at LO over NLO, for $x_\text{cut} = 10^{-2}$: (left) logs only, (right) leading power. In red through orange, constant values of the smearing radius $x = 2d^2/Q^2$  are chosen, and in pink, multiples of the phase-space dependent critical radius $x_\text{crit}$ are chosen. Bands are the sample variance per bin. The dashed vertical line, labeled $x_\text{cut}$ is the largest value the shape takes at a three-parton point inside the ball removed by the cut ($\tau = x_\text{cut}$ for thrust). }
    \label{fig:3j_thrust}
\end{figure}

\begin{figure}
    \centering
    \includegraphics[width=0.49\textwidth]{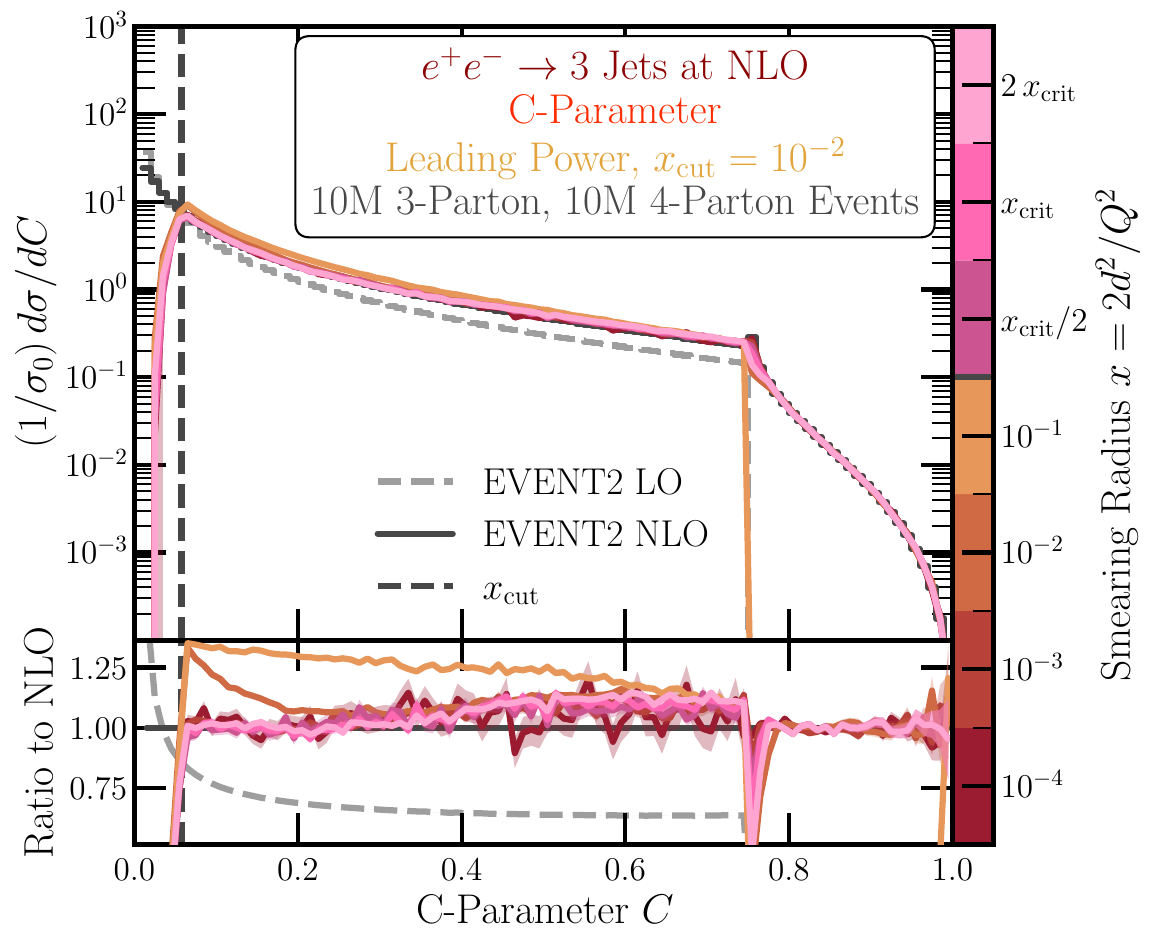}
\includegraphics[width=0.49\textwidth]{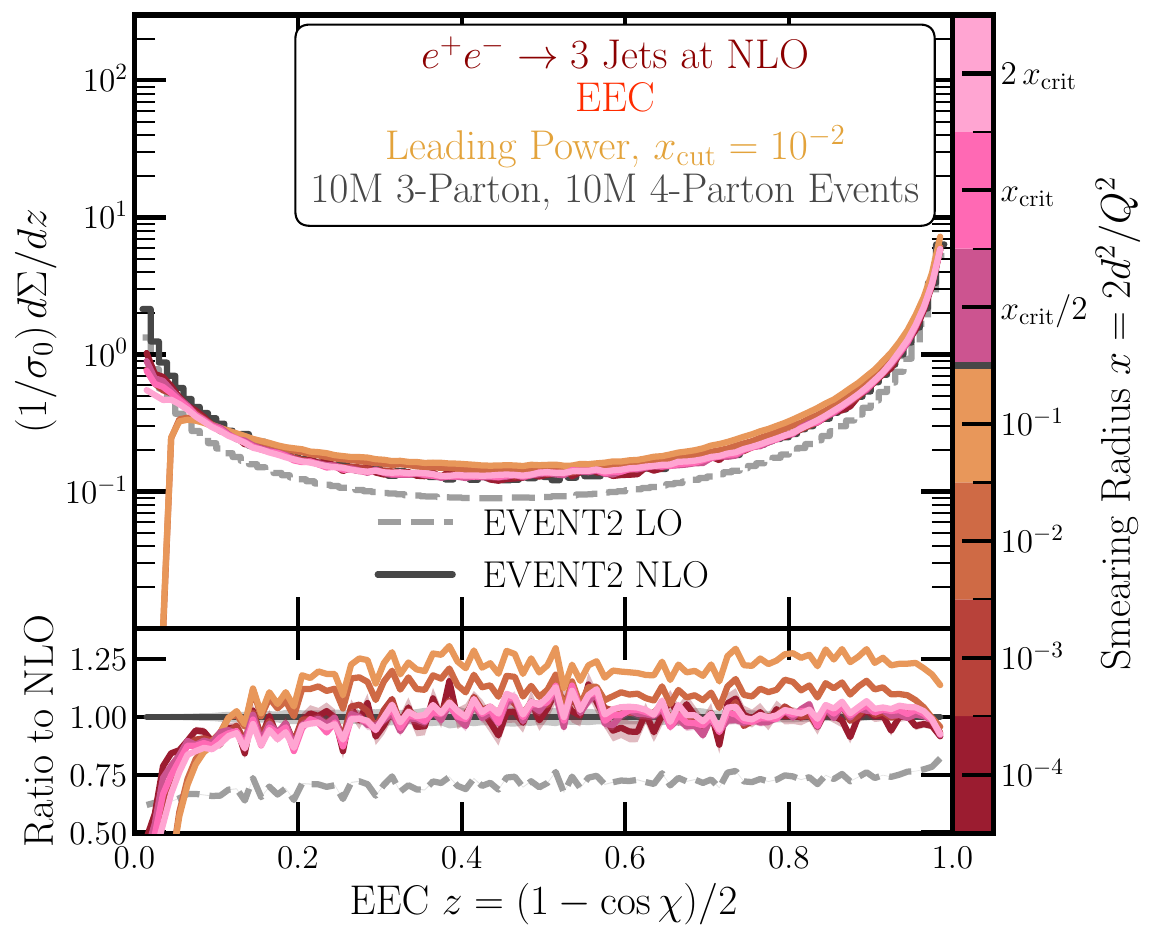}\\
\includegraphics[width=0.49\textwidth]{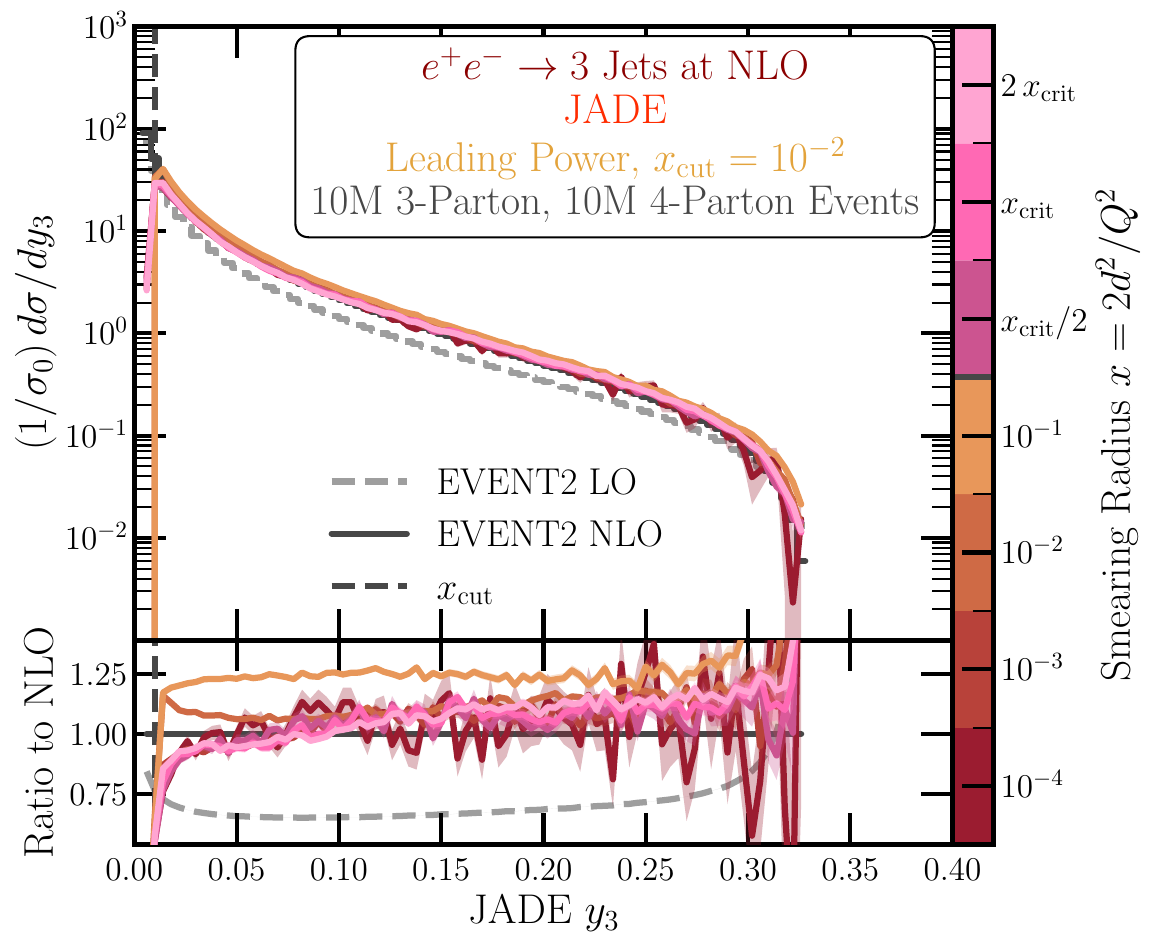}
\includegraphics[width=0.49\textwidth]{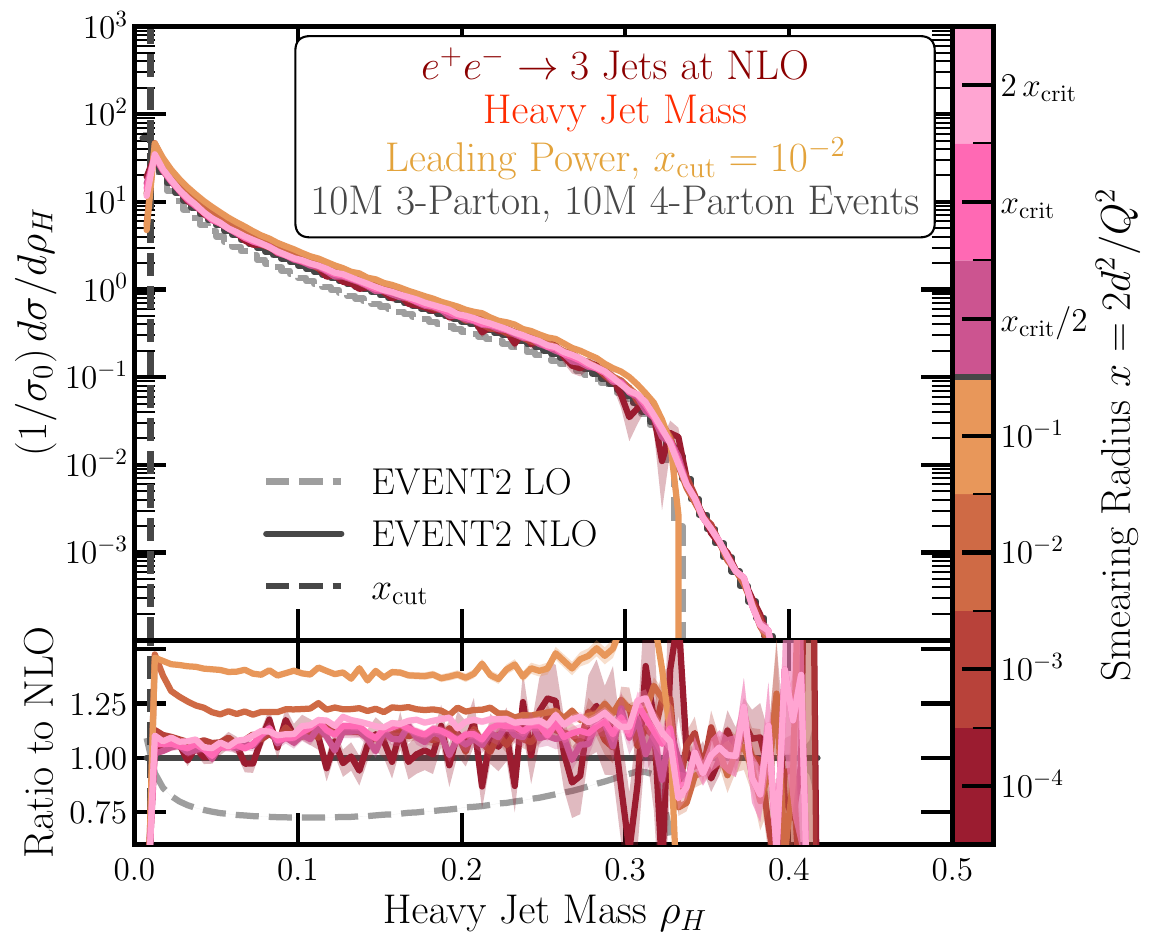}
    \caption{As in the right panel of \Fig{3j_thrust}: (top left) the $C$-parameter, (top right) the EEC, (bottom left) the JADE three-jet resolution $y_3$, and (bottom right) the heavy jet mass $\rho_H$, at leading power.}
    \label{fig:3j_c_parameter}
\end{figure}




\begin{figure}
    \centering
    \includegraphics[width=0.49\textwidth]{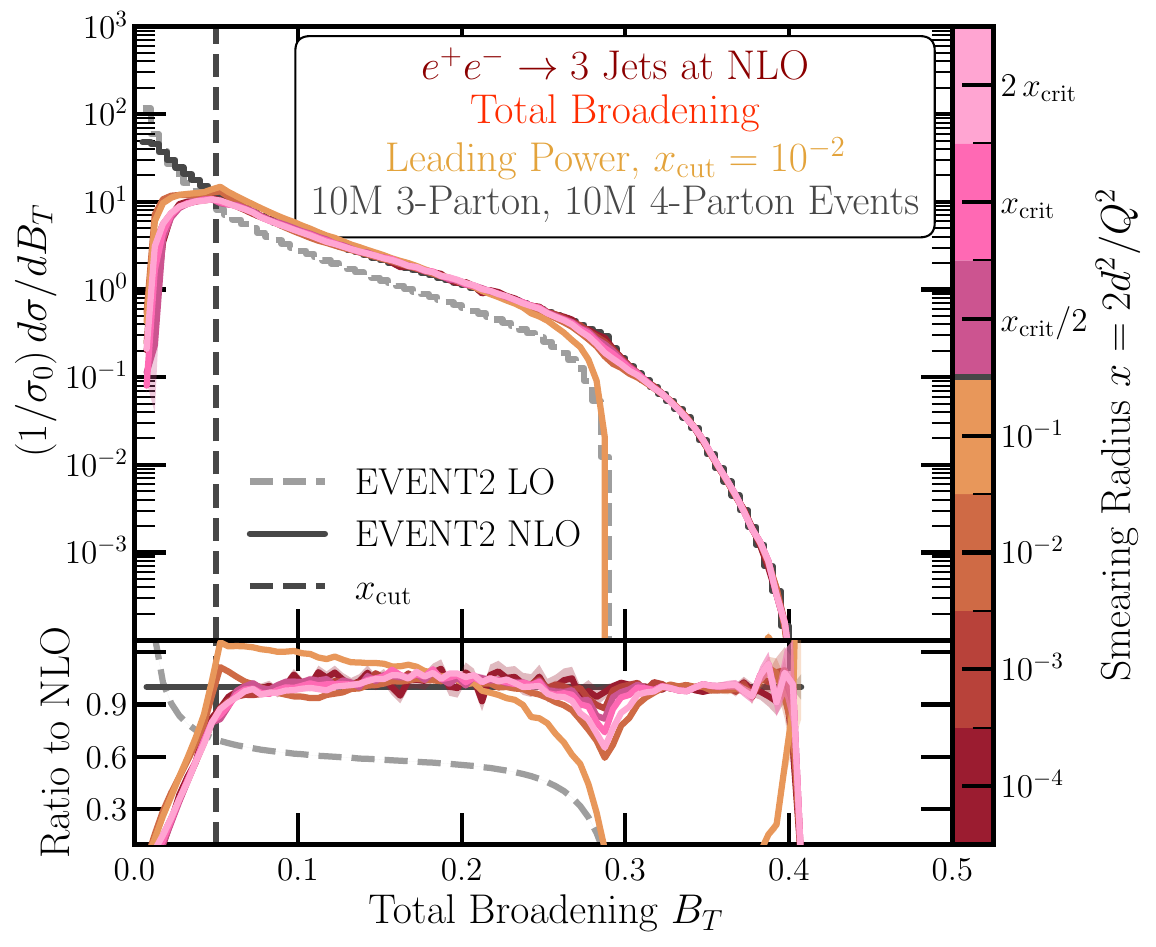}
    \includegraphics[width=0.49\textwidth]{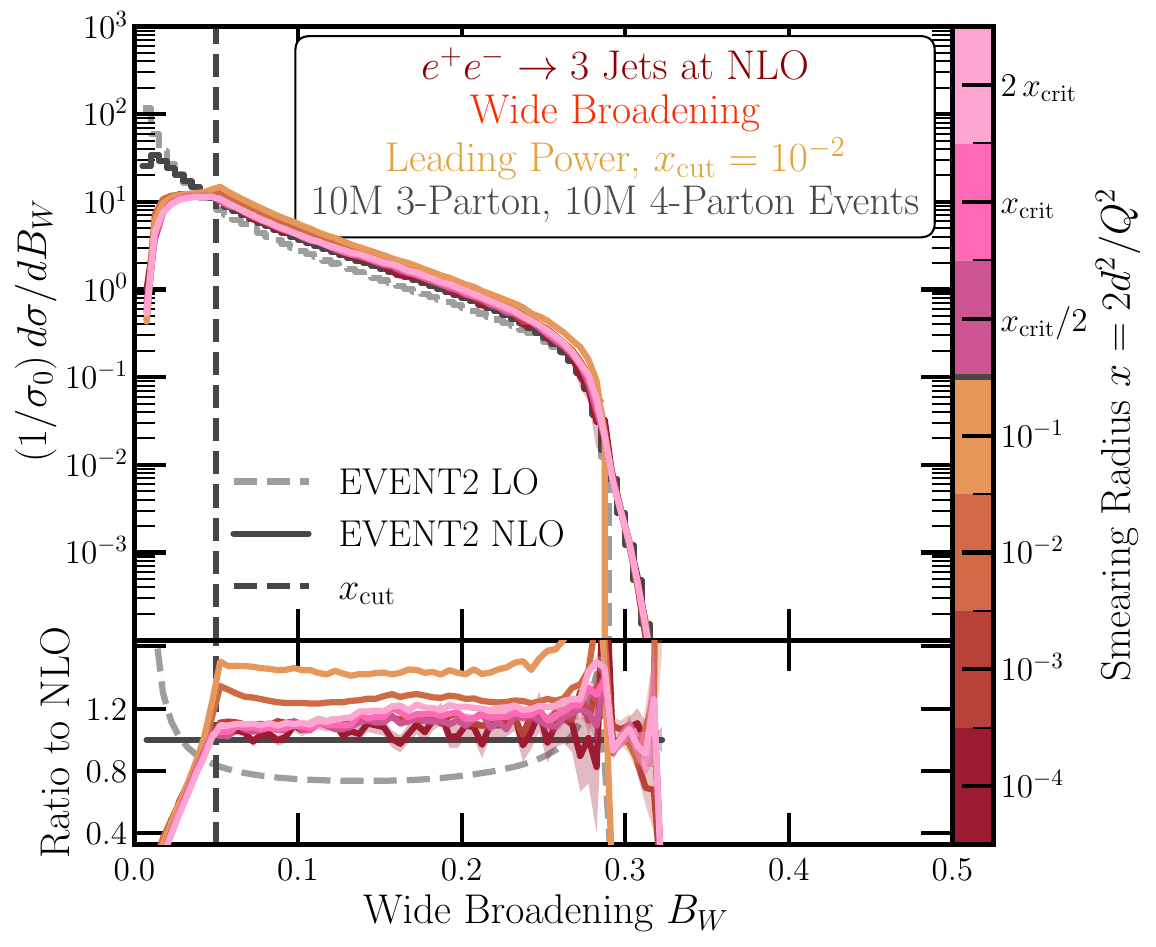}\\
    \includegraphics[width=0.49\textwidth]{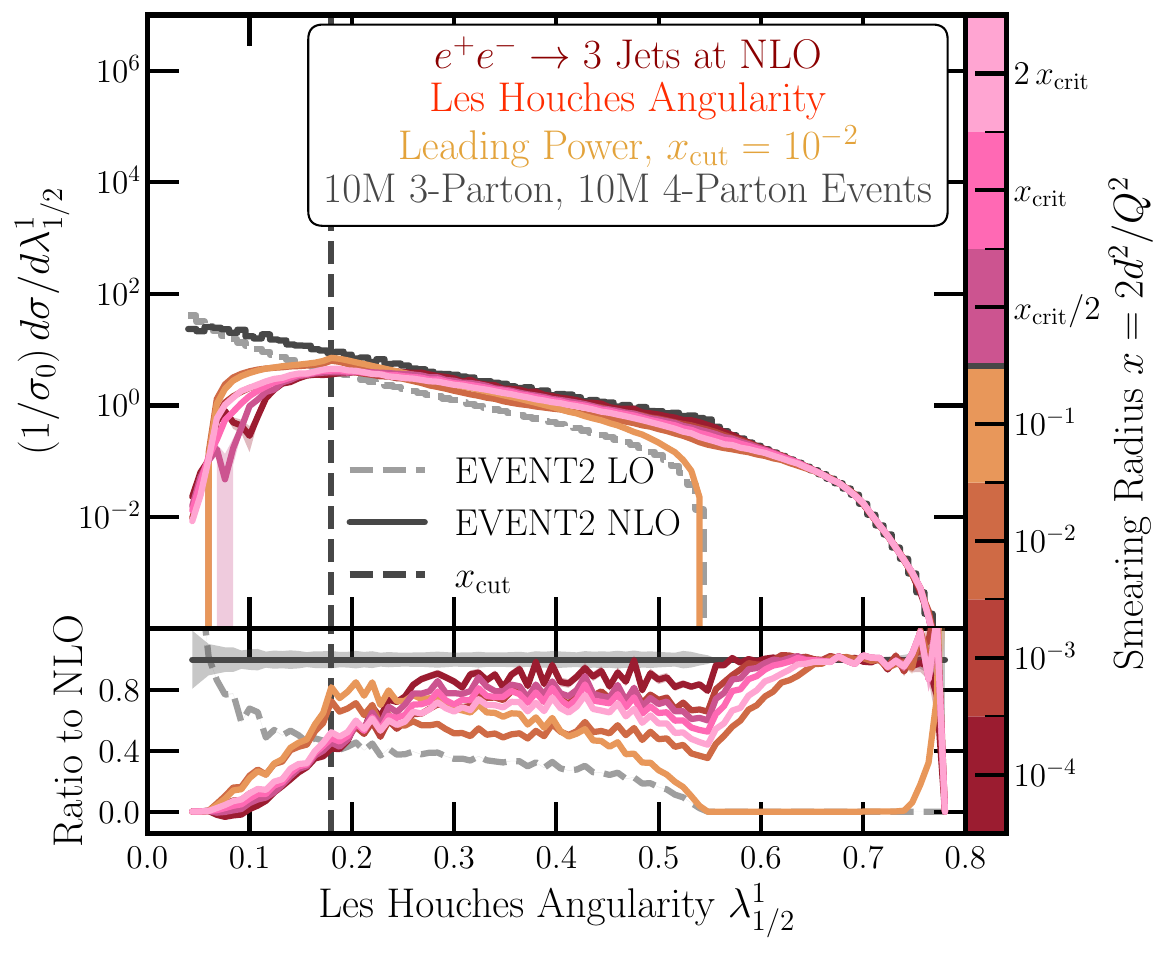}
    \includegraphics[width=0.49\textwidth]{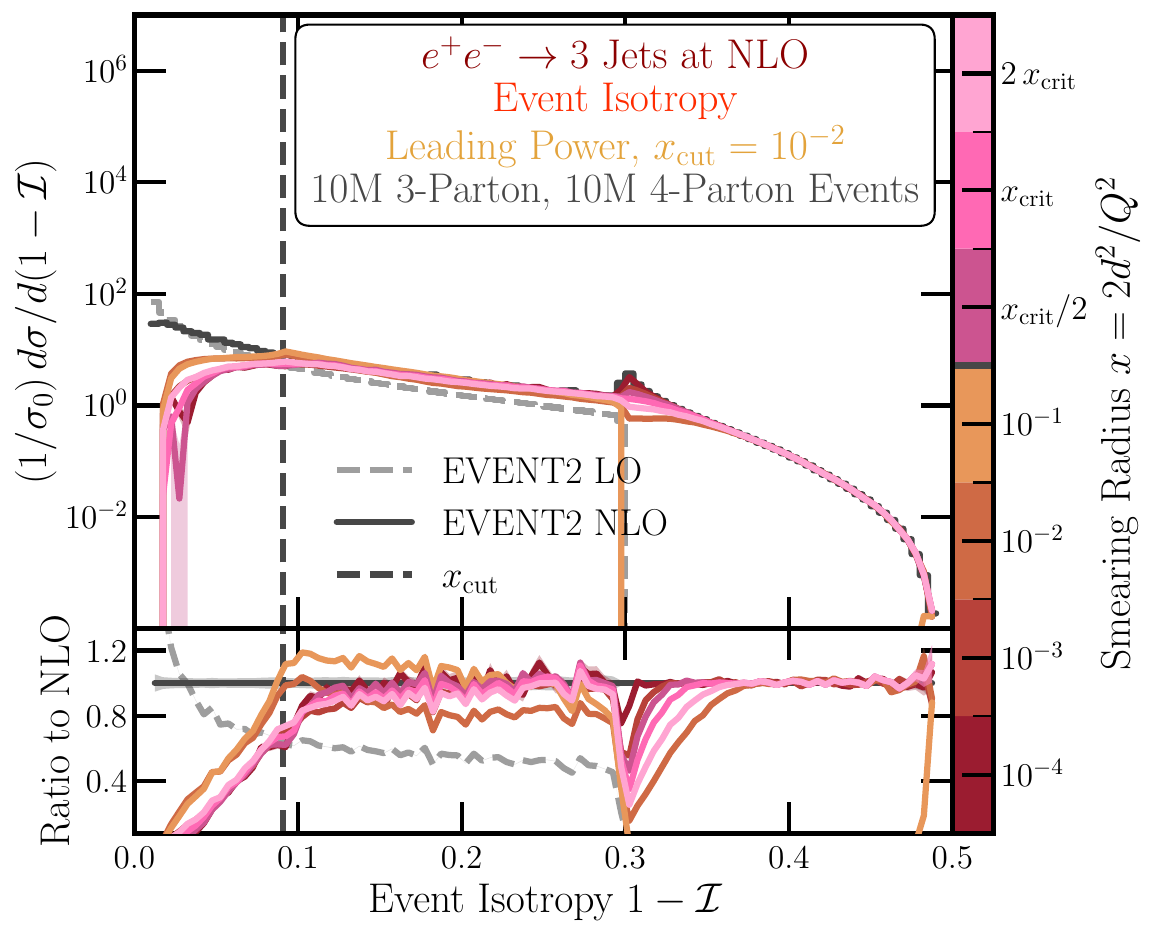}
    \caption{As in the right panel of \Fig{3j_thrust}: (top left) the total broadening $B_T$, (top right) the wide broadening $B_W$, (bottom left) the Les-Houches angularity $\lambda_{1/2}^1$, and (bottom right) the event isotropy ${\cal I}$, at leading power.}
    \label{fig:3j_total_broadening}
\end{figure}




In Figs.~\ref{fig:3j_thrust}--\ref{fig:3j_total_broadening}, we show the distributions at several radii over the full range of each observable.
We show both constant choices of $d$ as well as the phase-space dependent multiples of $d_{\rm crit}(\Pi_0)$ of \Eq{critical_three_jets}.
In all cases, the observables tend to approach the EVENT2 value as $d \to 0$, while the sample bin variances tend to increase as $d \to 0$, as expected. 
For thrust, singled out in \Fig{3j_thrust}, we show both the leading power and the universal logs-only (no $c_0$) calculations for the sake of comparison, and show the leading power only for all other observables in \Figs{3j_c_parameter}{3j_total_broadening}. 
For each observable, the $x_{\rm cut}$ regulator distorts the distribution slightly in the IR region.
We indicate this by a dashed vertical line, which is the largest value of the observable achieved by a three-parton phase space point that was cut away.
The thrust, heavy jet mass, the JADE jet rate, and the $C$-parameter scale linearly in $x_{\rm cut}$, the broadenings and isotropy scale as $x_{\rm cut}^{1/2}$, and the Les Houches Angularity scales as $x_{\rm cut}^{1/4}$.
For the EEC, there is no such value, as soft emissions inside the ball contribute at every angle, and instead the cut lowers the distribution everywhere.

\begin{figure}
    \centering
    \includegraphics[width=0.55\linewidth]{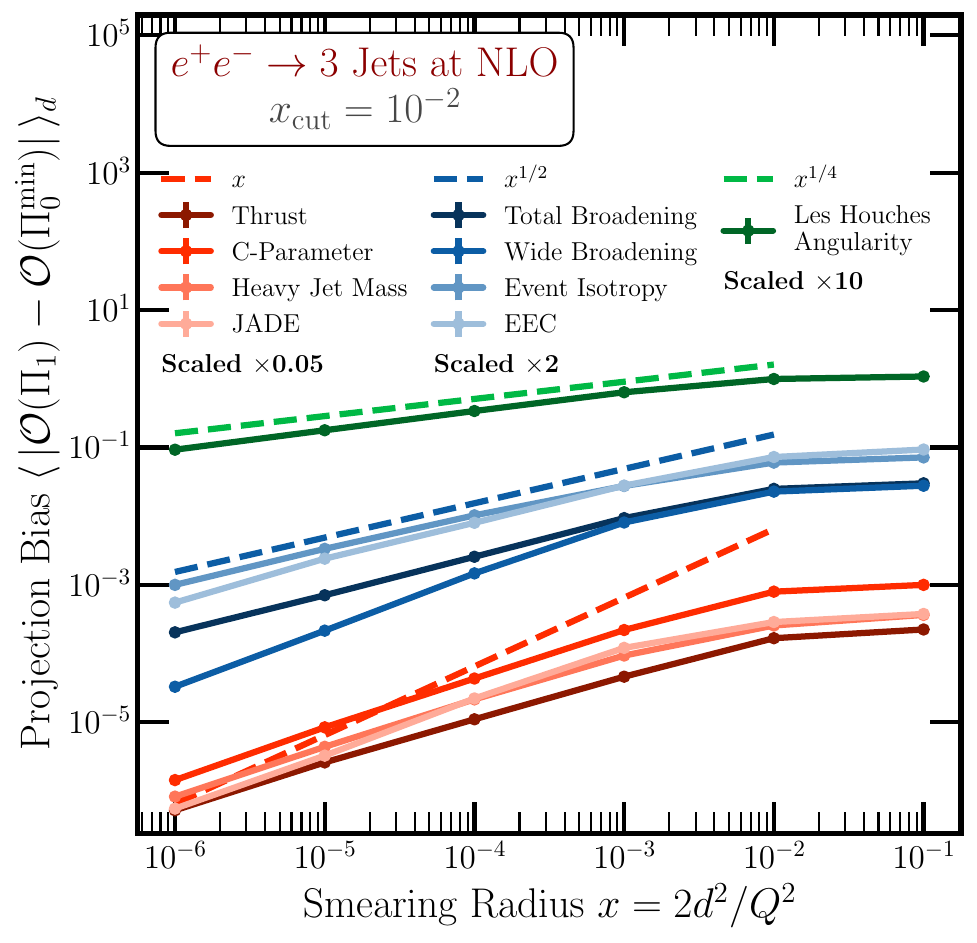}
    \caption{The ``projection bias'' due to smearing each observable at NLO as predicted by \Eq{observable}, as a function of the smearing radius. Each observable is colored and grouped by its respective H\"older exponent, and the bias indeed respects the bounds expected by metric scaling  (\Eq{observable_bound}). Note that the relative height on the ordinate axis is scaled for each group of observables ($\times 0.05$, $\times 2$, and $\times 10$ respectively) for ease of visualization.}
    \label{fig:shape_convergence}
\end{figure}

The difference to EVENT2 comes from two sources:
First, the bias of \Eq{observable}, which is a fundamental aspect of smearing due to events being projected.
Second, our leading power approximation of $c_0(\Pi_0,d)$ where the $d$-dependence is neglected, which is \emph{in principle} calculable.
The $c_0$ term has quite a drastic effect, as the logs-only universal distributions tend to be quite off, as seen in \Fig{3j_thrust}.
However, both these biases are expected to vanish as $d \to 0$.
Following \Sec{power_corrections}, we expect the second bias to scale as $\cO(d^2 \log d^2)$, as it does for two jets in \Eq{two_jet_power}.
The first bias depends on the observable: by \Eq{observable_bound} it can be as large as $d \sim x^{1/2}$ for an observable that is Lipschitz in the SEMD, and larger still for one that is only H\"older continuous, like the Les Houches Angularity.
We present these projection biases in \Fig{shape_convergence} as a function of the smearing radius for each observable.
Here, we take the expectation value of each observable over $\mathcal{O} \gtrsim x_{\rm cut}^{1/2\beta}$ as a proxy for the expectation value for the entire observable, but in principle \Eq{observable} holds bin-by-bin as well.
The bounds are well-respected for each class of H\"older exponent, and the bias clearly shrinks as $d \to 0$ with the respective power law.\footnote{For many of these observables, they are not exactly Lipschitz in the SEMD, but rather the highly-correlated EMD, so the bounds are not expected to be perfect.}
These bias computations are exact in $d$, as they depend only on the real emission tree matrix elements.
The remaining difference to EVENT2 is then solely due to power corrections in $c_0$.

We also note that smearing has regulated infrared divergences and non-analyticities such as Sudakov shoulders and other kinks at NLO.
For instance, the $C$-parameter infamously has a double logarithmic divergence at $C = \frac{3}{4}$~\cite{Catani:1998sf} at NLO, as soft or collinear emissions can push $C$ slightly above $\frac{3}{4}$ while the virtual correction only lives at exactly $\frac{3}{4}$.
With smearing, every four-parton event within $d$ of the three-parton phase space is assigned the value $C(\Pi_0) \leq \frac{3}{4}$ of its projection, rendering all matrix elements finite and cutting off logarithms.
At large $d$, fewer real emissions are resolved and the distribution begins to hug the same $C = \frac{3}{4}$ bound as the LO distribution, and at small $d$ the divergence begins to return.

\section{\texorpdfstring{$e^+e^-\to 2$}{e+e- to 2} Jets at NNLO}\label{sec:nnlo}

We now apply the NNLO smearing of \Sec{nnlo_smearing} to $e^+e^-\to$ hadrons with two partons at Born level, where $d_{0,\min}(\Pi)$ is the distance of $\Pi$ to the back-to-back $q\bar q$ pair.
We write the two radii as $x_0 \equiv 2d_0^2/Q^2$ and $x_1 \equiv 2d_1^2/Q^2$, as in \Eq{log_variables}, and $L_i \equiv \log(1/x_i)$.\footnote{In this section, $x$ are normalized radii, not energy fractions.}
The smeared cross section should equal the total cross section for all choices of $x_0$, $x_1$~\cite{Chetyrkin:1979bj,Dine:1979qh,Celmaster:1979xr}:
\begin{align}\label{eq:sigma_total}
\frac{\sigma_\text{NNLO}}{\sigma_0} = 1 + \frac{3}{2}C_F\,\frac{\alpha_s}{2\pi} + \left(\frac{\alpha_s}{2\pi}\right)^2\left[-\frac{3}{8}C_F^2 + C_FC_A\left(\frac{123}{8} - 11\zeta_3\right) + C_Fn_fT_R\left(-\frac{11}{2} + 4\zeta_3\right)\right] + {\cal O}(\alpha_s^3)\,,
\end{align}
 Instead of a general analysis at NNLO, we restrict ourselves to two jets, which lets us recycle many results from earlier.
The smeared matrix element on NNLO phase space for $e^+e^-\to$ two jets is precisely the smeared matrix element on NLO phase space for $e^+e^-\to$ three jets at radius $d_1$, and the smeared matrix element on NLO phase space for two jets is that on LO phase space for three jets, augmented by the cut $d_{0,\min}(\Pi_1) > d_0$.
The only truly novel piece is the smeared matrix element on LO phase space at NNLO, the two-parton weight $|{\cal M}_0(\Pi_0|d_0)|^2$, which we construct now.

\subsection{The Two-Parton Weight at Two Loops}\label{sec:nnlo_two_parton}

 To construct it, we note that this matrix element factorizes to all orders in perturbation theory in the limit of small smearing radius~\cite{Larkoski:2025pai}:
\begin{align}
|{\cal M}_0(\Pi_0|d_0)|^2 &= H(Q^2)\int d(d_q^2)\, d(d_{\bar q}^2)\, d(d_S^2)\, \Theta(d_0^2-d_q^2-d_{\bar q}^2-d_S^2)\, J(d_q^2)\, J(d_{\bar q}^2)\, S(d_S^2)\,.
\end{align}%
Here, $H(Q^2)$ is the hard function, describing virtual corrections to $e^+e^-\to$ two jets, $J(d^2)$ is a jet function, describing the emission of unresolved collinear radiation in one jet, and $S(d^2)$ is the soft function, describing the emission of unresolved soft radiation; $d_q^2$, $d_{\bar q}^2$ and $d_S^2$ are the contributions of the collinear radiation of each jet and of the soft radiation to $d_{0,\min}^2(\Pi)$.

The hard function through two loops has been known for a long time~\cite{Becher:2006mr}.
The jet function is similarly easy, as it reduces to the well-known thrust jet function~\cite{Becher:2006qw}.
In the collinear limit, in the back-to-back configuration, the SEMD reduces to, for a split jet $J$:
\begin{align}
\text{SEMD}_\text{coll,b2b} = \sum_{i<j\in J} \frac{E_iE_j\theta_{ij}^2}{2} = \frac{s}{2}\,.
\end{align}
This follows from \Eq{coll_semd} with $A_k = 1$ and ${\cal V}_k = 0$ for back-to-back hard partons, as the number of emissions does not change the analysis, and is identical to thrust (up to an overall factor) in the collinear limit.
%

By contrast, the soft function is non-trivial.
The expression of the SEMD in the soft limit for back-to-back jets is
\begin{align}
\text{SEMD}_\text{soft,b2b} 
&=2Q\sum_{i\in S} E_i\min\left[
1-\cos\frac{\theta_i}{2},1-\sin\frac{\theta_i}{2}
\right]\,,
\end{align}
where $\theta_i$ is the angle of the soft particle to one of the hard jets.
This differs from, but is similar to, thrust, which is the energy mover's distance of the event to two-parton phase space~\cite{Komiske:2019fks}, and which in the soft limit takes the form:
\begin{align}
\tau_\text{soft,b2b} 
=Q\sum_{i\in S}E_i\min\left[
\cos^2\frac{\theta_i}{2},\sin^2\frac{\theta_i}{2}
\right]\,.
\end{align}
%
%

This suggests a method for maximally recycling results from the literature.
We explicitly add and subtract the factorization theorem for thrust from the factorization theorem of the SEMD to produce:
\begin{align}\label{eq:thrust_subtraction}
|{\cal M}_0(\Pi_0|d)|^2 &= H(Q^2)\int d(d_1^2)\, d(d_2^2)\, d(d_S^2)\, \Theta(d^2-d_1^2-d_2^2-d_S^2)\, J(d_1^2)\, J(d_2^2)\, \left[\tilde S(d_S^2)+\left(
S(d_S^2)-\tilde S(d_S^2)
\right)\right]\nonumber\\
&=|{\cal M}_0(\Pi_0|\tau)|^2+H(Q^2)\int d(d_1^2)\, d(d_2^2)\, d(d_S^2)\, \Theta(d^2-d_1^2-d_2^2-d_S^2)\, J(d_1^2)\, J(d_2^2)\, \left(
S(d_S^2)-\tilde S(d_S^2)
\right)\,.
\end{align}
Here, $H$, $J$, and $\tilde S$ are the hard, jet, and soft functions for the thrust, associated with $\tau = \frac{2d^2}{Q^2}$. 
The $d$ soft function is denoted $S$.
$|{\cal M}_0(\Pi_0|\tau)|^2$ is the cumulative thrust distribution, which is known through two-loop accuracy \cite{Becher:2008cf,Kelley:2011ng,Hornig:2011iu}. 
For brevity here, we present this in App.~\ref{app:twoloop}.

It remains only to determine the soft residual term $S-\tilde S$.
At one loop, the difference $S-\tilde S$ integrates to the constant $(-0.78500019563\dotsc\,)\frac{\alpha_sC_F}{2\pi}$ of \Sec{two_jets}.
At two loops, its logarithms of $d_0$ are fixed by the cancellation of poles against the one-loop hard and jet functions and by the running of the coupling, as we show in \App{twoloop}.
With $\mu = Q$ and $\alpha_s = \alpha_s(Q)$, we find
\begin{align}\label{eq:two_parton_nnlo}
|{\cal M}_0(\Pi_0|d_0)|^2 &= |{\cal M}_0(\Pi_0|\tau)|^2 - (0.78500019563\dotsc)\,\frac{\alpha_s}{2\pi}C_F\left\{1+\frac{\alpha_s}{2\pi}\left[-2C_F\left(L_0^2-\frac{3}{2}L_0\right)+2\beta_0L_0\right]\right\}\\
&\hspace{8cm}+ \left(\frac{\alpha_s}{2\pi}\right)^2c_0^{(2)} + {\cal O}(\alpha_s^3)\,,\nonumber
\end{align}
with $\beta_0 = \frac{11}{6}C_A-\frac{2}{3}n_fT_R$.
Here $c_0^{(2)}$ is the constant term of the second term of \Eq{thrust_subtraction} at order $\alpha_s^2$, which is not fixed by pole cancellation.

\subsection{Evaluating the NNLO Cross Section}

We may now construct a sampler for the NNLO, following \Eq{NNLOsmear}.
The two parton-piece is straightforward, and simply receives the weight of \Eq{two_parton_nnlo}.
We will not include $c_0^{(2)}$, so we expect the bias in the total cross section to converge to this constant.
The four-parton piece $\sigma_2(d_0,d_1)$ is likewise straightforward, as their weights are simply the tree-level four-parton matrix element over the remaining double emissions, those with $d_{1,\min}(\Pi_2) > d_1$ and $d_{0,\min}(\Pi_2) > d_0$.

The three-parton piece $\sigma_1(d_0,d_1)$ is slightly nontrivial.
This weight has two parts.
The first is the tree-level and one-loop matrix element of $\Pi_1$, kept if $\Pi_1$ is farther than $d_0$ from two-parton phase space.
The second is the integral of the tree-level four-parton matrix element over every double emission $\Pi_2$ that projects onto $\Pi_1$ from a distance $d_{1,\min}(\Pi_2) < d_1$ and is itself farther than $d_0$ from two-parton phase space.
This is the smeared matrix element of \Sec{unresme}, with an additional $\Theta$ function enforcing the $d_0$ constraint on single emissions:
\begin{align}\label{eq:three_parton_leading_power}
\left|{\cal M}_1(\Pi_1|d_0,d_1)\right|^2 \to \left|{\cal M}_\text{R}(\Pi_1)\right|^2\left[1+\frac{\alpha_s}{2\pi}\left(c_2L_1^2+c_1(\Pi_1)L_1+c_0(\Pi_1)\right)\right]\Theta\left(d_{0,\min}(\Pi_1)-d_0\right)\,,
\end{align}
This is at leading power in $d_1$ for a \emph{fixed} $\Pi_1$, meaning corrections are suppressed in $\frac{d_1^2}{Q^2}$.
However, the presence of an additional scale $d_0$ can complicate the power counting, especially if $\frac{d_1^2}{d_0^2} \sim 1$.

To address this, we reshuffle the three-parton matrix element with a new effective radius $d_1' \ll d_1 ,d_0$, as follows:
\begin{align}\label{eq:three_parton_reference}
\left|{\cal M}_1(\Pi_1|d_0,d_1)\right|^2 &= \left|{\cal M}_1(\Pi_1|d_0,d_1')\right|^2+\int \frac{d\Pi_2}{d\Pi_1}\left|{\cal M}_\text{RR}(\Pi_2)\right|^2\,\Theta\left(d_{0,\min}(\Pi_2)-d_0\right)\\
&\hspace{4.5cm}\times\,\Theta\left(d_{1,\min}(\Pi_2)-d_1'\right)\Theta\left(d_1-d_{1,\min}(\Pi_2)\right)\,.\nonumber
\end{align}
This is an exact decomposition, with real emissions from $d_1'$ to $d_1$ separated out.
The second term can be evaluated numerically, as it is finite, by projecting double-emission events down to single emission events if their resolution is between $d'_1$ and $d_1$. 
This is rather convenient, as the double-resolved piece already requires sampling these events and computing their SEMD, so SEMD computations that miss the double emission threshold aren't wasted.
However, the cost of the lower $d'_1$ is a higher sample variance due to the numeric integration.

\begin{figure}
    \centering
    \includegraphics[width=0.49\linewidth]{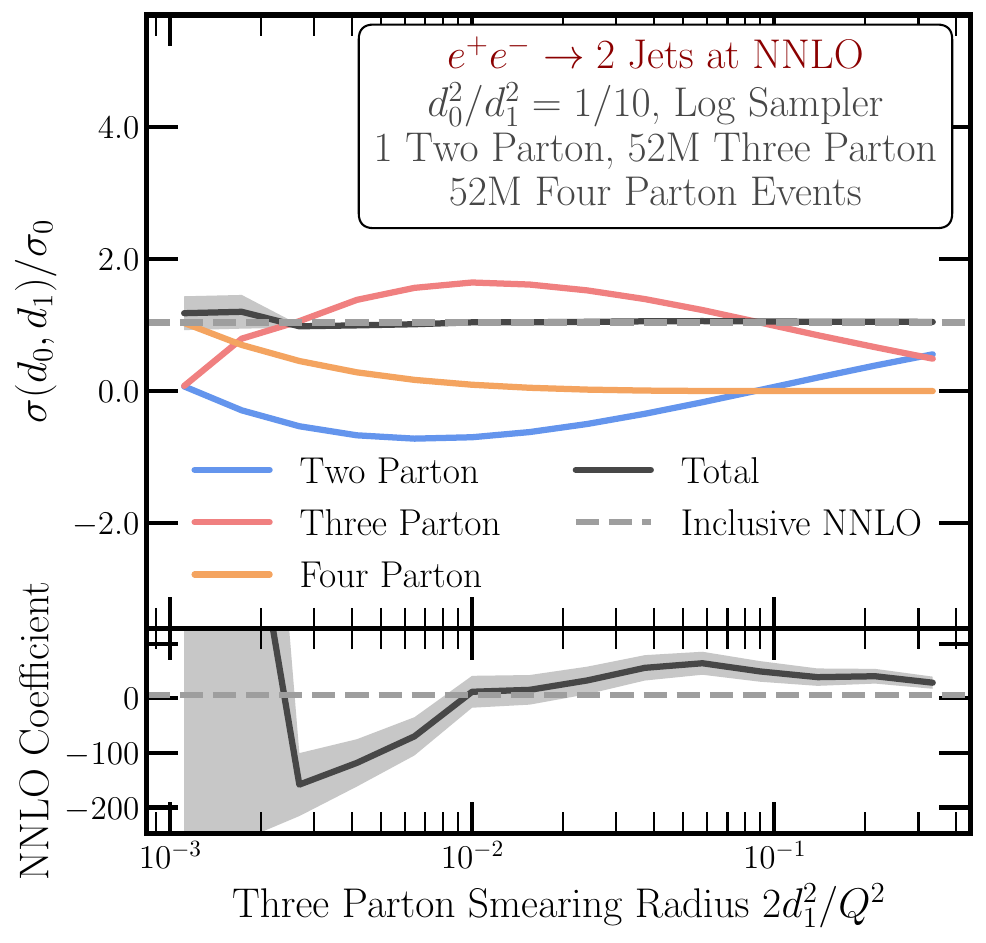}
    \includegraphics[width=0.49\linewidth]{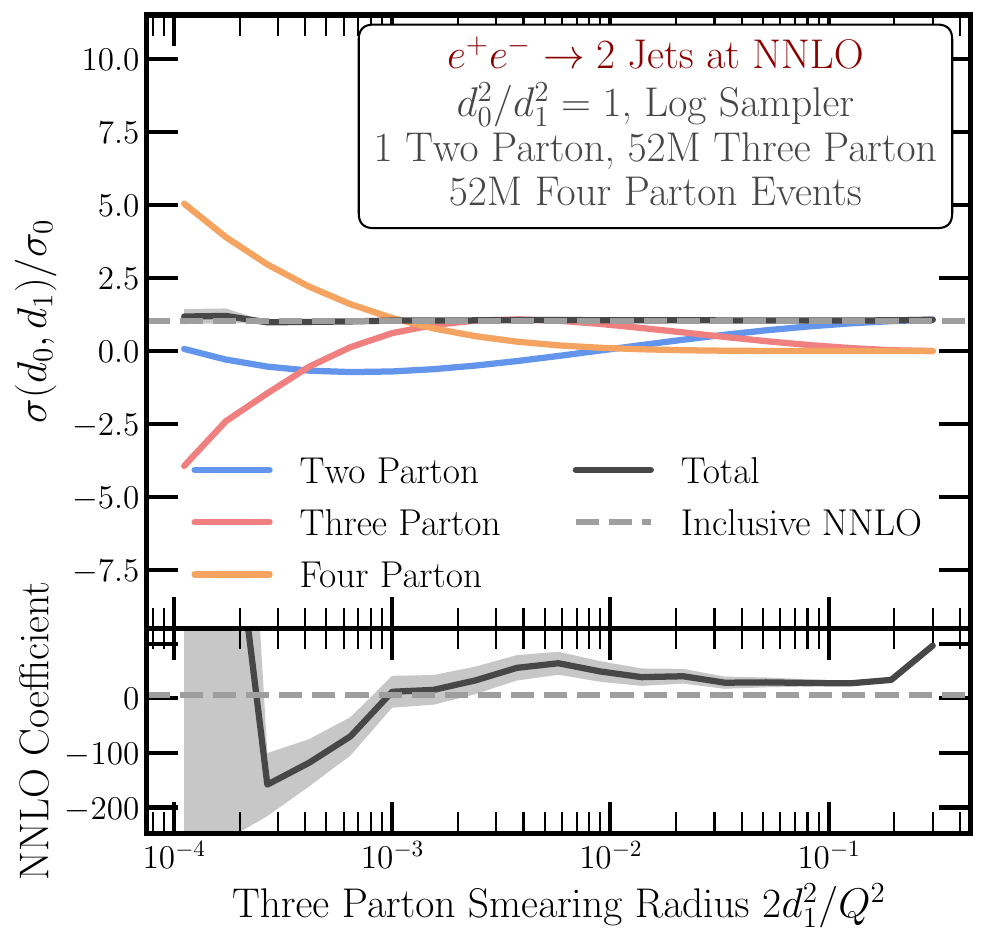}
        \includegraphics[width=0.49\linewidth]{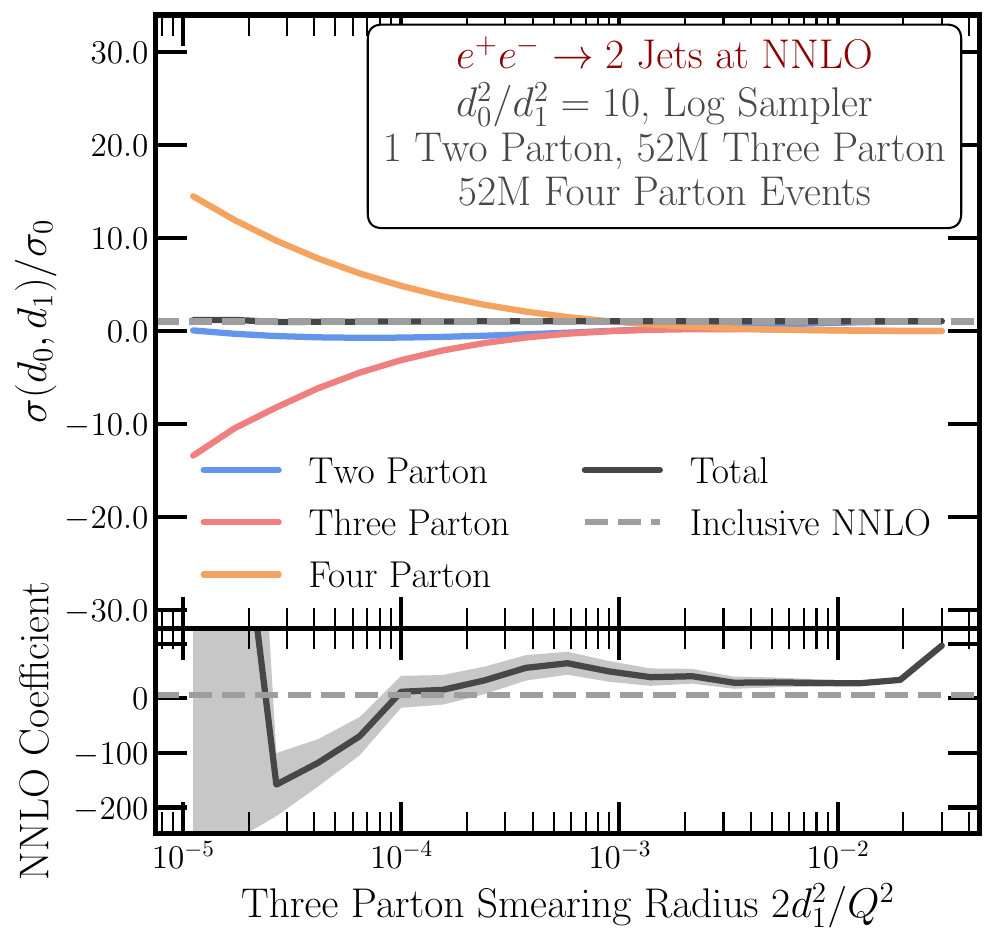}
    \caption{The smeared two-jet cross section at NNLO over $\sigma_0$ against the three-parton radius $x_1$, with $x_0 = 0.1\,x_1$ (top left), $x_0 = x_1$ (top right), and $x_0 = 10\,x_1$ (bottom): the two-parton (blue), three-parton (yellow) and four-parton (red) pieces and their sum (black), against the total cross section of \Eq{sigma_total} (dashed). In the ratio plot, we show the coefficient of $(\alpha_s/2\pi)^2$. }
    \label{fig:nnlo_cross_section}
\end{figure}

We show the results of a Monte Carlo estimate of the NNLO cross section (\Eq{sigma_total}) in \Fig{nnlo_cross_section}. 
This Monte Carlo algorithm is a straightforward generalization of \Sec{generator}.
Here, we choose $2d_1^{'2}/Q^2 = 10^{-5}$, far lower than any other scale considered, and a variety of $d_1/d_0$ ratios.
The NNLO coefficient is expected to be mismatched by a constant $c_0^{(2)}$.
The cross section does appear to approach a constant as $d \to 0$, especially for $d_1 < d_0$.
The sample variance however, is too high for a precise determination of the constant, but it is not diverging in $d$.
Note the much larger sample size (52 million) used here versus the three jet studies --- this is a consequence of the $d_1'$ reshuffling trick increasing variance.
Without this trick, the approach to a constant as $d \to 0$ is incredibly slow.

\section{Conclusions}\label{sec:conclusions}

In this paper, we have rendered fixed-order event weights positive at NLO by implementing a metric-based smearing strategy, applied before any event is generated.
Real emissions within a metric distance $d$ of a Born configuration get projected and integrated together with the virtual correction, which gives a single finite weight that goes as $c_2 \log^2(\frac{Q^2}{2d^2}) + c_1 \log(\frac{Q^2}{2d^2}) + c_0$.
The two logarithmic coefficients are universal, and we have computed them for the SEMD metric.
Only the constant $c_0$ has to be computed process by process, and we have computed it for $e^+ e^- \to $ two and three jets to leading power in the smearing radius $d$.
This smearing biases observables, but by a controlled amount, expected to be comparable or smaller than the NNLO correction.
Above a predictable critical radius, $d_{\rm crit} \sim Q e^{-1/\sqrt{\alpha_s}}$, all weights are expected to be positive.

We have tested these statements with a proof-of-concept generator, in which $n$-parton samples carry a weight  of \Eq{nlo_logs} and the real-emission $(n+1)$-parton sample carries the tree-level matrix element outside the radius.
It reproduces the two-jet cross section at every radius, up to calculable power corrections and with predictable sample variance.
For three jets, we reproduce the predictions of EVENT2 at NLO for a variety of IRC safe observables as $d\to 0$, as long as the $c_0$ constant is included.
We have also explored a potential NNLO extension.

Our construction is the limit of cell resampling~\cite{Andersen:2021mvw,Andersen:2023cku,Andersen:2024mqh,Andersen:2026ppe,Doherty:2026fli} in which the sum over a cell is done analytically before any event is generated, with three important properties we can calculate.
The first is the size of the cell (the critical radius) as a property of the matrix element and not of the sample.
Since $c_2$ is the same for every IRC safe metric with the same collinear scaling, the leading term of \Eq{critical_radius} does not depend on the metric either.
The second is the bias, which \Eq{observable_bound} bounds by the mean distance over which weight is moved, whatever the observable.
The third is the statistical gain, given by \Eqs{variance_cross_section}{neff_def} as a function of the radius.

A natural next step is an event generator with a parton shower.
Above the critical radius every weight is positive, so the sample can be unweighted before it is showered.
The smearing radius then plays the role of a matching scale: the emissions within $d$ of an $n$-parton event are left to the shower, and those beyond $d$ are in the $(n+1)$-parton events.
This is the structure of matching with a resolution variable, as in GENEVA~\cite{Alioli:2012fc,Alioli:2013hqa}, where the logarithms of $N$-jettiness are resummed.
Resummation is relevant here because, by \Eq{critical_radius}, the double logarithm is of order one at $d_{\rm crit}$.
The unresolved weight is the cross section for all radiation to lie within $d$ of the Born configuration, and it is negative below $d_{\rm crit}$.
We leave this matching to potential future work.

Several directions remain open.
We have not looked at the $d$-dependence of the $c_0$ coefficient beyond leading power; such corrections have been computed for $N$-jettiness slicing~\cite{Moult:2016fqy,Boughezal:2016zws,Moult:2017jsg,Boughezal:2018mvf,Ebert:2018lzn,Boughezal:2019ggi}.
Additionally, we have only computed $e^+e^-$ to 2 and 3 jets --- one might imagine extending to $n$ jets, deep inelastic scattering, or $pp$ collisions.
At NNLO, we have only constructed the two-jet weights, and the constant of the two-parton weight at two loops is not yet known.
Finally, we have only considered rudimentary phase space samplers in this paper, as the method we present is largely orthogonal to the phase space sampling strategy.
A more sophisticated phase space sampling strategy has the potential for large efficiency gains in conjunction with smearing.

\section*{Code and Data}

All analysis code can be found at \url{https://github.com/rikab/PositiveWeights}.
All analyses, results, and figures in this manuscript may be reproduced with the code in this repository.

\acknowledgements

We thank Sophia Vent for extensive checks on our calculations, and Ben Assi and Rene Poncelet for comments. RG acknowledges
support in part by DOE grants DE-SC0011784 and DE-SC0026301, and by NSF grants
OAC-2103889, OAC-2411215, and OAC-2417682.

The authors used Claude Opus versions 4.8, 5.0, and 5.5 (Anthropic) for minor debugging of code (similar to searching {\it Stack Overflow} in the past).  No AI tools were used for any other aspect of this paper; all calculations, writing, plotting, and literature searches were performed exclusively by the authors.

\appendix

\section{Details of Collinear Function Calculation}\label{app:collcalc}

Starting first with the unresolved collinear contribution, the relevant emission phase space is \cite{Giele:1991vf}
\begin{align}
\frac{d\Pi_{1,\text{coll}}}{d\Pi_0} = \frac{1}{16\pi^2}\,z^{-\epsilon}(1-z)^{-\epsilon}\,s^{-\epsilon}\,\sin^{-2\epsilon}\phi\,\frac{dz\,ds\,d\phi}{\sqrt{\pi}\,\Gamma(1/2-\epsilon)}\,,
\end{align}
where the azimuthal angle $\phi\in[0,\pi]$.  With this expression, we can then perform many of the integrals on collinear phase space.  The complete expression for the smearing over the unpolarized collinear splitting of parton $i$ is
\begin{align}
&\int \frac{d\Pi_1}{d\Pi_0}\, P_i(z,s)\,\Theta\left(d-d_{\min}(\Pi_1)\right)\\
&=\frac{\alpha_s}{2\pi}\frac{\mu^{2\epsilon}}{\sqrt{\pi}\,\Gamma(1/2-\epsilon)} \int \frac{ds}{s^{1+\epsilon}}\,z^{-\epsilon}(1-z)^{-\epsilon}\, P_i(z)\,dz\,\sin^{-2\epsilon}\phi\,d\phi\,\Theta\left(
d^2 - \frac{s}{2}\left[
\frac{Q+2E_i}{4E_i}+{\cal V}_i-2{\cal V}_i\,\sin^2\phi
\right]
\right)\nonumber\\
&=-\frac{\alpha_s}{2\pi}\left(
\frac{\mu^2}{2d^2}
\right)^\epsilon\frac{1}{\sqrt{\pi}\,\Gamma(1/2-\epsilon)}\frac{1}{\epsilon} \int_0^1 z^{-\epsilon}(1-z)^{-\epsilon}\, P_i(z)\,dz\int_0^\pi\sin^{-2\epsilon}\phi\left[
\frac{Q+2E_i}{4E_i}+{\cal V}_i-2{\cal V}_i\,\sin^2\phi
\right]^\epsilon d\phi\,.
\nonumber
\end{align}

The complete integrals over the unpolarized splitting functions are
\begin{align}
\int_0^1 z^{-\epsilon}(1-z)^{-\epsilon}\, P_q(z)\,dz &=  C_F\left(
-\frac{2}{\epsilon}-\frac{3}{2}+\left(
-\frac{7}{2}+\frac{\pi^2}{3}
\right)\epsilon+\cdots
\right) \,,\\
\int_0^1 z^{-\epsilon}(1-z)^{-\epsilon}\, P_g(z)\,dz &=  -\frac{2}{\epsilon}\,C_A-\frac{11}{6}C_A+\frac{2}{3}n_f T_R+\left(
\left(
-\frac{67}{18}+\frac{\pi^2}{3}
\right)C_A+\frac{10}{9}n_f T_R
\right)\epsilon+\cdots\,,
\nonumber
\end{align}
keeping all terms relevant for extraction of divergences and low-scale constants.  The azimuthal integral we need to do can be expressed as
\begin{align}
&\int_0^\pi \sin^{-2\epsilon}\phi\left[
\frac{Q+2E_i}{4E_i}+{\cal V}_i-2{\cal V}_i\,\sin^2\phi
\right]^\epsilon d\phi
=\frac{\sqrt{\pi}\,\Gamma(1/2-\epsilon)}{\Gamma(1-\epsilon)}\left[
\frac{\sqrt{\frac{Q+2E_i}{4E_i}+{\cal V}_i}+\sqrt{\frac{Q+2E_i}{4E_i}-{\cal V}_i}}{2}
\right]^{2\epsilon}\\
&\hspace{7cm}\times\left[
1+2\epsilon^2\,\text{Li}_2\left(
\frac{\sqrt{\frac{Q+2E_i}{4E_i}+{\cal V}_i}-\sqrt{\frac{Q+2E_i}{4E_i}-{\cal V}_i}}{\sqrt{\frac{Q+2E_i}{4E_i}+{\cal V}_i}+\sqrt{\frac{Q+2E_i}{4E_i}-{\cal V}_i}}
\right)
+{\cal O}(\epsilon^3)\right]\,,
\nonumber
\end{align}
where Li$_2(x)$ is the dilogarithm function. {\tt HypExp} was used to perform the expansion in $\epsilon$ \cite{Huber:2005yg,Huber:2007dx}.

With these complete results, the contribution to the smeared matrix element from the unresolved unpolarized collinear splitting of quarks and gluons, respectively, are:
\begin{align}
\label{eq:collquark_app}\text{Coll}_q^{\text{unpol}} &= \frac{\alpha_s C_F}{2\pi}\left(
\frac{\mu^2}{2d^2}
\right)^\epsilon \left(
\frac{\sqrt{\frac{Q+2E_i}{4E_i}+{\cal V}_i}+\sqrt{\frac{Q+2E_i}{4E_i}-{\cal V}_i}}{2}
\right)^{2\epsilon}\\
&\hspace{1cm}\times\left[
\frac{2}{\epsilon^2}+\frac{3}{2}\frac{1}{\epsilon}+\frac{7}{2}-\frac{\pi^2}{2}
+4\,\text{Li}_2\left(
\frac{\sqrt{\frac{Q+2E_i}{4E_i}+{\cal V}_i}-\sqrt{\frac{Q+2E_i}{4E_i}-{\cal V}_i}}{\sqrt{\frac{Q+2E_i}{4E_i}+{\cal V}_i}+\sqrt{\frac{Q+2E_i}{4E_i}-{\cal V}_i}}
\right)
\right]\,,\nonumber\\
\text{Coll}_g^{\text{unpol}} &=\frac{\alpha_s C_A}{2\pi}\left(
\frac{\mu^2}{2d^2}
\right)^\epsilon \left(
\frac{\sqrt{\frac{Q+2E_i}{4E_i}+{\cal V}_i}+\sqrt{\frac{Q+2E_i}{4E_i}-{\cal V}_i}}{2}
\right)^{2\epsilon}\\
&\hspace{1cm}\times\left[
\frac{2}{\epsilon^2}+\frac{1}{\epsilon}\left(
\frac{11}{6}-\frac{2}{3}\frac{n_fT_R}{C_A}
\right)+\frac{67}{18}-\frac{\pi^2}{2}-\frac{10}{9}\frac{n_f T_R}{C_A}+4\,\text{Li}_2\left(
\frac{\sqrt{\frac{Q+2E_i}{4E_i}+{\cal V}_i}-\sqrt{\frac{Q+2E_i}{4E_i}-{\cal V}_i}}{\sqrt{\frac{Q+2E_i}{4E_i}+{\cal V}_i}+\sqrt{\frac{Q+2E_i}{4E_i}-{\cal V}_i}}
\right)
\right]\,.\nonumber
\end{align}

For $e^+e^-\to 2$ jets, this is the complete contribution to the collinear limit to leading power. However, for more complicated final states, the splitting amplitude depends on the orientation of the collinear particles with respect to hard dipoles in the rest of the event. These polarized contributions can be calculated in generality, using a formulation like from the Catani-Seymour method \cite{Catani:1996vz}. Here, however, we will restrict calculation of non-trivial polarization to the collinear contribution to that necessary in $e^+e^-\to 3$ jets. 

To do this, one can recycle results from the Catani-Seymour paper directly. Taking the dot product of Eq.~(D.14) with the polarized splitting functions of Eqs.~(4.13) and (4.14) in Ref.~\cite{Catani:1996vz}, the pure polarization piece of the collinear gluon splitting function in $e^+e^-\to 3$ jet events is
\begin{align}\label{eq:polcoll}
P_{e^+e^-\to q\bar qg}^{\text{(pol)}}(z,s,\phi) \supset \frac{\alpha_s}{2\pi}\frac{16\pi^2}{s}(C_A-2n_fT_R)z(1-z)\frac{2(1-x_3)}{x_1^2+x_2^2}\,\cos(2\phi)\,,
\end{align}
where $x_1,x_2,x_3$ are the phase space coordinates for $e^+e^-\to q\bar qg$ events. Note that this only modifies the collinear splitting of the gluon. Because there is only a collinear divergence, we have expressed this in exactly four dimensions, which is all that is needed to extract the constant, non-logarithmic, contribution. This can be integrated over collinear phase space with the SEMD constraint to produce
\begin{align}
&\int \frac{d\Pi_1}{d\Pi_0}\, P_{e^+e^-\to q\bar qg}^{\text{(pol)}}(z,s,\phi)\,\Theta\left(d-d_{\min}(\Pi_1)\right)\\
&=-\frac{\alpha_s}{2\pi}\frac{1}{\pi}(C_A-2n_fT_R)\frac{2(1-x_3)}{x_1^2+x_2^2}\frac{1}{\epsilon} \int_0^1 z^{1-\epsilon}(1-z)^{1-\epsilon}\,dz\int_0^\pi\left[
\frac{1}{x_3}-\frac{1-x_3}{x_3}\,\sin^2\phi
\right]^\epsilon\,\cos(2\phi) \,d\phi\nonumber\\
&=\frac{\alpha_s}{2\pi}\frac{2n_f T_R-C_A}{6}\frac{2(1-x_3)}{x_1^2+x_2^2}\frac{1-\sqrt{x_3}}{1+\sqrt{x_3}}
\nonumber\,.
\end{align}
On the second line, we have removed the $\sin^{-2\epsilon}\phi$ factor that usually accompanies the azimuthal measure in $D=4-2\epsilon$ dimensions. Carefully accounting for the normalization of polarization sums in $D$ dimensions in Eq.~\ref{eq:polcoll} ensures that the integral over this polarized splitting function vanishes for an observable that is independent of $\phi$.  This expression modifies the collinear contribution from the gluon splitting in $e^+e^-\to q\bar q g$ events, with
\begin{align}
\text{Coll}_g^{\text{(pol)}} = \frac{\alpha_s}{2\pi}\frac{2n_f T_R-C_A}{6}\frac{2(1-x_3)}{x_1^2+x_2^2}\frac{1-\sqrt{x_3}}{1+\sqrt{x_3}}\,.
\end{align}

\section{Details of Soft Function Calculation}\label{app:softfct}

We focus on the angular integral of \Eq{soft_dipole} for one dipole, and choose $i=1$, $j=2$ without loss of generality.
The integral we need to calculate is
\begin{align}
I_\epsilon\equiv\int \frac{d\eta}{\cosh^{2-2\epsilon}\eta}\,|\sin\phi|^{-2\epsilon}\,d\phi\,\frac{n_1\cdot n_2}{(n_1\cdot n_s)(n_2\cdot n_s)}\left[\sum_{k\in\Pi_0}2E_k\Omega_{k,s}
\right]^{2\epsilon}\,.
\end{align}
Note also that the matrix element exhibits two collinear divergences, which can make the integral a bit tricky to evaluate.
The matrix element can be sectored into two terms, each of which has a single collinear divergence as follows:
\begin{align}\label{eq:half_eikonal}
\frac{n_1\cdot n_2}{(n_1\cdot n_s)(n_2\cdot n_s)} = \frac{n_1\cdot n_2+n_2\cdot n_s-n_1\cdot n_s}{2(n_1\cdot n_s)(n_2\cdot n_s)}+\frac{n_1\cdot n_2+n_1\cdot n_s-n_2\cdot n_s}{2(n_1\cdot n_s)(n_2\cdot n_s)}\,.
\end{align}
Note that these sectored matrix elements are related by interchanging $1\leftrightarrow 2$.
In what follows, we will just consider the first explicitly, with a collinear divergence with $n_1$.

We can also choose, without loss of generality, the direction vectors
\begin{align}
&n_1 = (1,0,0,1)\,,
&n_2 = (1,\sin\theta_{12},0,\cos\theta_{12})\,.
\end{align}
Additionally, in the transverse coordinates, the direction vector for the soft gluon is
\begin{align}
n_s = \text{sech\,}\eta\,(\cosh\eta,\cos\phi,\sin\phi,\sinh\eta)\,.
\end{align}
Its dot product with $n_1$ is
\begin{align}
n_s\cdot n_1 = 1-\tanh\eta\,.
\end{align}
We now introduce the variable
\begin{align}
z_1\equiv \frac{n_1\cdot n_s}{2}\in [0,1]\,,\qquad \frac{d\eta}{\cosh^{2-2\epsilon}\eta} = 2\cdot4^{-\epsilon}z_1^{-\epsilon}(1-z_1)^{-\epsilon}dz_1\,,
\end{align}
and can rewrite the integral as
\begin{align}
I_\epsilon&= 4^{-\epsilon}\int \frac{dz_1}{z_1^{1+\epsilon}}\,(1-z_1)^{-\epsilon}|\sin\phi|^{-2\epsilon}\,d\phi\,\frac{n_1\cdot n_2+n_2\cdot n_s-2z_1}{2(n_2\cdot n_s)}\left[\sum_{k\in\Pi_0}2E_k\Omega_{k,s}
\right]^{2\epsilon}\\
&\hspace{5cm}+(1\leftrightarrow 2)\,.\nonumber
\end{align}

Next, the other dot product is
\begin{align}\label{eq:nj_ns}
n_2\cdot n_s &= \frac{\cosh\eta-\sin\theta_{12}\cos\phi-\cos\theta_{12}\sinh\eta}{\cosh\eta}\\
&=n_1\cdot n_2+2z_1(1-n_1\cdot n_2)-2\sqrt{z_1(1-z_1)}\sqrt{2n_1\cdot n_2-(n_1\cdot n_2)^2}\cos\phi\,.\nonumber
\end{align}
With this expression, the numerator of the matrix element is
\begin{align}
n_1\cdot n_2+n_2\cdot n_s-2z_1 = 2(1-z_1)n_1\cdot n_2-2\sqrt{z_1(1-z_1)}\sqrt{2n_1\cdot n_2-(n_1\cdot n_2)^2}\cos\phi\,.
\end{align}
Additionally, in the limit in which the soft particle becomes collinear to parton 1, the measurement function $\sum_{k\in\Pi_0}2E_k\Omega_{k,s}$ of \Eq{soft_response} reduces to
\begin{align}
\lim_{z_1\to 0}\sum_{k\in\Pi_0}2E_k\Omega_{k,s} = 2z_1E_1 \left[\frac{Q+2E_1}{4E_1}+{\cal V}_1-2{\cal V}_1\,\sin^2\phi
\right]\,,
\end{align}
which follows from the soft limit of the collinear SEMD, \Eq{coll_semd}.
For the planar Born events of this paper the bracket is largest in the event plane, which contains $\hat n_2$.
Its $\phi$ is therefore that of \Eq{nj_ns} and of the measure $|\sin\phi|^{-2\epsilon}$.
The integral can then be expressed as
\begin{align}
I_\epsilon&= E_1^{2\epsilon}\int \frac{dz_1}{z_1^{1-\epsilon}}\,(1-z_1)^{-\epsilon}|\sin\phi|^{-2\epsilon}\,d\phi\,\frac{(1-z_1)n_1\cdot n_2-\sqrt{z_1(1-z_1)}\sqrt{2n_1\cdot n_2-(n_1\cdot n_2)^2}\cos\phi}{n_1\cdot n_2+2z_1(1-n_1\cdot n_2)-2\sqrt{z_1(1-z_1)}\sqrt{2n_1\cdot n_2-(n_1\cdot n_2)^2}\cos\phi}\nonumber\\
&\hspace{1cm}\times \left[\frac{Q+2E_1}{4E_1}+{\cal V}_1-2{\cal V}_1\,\sin^2\phi
\right]^{2\epsilon}\left[\frac{\sum_{k\in\Pi_0}2E_k\Omega_{k,s}}{2z_1E_1 \left(\frac{Q+2E_1}{4E_1}+{\cal V}_1-2{\cal V}_1\,\sin^2\phi
\right)}
\right]^{2\epsilon}+(1\leftrightarrow 2)\,.
\end{align}
The factor $(2z_1E_1)^{2\epsilon}$ pulled out of the measurement function cancels the $4^{-\epsilon}$ and turns $z_1^{-1-\epsilon}$ into $z_1^{-1+\epsilon}$.

We can continue by $+$-function expanding as
\begin{align}
z_1^{-1+\epsilon} = \frac{1}{\epsilon}\delta(z_1)+\left(
\frac{1}{z_1}
\right)_++\epsilon\left(
\frac{\log z_1}{z_1}
\right)_++\cdots\,.
\end{align}
Starting with the $\delta$-function contribution, at $z_1=0$ the fraction and the last bracket are $1$, and we have
\begin{align}\label{eq:soft_phi_average}
I_\epsilon&\supset E_1^{2\epsilon}\frac{2}{\epsilon}\int_0^\pi \sin^{-2\epsilon}\phi \left[\frac{Q+2E_1}{4E_1}+{\cal V}_1-2{\cal V}_1\,\sin^2\phi
\right]^{2\epsilon}d\phi+(1\leftrightarrow 2)\\
&=E_1^{2\epsilon}\frac{2}{\epsilon}\frac{\sqrt{\pi}\,\Gamma(1/2-\epsilon)}{\Gamma(1-\epsilon)}\left[
\frac{\sqrt{\frac{Q+2E_1}{4E_1}+{\cal V}_1}+\sqrt{\frac{Q+2E_1}{4E_1}-{\cal V}_1}}{2}
\right]^{4\epsilon}
\nonumber\\
&\hspace{3cm}\times\left[
1+\epsilon^2\left(
8\,\text{Li}_2\left(
\frac{\sqrt{\frac{Q+2E_1}{4E_1}+{\cal V}_1}-\sqrt{\frac{Q+2E_1}{4E_1}-{\cal V}_1}}{\sqrt{\frac{Q+2E_1}{4E_1}+{\cal V}_1}+\sqrt{\frac{Q+2E_1}{4E_1}-{\cal V}_1}}
\right)\right.\right.\nonumber\\
&\hspace{5cm}\left.\left.+4\,\text{Li}_2\left(-
\frac{\sqrt{\frac{Q+2E_1}{4E_1}+{\cal V}_1}-\sqrt{\frac{Q+2E_1}{4E_1}-{\cal V}_1}}{\sqrt{\frac{Q+2E_1}{4E_1}+{\cal V}_1}+\sqrt{\frac{Q+2E_1}{4E_1}-{\cal V}_1}}
\right)
\right)+{\cal O}(\epsilon^3)
\right]+(1\leftrightarrow2)\,.\nonumber
\end{align}

Next, we consider the $+$-function at order $\epsilon$.
As this is already suppressed by $\epsilon$, we can set $\epsilon=0$ everywhere else in the integral.
The average of the fraction over $\phi$ is $\Theta(n_1\cdot n_2/2-z_1)$, since the fraction is $\frac12+(n_1\cdot n_2/2-z_1)/(n_2\cdot n_s)$ and the average of $1/(n_2\cdot n_s)$ over $\phi$ is $1/|n_1\cdot n_2-2z_1|$.
We therefore have that
\begin{align}
I_\epsilon&\supset \epsilon \int dz_1\,d\phi\,\left(\frac{\log z_1}{z_1}\right)_+\frac{(1-z_1)n_1\cdot n_2-\sqrt{z_1(1-z_1)}\sqrt{2n_1\cdot n_2-(n_1\cdot n_2)^2}\cos\phi}{n_1\cdot n_2+2z_1(1-n_1\cdot n_2)-2\sqrt{z_1(1-z_1)}\sqrt{2n_1\cdot n_2-(n_1\cdot n_2)^2}\cos\phi}+(1\leftrightarrow2)\nonumber\\
&=2\pi \epsilon \log^2\frac{n_1\cdot n_2}{2}\,.
\end{align}

Finally, we consider the $+$-function at order $\epsilon^0$.
The integral that remains is
\begin{align}
&I_\epsilon\\
&\supset E_1^{2\epsilon}\int dz_1\left(\frac{1}{z_1}\right)_+(1-z_1)^{-\epsilon}|\sin\phi|^{-2\epsilon}\,d\phi\,\frac{(1-z_1)n_1\cdot n_2-\sqrt{z_1(1-z_1)}\sqrt{2n_1\cdot n_2-(n_1\cdot n_2)^2}\cos\phi}{n_1\cdot n_2+2z_1(1-n_1\cdot n_2)-2\sqrt{z_1(1-z_1)}\sqrt{2n_1\cdot n_2-(n_1\cdot n_2)^2}\cos\phi}\nonumber\\
&\hspace{1cm}\times \left[\frac{Q+2E_1}{4E_1}+{\cal V}_1-2{\cal V}_1\,\sin^2\phi
\right]^{2\epsilon}\left[\frac{\sum_{k\in\Pi_0}2E_k\Omega_{k,s}}{2z_1E_1 \left(\frac{Q+2E_1}{4E_1}+{\cal V}_1-2{\cal V}_1\,\sin^2\phi
\right)}
\right]^{2\epsilon}+(1\leftrightarrow 2)\,.\nonumber
\end{align}
We first ignore the contribution from the measurement function on the third line.
The integral of the second line, symmetrized over particles 1 and 2, is
\begin{align}
&E_1^{2\epsilon}\int dz_1\left(\frac{1}{z_1}\right)_+(1-z_1)^{-\epsilon}|\sin\phi|^{-2\epsilon}\,d\phi\,\frac{(1-z_1)n_1\cdot n_2-\sqrt{z_1(1-z_1)}\sqrt{2n_1\cdot n_2-(n_1\cdot n_2)^2}\cos\phi}{n_1\cdot n_2+2z_1(1-n_1\cdot n_2)-2\sqrt{z_1(1-z_1)}\sqrt{2n_1\cdot n_2-(n_1\cdot n_2)^2}\cos\phi}\nonumber\\
&\hspace{8cm}+(1\leftrightarrow 2)\nonumber\\
&\hspace{1cm}=2\left(E_1^{2\epsilon}+E_2^{2\epsilon}\right)\frac{\sqrt{\pi}\,\Gamma(1/2-\epsilon)}{\Gamma(1-\epsilon)}\left[
\log\frac{n_1\cdot n_2}{2}+\epsilon\left(
\frac{\pi^2}{6}-\text{Li}_2\left(
1-\frac{n_1\cdot n_2}{2}
\right)
\right)+{\cal O}(\epsilon^2)
\right]\,.
\end{align}
At order $\epsilon^0$ the average of the fraction gives $\int_0^1dz_1(1/z_1)_+\Theta(n_1\cdot n_2/2-z_1) = \log(n_1\cdot n_2/2)$.
At order $\epsilon$ the factor $(1-z_1)^{-\epsilon}$ gives $\text{Li}_2(n_1\cdot n_2/2)$, the dependence of the fraction on $\phi$ against the measure $|\sin\phi|^{-2\epsilon}$ gives $\log(n_1\cdot n_2/2)\log(1-n_1\cdot n_2/2)$, and by the reflection formula of the dilogarithm the two add to $\frac{\pi^2}{6}-\text{Li}_2(1-n_1\cdot n_2/2)$.

There remains a numerical integral that depends on the detailed angular dependence of the measurement function.
At order $\epsilon$ the second line gives $2\epsilon\log(\sum_k2E_k\Omega_{k,s}/2z_1E_1)$, and the $+$-function subtracts its value at $z_1=0$, the logarithm of the bracket of the collinear limit of the SEMD.
We can express it as
\begin{align}
2\epsilon \,I_\epsilon^{(\text{12})}&\equiv 2\epsilon \int \frac{dz_1}{z_1}\,d\phi\\
&\hspace{-1cm}\times\left[\frac{(1-z_1)n_1\cdot n_2-\sqrt{z_1(1-z_1)}\sqrt{2n_1\cdot n_2-(n_1\cdot n_2)^2}\cos\phi}{n_1\cdot n_2+2z_1(1-n_1\cdot n_2)-2\sqrt{z_1(1-z_1)}\sqrt{2n_1\cdot n_2-(n_1\cdot n_2)^2}\cos\phi}\log\frac{\sum_{k\in\Pi_0}2E_k\Omega_{k,s}}{2z_1E_1}\right.\nonumber\\
&\hspace{4cm}\left.
-\log\left(
1+\frac{1}{E_1}\sum_{k\neq 1}E_k\cos^2\frac{\theta_{1k}}{2}\,\cos^2(\phi_{k1}-\phi)
\right)
\right]+(1\leftrightarrow 2)\,,\nonumber
\end{align}
which is \Eq{soft_remainder} for $i=1$, $j=2$.

We now put the pieces into the second line of \Eq{soft_dipole}.
The sum over ordered pairs $i,j$ counts each dipole twice, the factor $\sqrt{\pi}/\Gamma(1/2-\epsilon)$ cancels against the $\sqrt{\pi}\,\Gamma(1/2-\epsilon)$ of the azimuthal integrals, and $\left(\frac{\mu^2}{d^4}\right)^\epsilon E_i^{2\epsilon} = \left(\frac{\mu^2Q^2}{4d^4}\right)^\epsilon\left(\frac{2E_i}{Q}\right)^{2\epsilon}$.
As in \App{collcalc}, the factor $e^{\epsilon\gamma_E}/\Gamma(1-\epsilon)$ that remains gives $-\frac{\pi^2}{6}$ on the double pole of each dipole, which with the $\frac{\pi^2}{6}$ of each of its two sectored terms leaves $\frac{\pi^2}{6}$.
The total soft contribution is then
\begin{align}
\text{Soft}&=\frac{\alpha_s}{2\pi}\left(
\frac{\mu^2Q^2}{4d^4}
\right)^\epsilon \sum_{i<j\in\Pi_0}{\bf T}_i\cdot {\bf T}_j\left[
\left(\frac{2E_i}{Q}\right)^{2\epsilon}\left(
\frac{\sqrt{\frac{Q+2E_i}{4E_i}+{\cal V}_i}+\sqrt{\frac{Q+2E_i}{4E_i}-{\cal V}_i}}{2}
\right)^{4\epsilon}\right.\\
&\hspace{1.5cm}\times\left(
\frac{1}{\epsilon^2}+8\,\text{Li}_2\left(
\frac{\sqrt{\frac{Q+2E_i}{4E_i}+{\cal V}_i}-\sqrt{\frac{Q+2E_i}{4E_i}-{\cal V}_i}}{\sqrt{\frac{Q+2E_i}{4E_i}+{\cal V}_i}+\sqrt{\frac{Q+2E_i}{4E_i}-{\cal V}_i}}
\right)+4\,\text{Li}_2\left(-
\frac{\sqrt{\frac{Q+2E_i}{4E_i}+{\cal V}_i}-\sqrt{\frac{Q+2E_i}{4E_i}-{\cal V}_i}}{\sqrt{\frac{Q+2E_i}{4E_i}+{\cal V}_i}+\sqrt{\frac{Q+2E_i}{4E_i}-{\cal V}_i}}
\right)\right)\nonumber\\
&\hspace{1cm}\left.+\left(\frac{2E_j}{Q}\right)^{2\epsilon}\left(
\frac{\sqrt{\frac{Q+2E_j}{4E_j}+{\cal V}_j}+\sqrt{\frac{Q+2E_j}{4E_j}-{\cal V}_j}}{2}
\right)^{4\epsilon}\right.\nonumber\\
&\hspace{1.5cm}\times\left(
\frac{1}{\epsilon^2}+8\,\text{Li}_2\left(
\frac{\sqrt{\frac{Q+2E_j}{4E_j}+{\cal V}_j}-\sqrt{\frac{Q+2E_j}{4E_j}-{\cal V}_j}}{\sqrt{\frac{Q+2E_j}{4E_j}+{\cal V}_j}+\sqrt{\frac{Q+2E_j}{4E_j}-{\cal V}_j}}
\right)+4\,\text{Li}_2\left(-
\frac{\sqrt{\frac{Q+2E_j}{4E_j}+{\cal V}_j}-\sqrt{\frac{Q+2E_j}{4E_j}-{\cal V}_j}}{\sqrt{\frac{Q+2E_j}{4E_j}+{\cal V}_j}+\sqrt{\frac{Q+2E_j}{4E_j}-{\cal V}_j}}
\right)\right)\nonumber\\
&\hspace{1cm}\left.+\frac{1}{\epsilon}\left(
\left(
\frac{2E_i}{Q}
\right)^{2\epsilon}+\left(
\frac{2E_j}{Q}
\right)^{2\epsilon}
\right)
\log\frac{n_i\cdot n_j}{2}+\frac{\pi^2}{6}-2\,\text{Li}_2\left(
1-\frac{n_i\cdot n_j}{2}
\right)
+\log^2\frac{n_i\cdot n_j}{2}+\frac{1}{\pi}I_\epsilon^{(ij)}
\right]\nonumber\,.
\end{align}

By color conservation, $\sum_{j\neq i}{\bf T}_i\cdot{\bf T}_j = -C_i$, and this simplifies to \Eq{soft_main}.

\section{The Soft Table}\label{app:numerics}

The integral $I_\epsilon^{(ij)}$ of \Eq{soft_remainder} can only be computed numerically, which, in turn, requires a numerical evaluation of $d_{\min}$ in the soft limit.
As discussed in \Sec{soft_limit}, the difficulty is due to requiring a minimization over all possible projections.
This integral must be evaluated at every 3-parton Born point separately: for numerical ease, we evaluate the integral on a lattice of points evenly spaced in $\log y_{13}$ and $\log y_{23}$, save them in a table, and then interpolate when necessary. 
The lattice is $100 \times 100$ points, and runs over $10^{-4}$ to 1.

At a fixed 3-parton point, $\Pi_0$, we create a soft emission by sampling a direction $\hat{n}_s$, rescaling the Born momenta by $\sqrt{1-2E_s/Q}$, and boosting against the soft emission with speed $\beta = \frac{E_s/Q}{1-E_s/Q}$.
This creates a soft event $\Pi_1$ that conserves momentum exactly.
We then compute $d_{\min}(\Pi_1)$ by minimizing (numerically) over all possible events in $\Pi_0$, using Nelder-Mead to select the coordinates $y_{12}, y_{23}$.
Then, the integral $I_\epsilon^{(ij)}$ can be computed by sampling $\hat{n}_s$ over the sphere via Monte Carlo integration, for each choice of $i$ and $j$.

\begin{figure}
    \centering
    \includegraphics[width=0.45\linewidth]{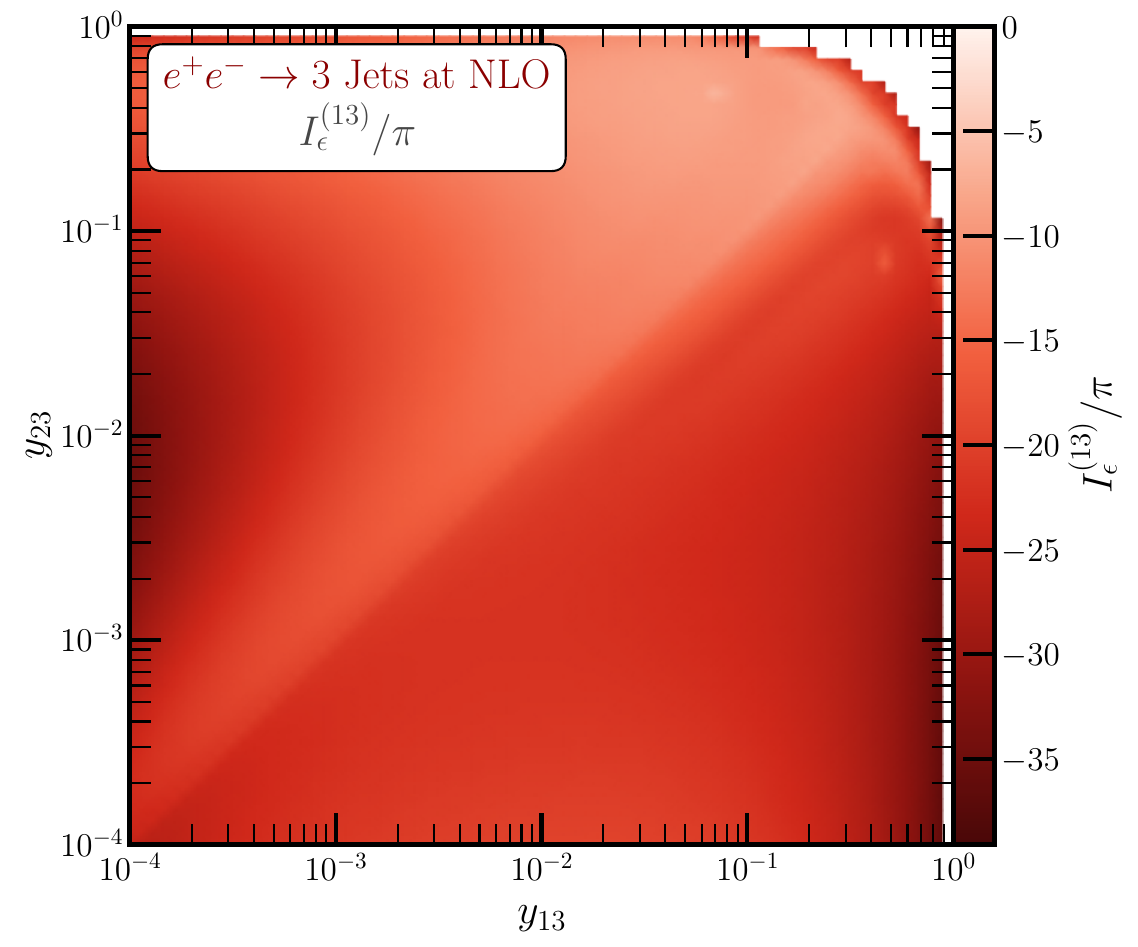}
    \includegraphics[width=0.45\linewidth]{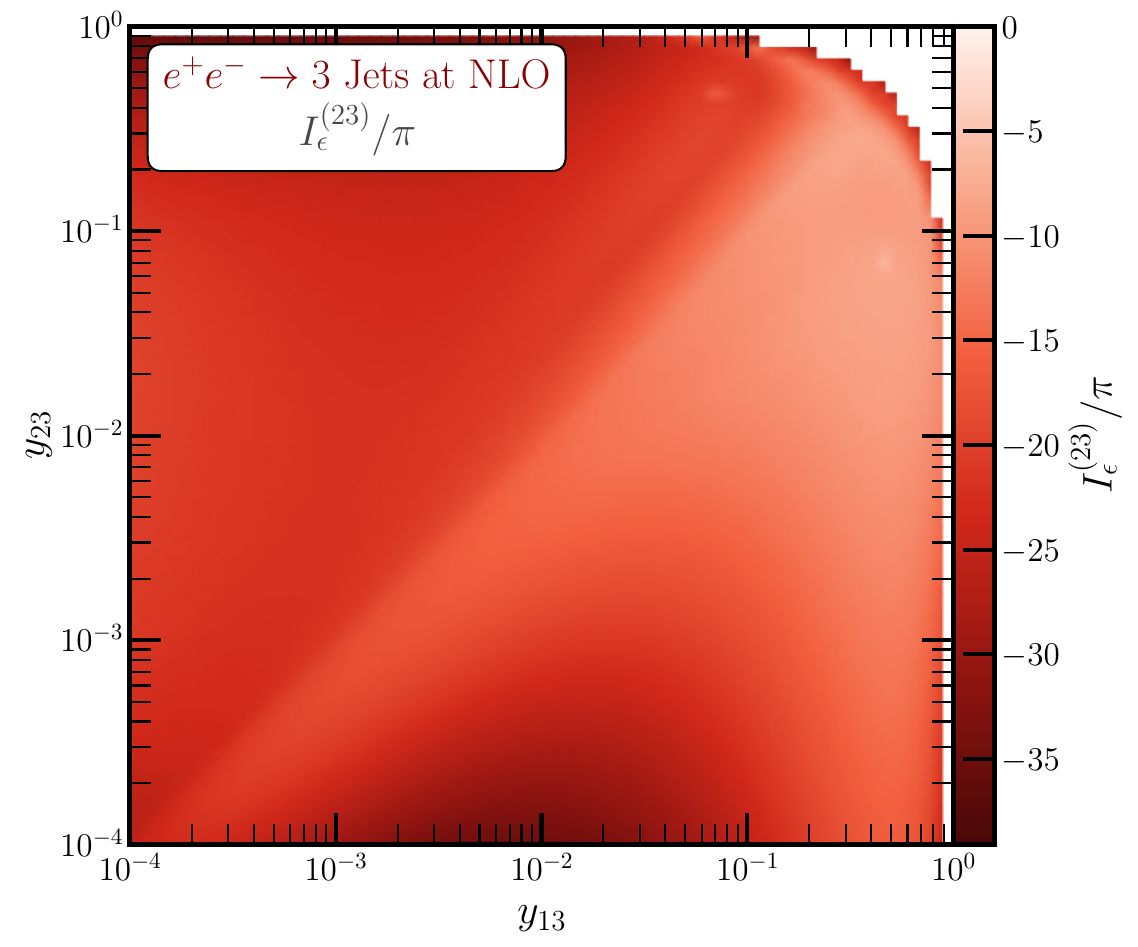}
        \includegraphics[width=0.45\linewidth]{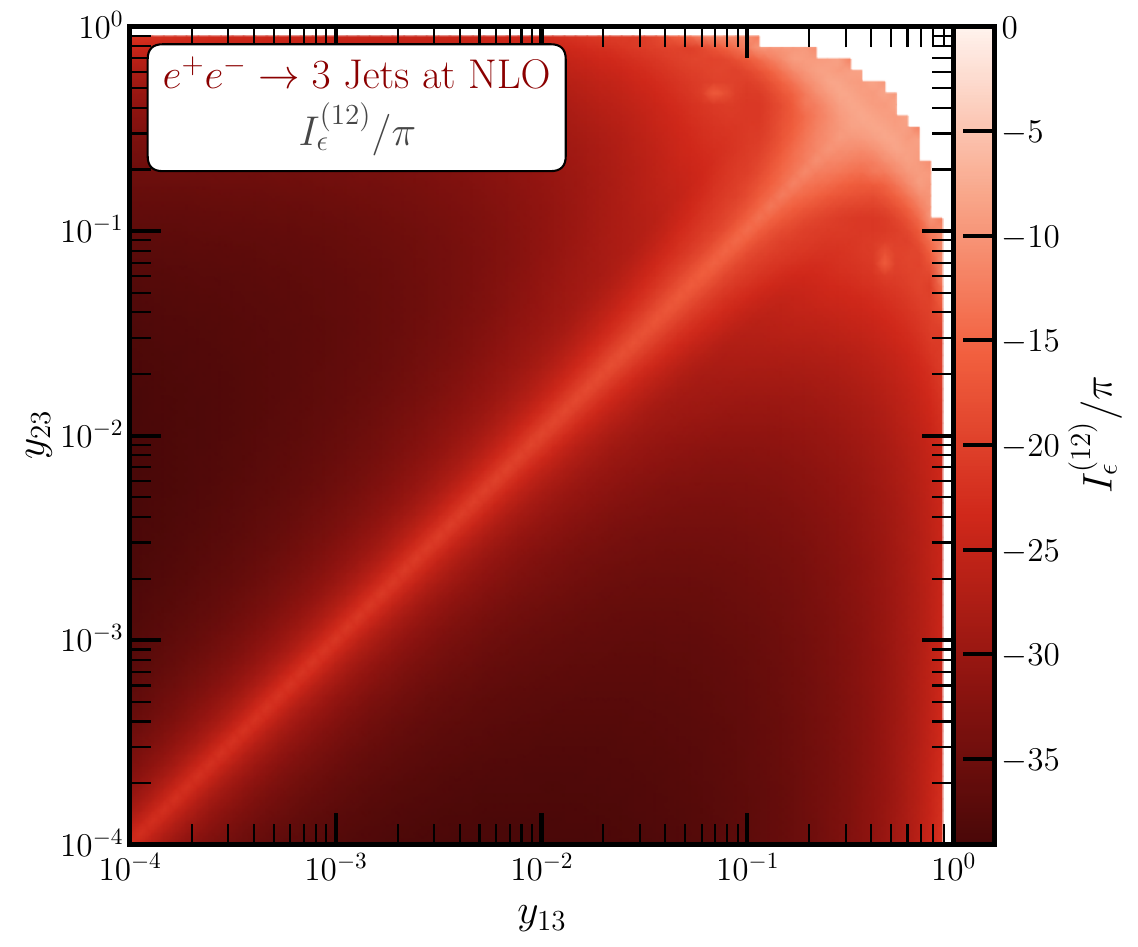}
    \caption{The results of integrating the soft remainder integral $I^{ij}_\epsilon/\pi$ of \Eq{soft_remainder}. Left: $(ij) = (13)$, Right: $(ij) = (23)$, Bottom: $(ij) = (12)$. }
    \label{fig:soft_integrals}
\end{figure}

We show these integrals for $I^{ij}_\epsilon$ in \Fig{soft_integrals}.
Note that $I^{12}_\epsilon$ is expected to be, and is, symmetric across the line $y_{13} = y_{23}$, as particles 1 and 2 are the $q\bar q$ pair and are thus interchangeable.
Likewise, $I^{13}_\epsilon$ and $I^{23}_\epsilon$ mirror each other for the same reason. 

\section{Phase Space Sampling}\label{app:phase_space}

A sampler draws $N$ points on $n$-parton phase space $\Pi$ from a sampling density $p(\Pi)$, defined with respect to the measure $d\Pi = 8\pi\,d\Phi_n$ of \App{matrix_elements}, and assigns each point the \emph{event weight}
\begin{align}\label{eq:event_weight}
w = \frac{|\M(\Pi)|^2}{p(\Pi)}\,.
\end{align}
The closer the sampling density is to the matrix element, the more efficient the sampler.
Thus, it is imperative to choose a sampler that best matches the matrix element structure.
There are a variety of strategies for doing this, from adaptive grids~\cite{Lepage:1977sw} to neural importance sampling~\cite{Bothmann:2020ywa,Gao:2020zvv,Heimel:2022wyj,Heimel:2023ngj}, but we will stick to two simple methods, as MC sampling is not the focus of this paper.

The simplest method is \emph{flat sampling}, using the constant density $p = 1/V_n$, where $V_n$ is the volume of the full $n$-parton phase space:
\begin{align}\label{eq:phase_space_volume}
V_n &= \int d\Pi = 8\pi\,(2\pi)^{4-3n}\left(\frac\pi2\right)^{n-1}\frac{Q^{2n-4}}{(n-1)!\,(n-2)!}.
\end{align}
Generically, this can be generated for $n$-parton configurations with the  RAMBO algorithm~\cite{Kleiss:1985gy}, though for three partons, one can simply draw Dalitz coordinates $(y_{13},y_{23})$ uniformly on the triangle $y_{13}+y_{23} < 1$.

The flat sampler is rather poor for QCD, as when $d$ is small, the matrix elements have soft and collinear logarithmic poles, causing the weights $w$ to blow up.
This motivates the use of a \emph{log sampler}, with the goal of choosing $p(\Pi)$ to mimic the pole structure of the matrix elements, inspired by the Catani-Seymour dipole formalism~\cite{Catani:1996vz}.

\begin{figure}
    \centering
    \includegraphics[width=0.49\linewidth]{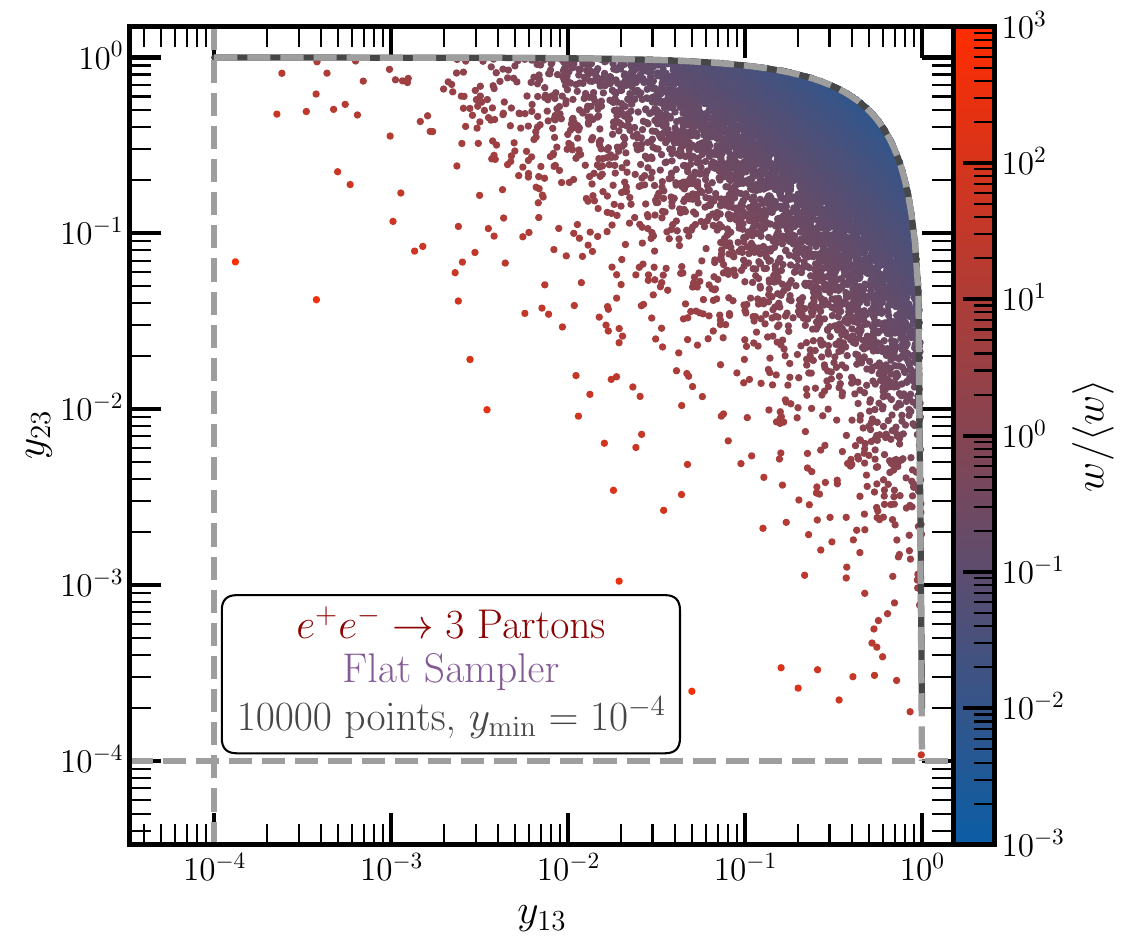}
    \includegraphics[width=0.49\linewidth]{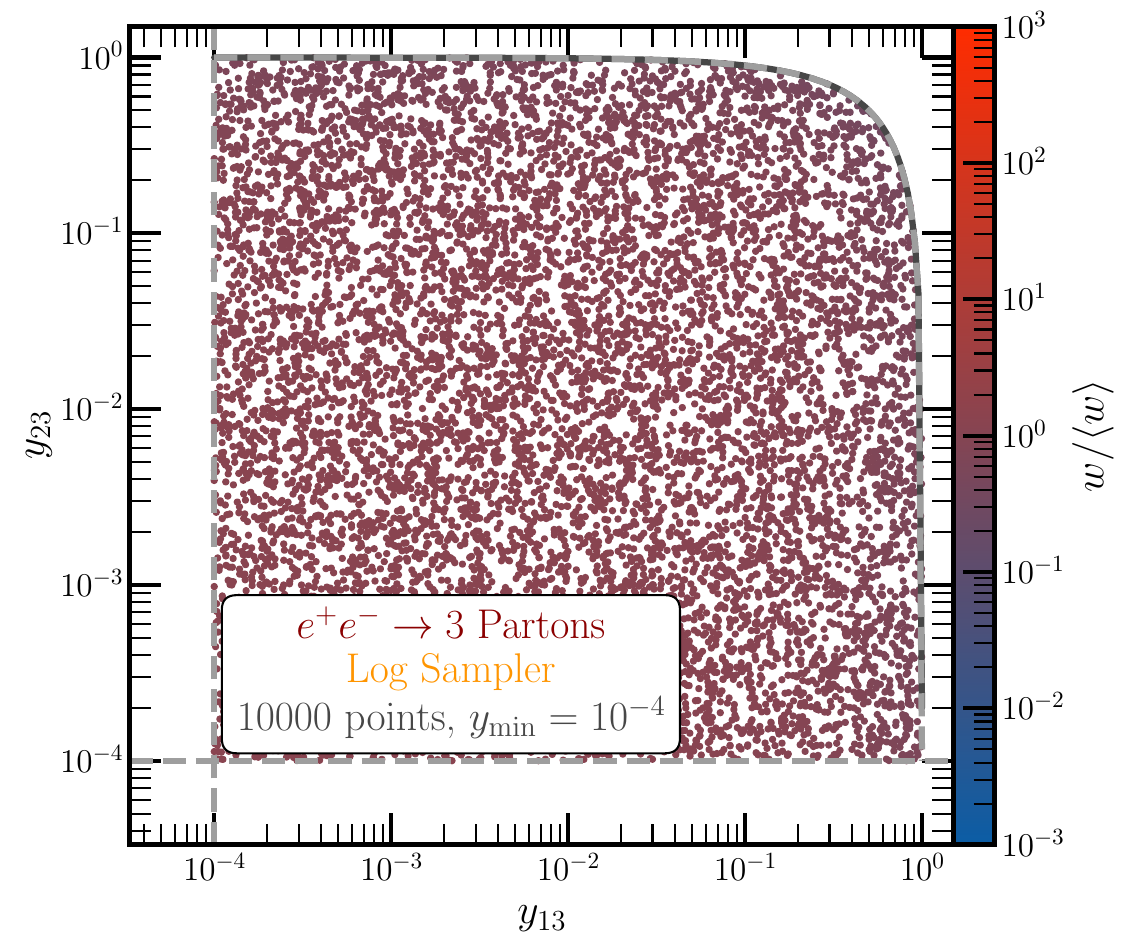}
    \caption{Three-parton points from (left) the flat sampler and (right) the log sampler, colored by $\log_{10}(w/\langle w\rangle)$ with $\langle w\rangle = \int d\Pi\,|{\cal M}|^2$ the mean weight. }
    \label{fig:phase_space_dalitz}
\end{figure}

The log sampler is recursive: starting from an $n$-parton configuration $\widetilde{\Pi}_0$, which we assume we can efficiently sample, we calculate the probability of a soft or collinear emission to produce the configuration $\Pi_1$.
These emissions are roughly uniform in the log of the emission angle or energy fraction.
Specifically, for sampling 3 partons, we begin with the trivial 2 parton emission, and calculate the probability of an emission in the soft and collinear limits, down to a scale $y_{\min}$.
We take $y_{\min} \sim 0.1x$ --- below this scale, events are incredibly unlikely to be resolved.
The probability is uniform in $\log(y_{13})$ and $\log(y_{23})$, giving:
\begin{align}
    p_1(\Pi_1) &= \frac{16\pi^2}{Q^2 \log^2(1/y_{\min})y_{13}y_{23}} \qquad \to \qquad w(\Pi_1) = \frac{\alpha_s C_F}{2\pi} \log^2(1/y_{\min}) (x_1^2 + x_2^2).
\end{align}
The weights are merely polynomial in the kinematics, and thus, much smaller than the flat sampler.
We show an example of the phase space coverage and weight distribution in \Fig{phase_space_dalitz}.

\begin{figure}
    \centering
    \includegraphics[width=0.45\linewidth]{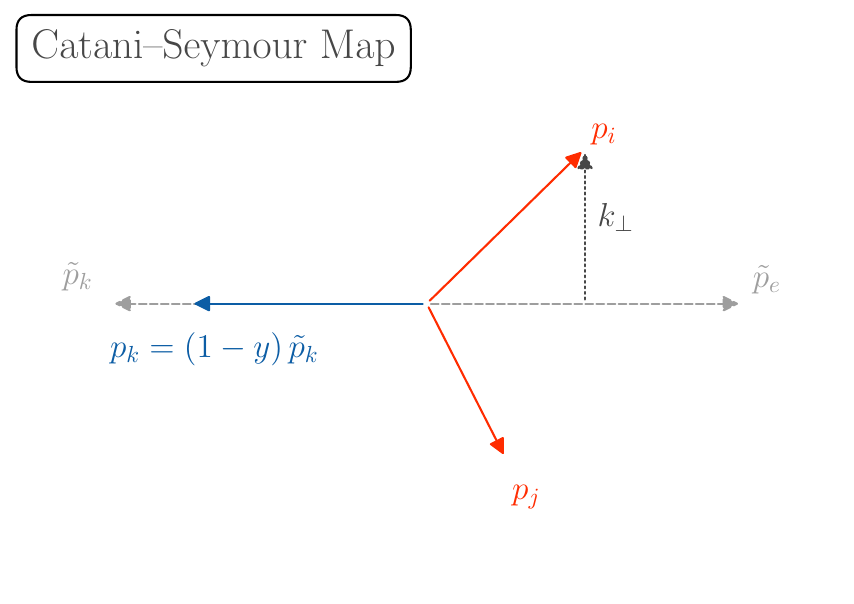}
       \includegraphics[width=0.45\linewidth]{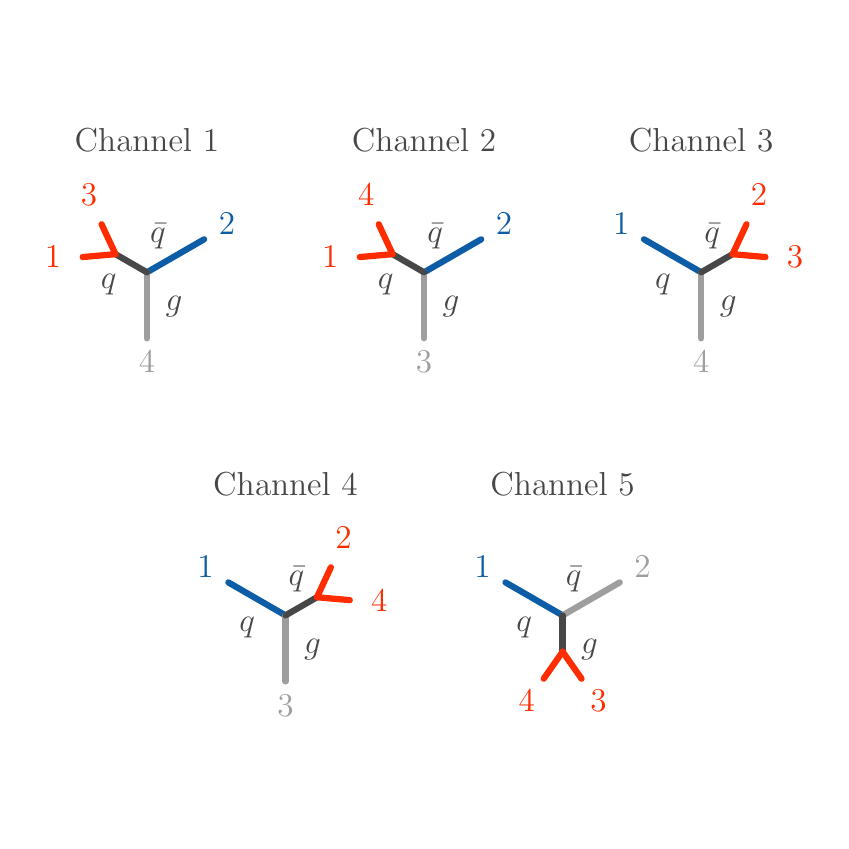}
    \caption{(Left) The map of \Eq{emission_map} in the rest frame of emitter and spectator: before the emission (gray, dashed) and after it, with the daughters in red and the spectator in blue. The spectator only shrinks along its direction, and the daughters carry $\pm k_\perp$. (Right) The five emission channels of the log sampler for four partons. }
    \label{fig:phase_space_map}
\end{figure}

For four partons, the Log Sampler draws a three-parton point $\widetilde\Pi$ and adds one emission to it, placed with the momentum map of the Catani--Seymour dipoles~\cite{Catani:1996vz}.
An emitter $\tilde p_e$ splits into daughters $p_i$ and $p_j$ while a spectator $\tilde p_k$ absorbs the recoil (\Fig{phase_space_map}):
\begin{align}\label{eq:emission_map}
p_i = z\,\tilde p_e+y(1-z)\,\tilde p_k+k_\perp\,,\qquad p_j = (1-z)\,\tilde p_e+yz\,\tilde p_k-k_\perp\,,\qquad p_k = (1-y)\,\tilde p_k\,.
\end{align}
Here, $k_\perp$ is orthogonal to $\tilde p_e$ and $\tilde p_k$ with $-k_\perp^{2} = z(1-z)\,y\,s_{ijk}$, where $s_{ijk}$ of \App{matrix_elements} equals $2\tilde p_e\cdot\tilde p_k$, and $\phi$ is the azimuth of $k_\perp$ about $\tilde p_e$ in the rest frame of $\tilde p_e+\tilde p_k$.
Every other parton is unchanged.
The inverse, $y = s_{ij}/s_{ijk}$, $z = s_{ik}/(s_{ik}+s_{jk})$, $\tilde p_k = p_k/(1-y)$ and $\tilde p_e = p_i+p_j-\frac{y}{1-y}\,p_k$, sends a collinear pair to $y \to 0$, and the measure factorizes exactly,
\begin{align}\label{eq:emission_measure}
d\Pi^{(4)} = d\Pi^{(3)}\,\frac{s_{ijk}}{16\pi^2}\,(1-y)\,dy\,dz\,\frac{d\phi}{2\pi}\,,\qquad 0 < y, z < 1\,,\quad 0 \leq \phi < 2\pi\,,
\end{align}
with $d\Pi^{(n)}$ the measure $d\Pi$ on $n$ partons.
We draw $\log y$ uniformly in $[\log y_\text{min},0]$ and $z$ and $\phi$ uniformly, so the density follows the collinear pole of the emitted pair.

A channel fixes which partons of the event are the daughters, the spectator and the untouched parton (\Fig{phase_space_map}), with the partons labeled as in the four-parton matrix elements of \Eqs{me_qqgg}{me_qqqq}.
There is one channel for every pair except $1$ and $2$.\footnote{No channel has $1$ and $2$ as daughters, so along $1\parallel2$ the weight grows as the $1/s_{12}$ of $\hat{\cal M}^2(3,4,1,2)$ in \Eq{me_qqqq}.
}
Channel $c$ has the density
\begin{align}\label{eq:channel_density}
p_c(\Pi) = p_\text{Log}(\tilde\Pi)\,\frac{16\pi^2}{s_{ijk}\,y\,(1-y)\,\log(1/y_\text{min})}\,,
\end{align}
with $\tilde\Pi$ and $y$ given by the inverse map for the daughters, spectator and untouched parton of $c$, and zero unless $y$ and every invariant $\tilde y_{ij}$ of $\tilde\Pi$ exceed $y_\text{min}$.
A channel draw whose $\tilde\Pi$ fails the cut has $w = 0$ and is counted in $N$.
Each event is drawn from one of the channels with equal probability, and its weight uses the density of the mixture~\cite{Kleiss:1994qy}:
\begin{align}\label{eq:mixture_density}
p(\Pi) =\sum_{c=1}^{5}p_c(\Pi) \,,
\end{align}
with every $p_c$ evaluated on every event, no matter which channel actually produced it.
Finally, one should be concerned about potential bias due to the $y_{\min}$ cut altering the distribution, as importance sampling is only unbiased as long as the distribution has support everywhere.
Since $y_{\min}$ scales with $d^2$, we expect these to largely be events that would have been cut anyways.
However, just to be absolutely safe, we take 95\% of events from the log sampler, and the rest from the flat sampler, so that the density is nowhere zero.

It is certainly possible to use a more sophisticated phase space sampler.
However, for simplicity, since phase space sampling is not the focus of our paper, we will stick to these simple samplers. 

\section{Matrix Elements}\label{app:matrix_elements}

Every matrix element is normalized to the Born cross section $\sigma_0$ of $e^+e^-\to q\bar q$, so that $d\sigma = \sigma_0\,|\M|^2\,d\Pi$ with $d\Pi = 8\pi\,d\Phi_n$ for $n$ partons and $d\Phi_n$ the Lorentz-invariant $n$-parton phase space,
\begin{align}
d\Phi_n = (2\pi)^4\delta^4\Big(Q-\sum_ip_i\Big)\prod_i\frac{d^3p_i}{(2\pi)^32E_i}\,.
\end{align}
In this normalization the two-parton Born is $|\M^{(0)}(q\bar q)|^2 = 1$ and $\int d\Pi = 1$ over two partons.
Every $|\M|^2$ is averaged over the orientation of the event relative to the beam, and the interference of the photon couplings to two different quark pairs, proportional to $e_qe_{q'}$, is left out, since it integrates to zero for observables blind to charge.
The invariants are the $s_{ij}$ of \Sec{unresme} and $y_{ij} = s_{ij}/Q^2$ of \Sec{three_jets}, with $s_{ijk} = s_{ij}+s_{ik}+s_{jk}$, and $N_C = 3$, $C_F = 4/3$, $C_A = 3$, $T_R = 1/2$, $n_f = 5$.

\subsection{Three Partons}

For $q(1)\bar q(2)g(3)$ with energy fractions $x_i = 2E_i/Q$,
\begin{align}\label{eq:me_qqg}
\left|\M_\text{R}(q\bar qg)\right|^2 =\frac{8\pi\alpha_sC_F}{Q^2}\,\frac{x_1^2+x_2^2}{(1-x_1)(1-x_2)}\,,\qquad d\Pi = \frac{Q^2}{16\pi^2}\,dx_1\,dx_2\,,
\end{align}
so that $d\sigma = \sigma_0\,\frac{\alpha_s}{2\pi}\,C_F\,\frac{x_1^2+x_2^2}{(1-x_1)(1-x_2)}\,dx_1\,dx_2$ over $0 < x_1, x_2 < 1 < x_1+x_2$.
The function $F$ of \Eq{virtqqg}, from the one-loop amplitude of Ellis, Ross and Terrano~\cite{Ellis:1980wv}, is
\begin{align}\label{eq:ert_finite}
F(y_{12},y_{13},y_{23}) &= C_F\left[\frac{y_{12}}{y_{12}+y_{13}} + \frac{y_{12}}{y_{12}+y_{23}} + \frac{y_{12}+y_{23}}{y_{13}} + \frac{y_{12}+y_{13}}{y_{23}}\right]\nonumber\\
&\quad+ \log y_{13}\left[C_F\,\frac{4y_{12}^2 + 2y_{12}y_{13} + 4y_{12}y_{23} + y_{13}y_{23}}{(y_{12}+y_{23})^2} + C_A\,\frac{y_{13}}{y_{12}+y_{23}}\right]\nonumber\\
&\quad+ \log y_{23}\left[C_F\,\frac{4y_{12}^2 + 2y_{12}y_{23} + 4y_{12}y_{13} + y_{13}y_{23}}{(y_{12}+y_{13})^2} + C_A\,\frac{y_{23}}{y_{12}+y_{13}}\right]\nonumber\\
&\quad- (2C_F - C_A)\,G(y_{12},y_{13},y_{23}) - C_A\,\frac{y_{13}^2+y_{23}^2+2y_{12}}{y_{13}y_{23}}\,R(y_{13},y_{23})\,,\nonumber\\
G(y_{12},y_{13},y_{23}) &= \frac{y_{12}^2+(y_{12}+y_{13})^2}{y_{13}y_{23}}\,R(y_{12},y_{23}) + \frac{y_{12}^2+(y_{12}+y_{23})^2}{y_{13}y_{23}}\,R(y_{12},y_{13}) + \frac{y_{13}^2+y_{23}^2}{y_{13}y_{23}(y_{13}+y_{23})}\nonumber\\
&\quad- 2\log y_{12}\left[\frac{y_{12}^2}{(y_{13}+y_{23})^2} + \frac{2y_{12}}{y_{13}+y_{23}}\right]\,,\nonumber\\
R(x,y) &= \log x\log y - \log x\log(1-x) - \log y\log(1-y) + \frac{\pi^2}{6} - {\rm Li}_2(x) - {\rm Li}_2(y)\,.
\end{align}

\subsection{Four Partons}

The tree-level four-parton matrix elements are assembled from the sub-antenna functions $a_4^0$, $\tilde a_4^0$, $b_4^0$ and $c_4^0$ of Ref.~\cite{Gehrmann-DeRidder:2005btv}, whose antenna functions are $A_4^0(1,3,4,2) = a_4^0(1,3,4,2)+a_4^0(2,4,3,1)$, $\tilde A_4^0$ the sum of the four $\tilde a_4^0$ of \Eq{me_qqgg}, $B_4^0$ the sum of the four $b_4^0$ of \Eq{me_qqqq}, and $C_4^0(1,2,3,4) = c_4^0(1,2,3,4)+c_4^0(1,4,3,2)$.
For $q(1)\bar q(2)g(3)g(4)$, with the factor $1/2$ for identical gluons,
\begin{align}\label{eq:me_qqgg}
\left|\M(q\bar qgg)\right|^2 = \frac12\,(8\pi\alpha_sC_F)(4\pi\alpha_s)\Big\{&N_C\left[a_4^0(1,3,4,2) + a_4^0(2,4,3,1) + a_4^0(1,4,3,2) + a_4^0(2,3,4,1)\right]\\
&- \frac{1}{N_C}\left[\tilde a_4^0(1,3,4,2) + \tilde a_4^0(2,4,3,1) + \tilde a_4^0(1,4,3,2) + \tilde a_4^0(2,3,4,1)\right]\Big\}\,.\nonumber
\end{align}
For $q(1)\bar q(2)q'(3)\bar q'(4)$, summed over the $n_f$ flavors of the second pair,
\begin{align}\label{eq:me_qqqq}
\hat\M^2(1,2,3,4) &= (8\pi\alpha_sC_F)(4\pi\alpha_s)\Big\{n_f\left[b_4^0(1,3,4,2) + b_4^0(2,3,4,1) + b_4^0(1,4,3,2) + b_4^0(2,4,3,1)\right]\nonumber\\
&\qquad\qquad- \frac{1}{N_C}\left[c_4^0(1,2,3,4) + c_4^0(1,4,3,2) + c_4^0(2,1,4,3) + c_4^0(2,3,4,1)\right]\Big\}\,,\nonumber\\
\left|\M(q\bar qq'\bar q')\right|^2 &= \frac14\left[\hat\M^2(1,2,3,4) + \hat\M^2(3,2,1,4) + \hat\M^2(1,4,3,2) + \hat\M^2(3,4,1,2)\right]\,,
\end{align}
where the average over exchanging the two quarks and the two antiquarks leaves the integral unchanged for observables that do not distinguish the quarks or their flavors and makes the matrix element positive at every point, and the $c_4^0$ terms are the interference of identical flavors.
Every four-parton event carries the sum $|\M(q\bar qgg)|^2+|\M(q\bar qq'\bar q')|^2$ of the two at the same momenta.
A sub-antenna function with arguments $(i,j,k,l)$ is the expression below for $a_4^0(1,3,4,2)$, $\tilde a_4^0(1,3,4,2)$ or $b_4^0(1,3,4,2)$ with the labels $1,3,4,2$ replaced by $i,j,k,l$, and for $c_4^0(1,2,3,4)$ with the labels $1,2,3,4$ replaced by $i,j,k,l$.
With $s_{1234} = Q^2$,
\begin{align}\label{eq:antenna_a}
&a_4^0(1,3,4,2) = \frac{1}{s_{1234}}\Bigg[\,\frac{2 s_{12}^{2} + 2 s_{12} s_{14} + 2 s_{12} s_{23} + s_{14}^{2} + s_{23}^{2}}{2 s_{13} s_{24} s_{34}} + \frac{\left(s_{12} - s_{34}\right) \left(2 s_{12}^{2} - 2 s_{12} s_{34} + s_{34}^{2}\right)}{2 s_{134} s_{13} s_{234} s_{24}}\nonumber\\
&\quad+ \frac{4 s_{12}^{2} + 3 s_{12} s_{23} - 3 s_{12} s_{34} + s_{23}^{2} - s_{23} s_{34} + s_{34}^{2}}{s_{134} s_{13} s_{24}} + \frac{3 \left(2 s_{12} + s_{14} + s_{23}\right)}{2 s_{13} s_{24}} + \frac{4 s_{12} + 3 s_{23} + 2 s_{24}}{s_{13} s_{34}}\nonumber\\
&\quad+ \frac{s_{34} \left(s_{12} + s_{23} + s_{24}\right)}{s_{134}^{2} s_{13}} - \frac{4 s_{12}^{2} - 3 s_{12} s_{24} - 6 s_{12} s_{34} + s_{24}^{2} + 3 s_{24} s_{34} + 3 s_{34}^{2}}{s_{134} s_{13} s_{234}} - \frac{6 s_{12} + 3 s_{23} + s_{24} - 2 s_{34}}{s_{134} s_{13}}\nonumber\\
&\quad+ \frac{2 s_{12}^{2} + 2 s_{12} s_{14} + 2 s_{12} s_{23} + s_{14}^{2} + 2 s_{14} s_{23} + s_{23}^{2}}{s_{134} s_{24} s_{34}} - \frac{4 s_{12} + s_{14} + s_{23} - s_{34}}{s_{134} s_{24}} + \frac{s_{12} + 2 s_{13} - 2 s_{14} - s_{34}}{s_{34}^{2}}\nonumber\\
&\quad- \frac{2 s_{14} \left(s_{12} s_{134} s_{24} - s_{12} s_{14} s_{234} - s_{14} s_{234} s_{23} - s_{14} s_{234} s_{24}\right)}{s_{134}^{2} s_{234} s_{34}^{2}} - \frac{2 s_{14} \left(s_{12} - s_{14} + 2 s_{24}\right)}{s_{134} s_{34}^{2}}\nonumber\\
&\quad- \frac{4 s_{12}^{2} + 2 s_{12} s_{14} + s_{14}^{2} - 2 s_{14} s_{24} + s_{24}^{2}}{s_{134} s_{234} s_{34}} - \frac{8 s_{12} s_{134} - s_{12} s_{34} + 2 s_{134} s_{23} + 2 s_{134} s_{24} - s_{23} s_{34} - s_{24} s_{34}}{s_{134}^{2} s_{34}}\nonumber\\
&\quad+ \frac{6 s_{12} + 3 s_{14} + s_{234} - 3 s_{24} - 3 s_{34}}{2 s_{134} s_{234}}\,\Bigg]\,,
\end{align}
\begin{align}\label{eq:antenna_atilde}
&\tilde a_4^0(1,3,4,2) = \frac{1}{s_{1234}}\Bigg[\,\frac{\left(s_{12} - s_{34}\right) \left(2 s_{12}^{2} - 2 s_{12} s_{34} + s_{34}^{2}\right)}{2 s_{134} s_{13} s_{234} s_{24}} + \frac{4 s_{12}^{2} + 3 s_{12} s_{23} - 3 s_{12} s_{34} + s_{23}^{2} - s_{23} s_{34} + s_{34}^{2}}{s_{134} s_{13} s_{24}}\nonumber\\
&\quad+ \frac{s_{12}^{3}}{s_{13} s_{24} \left(s_{13} + s_{23}\right) \left(s_{14} + s_{24}\right)} + \frac{s_{12} \left(2 s_{12} + s_{14}\right)}{2 s_{13} s_{24} \left(s_{13} + s_{23}\right)} + \frac{s_{12} \left(2 s_{12} + s_{23}\right)}{2 s_{13} s_{24} \left(s_{14} + s_{24}\right)}\nonumber\\
&\quad+ \frac{3 \left(2 s_{12} + s_{14} + s_{23}\right)}{2 s_{13} s_{24}} + \frac{s_{34} \left(s_{12} + s_{23} + s_{24}\right)}{s_{134}^{2} s_{13}} + \frac{2 s_{12}^{3}}{s_{134} s_{13} s_{234} \left(s_{13} + s_{23}\right)} + \frac{s_{34} \left(3 s_{12} - s_{24} - 2 s_{34}\right)}{s_{134} s_{13} s_{234}}\nonumber\\
&\quad+ \frac{s_{12} \left(2 s_{12} + s_{24} + s_{34}\right)}{s_{134} s_{13} \left(s_{13} + s_{23}\right)} - \frac{s_{23} + s_{24} - 2 s_{34}}{s_{134} s_{13}} + \frac{s_{12} \left(2 s_{12} + s_{14} + s_{34}\right)}{s_{13} s_{234} \left(s_{13} + s_{23}\right)} - \frac{2 s_{12} + 2 s_{14} - s_{24} - 2 s_{34}}{s_{13} s_{234}}\nonumber\\
&\quad+ \frac{2 s_{12}^{3}}{s_{13} \left(s_{13} + s_{14}\right) \left(s_{13} + s_{23}\right) \left(s_{14} + s_{24}\right)} + \frac{s_{12} \left(2 s_{12} + s_{24}\right)}{s_{13} \left(s_{13} + s_{14}\right) \left(s_{13} + s_{23}\right)} + \frac{s_{12} \left(2 s_{12} + s_{23}\right)}{s_{13} \left(s_{13} + s_{14}\right) \left(s_{14} + s_{24}\right)}\nonumber\\
&\quad+ \frac{2 s_{12} s_{134}^{2} + s_{12} s_{13}^{2} + s_{12} s_{13} s_{14} - 2 s_{134}^{2} s_{13} - 2 s_{134}^{2} s_{14} + s_{13}^{2} s_{23} + s_{13}^{2} s_{24} + s_{13} s_{14} s_{23} + s_{13} s_{14} s_{24}}{s_{134}^{2} s_{13} \left(s_{13} + s_{14}\right)}\nonumber\\
&\quad+ \frac{s_{12} - s_{34}}{s_{134} s_{234}} + \frac{1}{s_{134}}\,\Bigg]\,,
\end{align}
\begin{align}\label{eq:antenna_b}
b_4^0(1,3,4,2) = \frac{1}{s_{1234}}\Bigg[\,&\frac{s_{13} \left(s_{12} s_{14} - s_{13} s_{24} + s_{14} s_{23}\right)}{s_{134}^{2} s_{34}^{2}} - \frac{s_{13} \left(s_{12} s_{24} - s_{14} s_{23} + s_{24}^{2}\right)}{s_{134} s_{234} s_{34}^{2}} + \frac{s_{13} \left(s_{12} + s_{23}\right)}{s_{134}^{2} s_{34}}\nonumber\\
&+ \frac{s_{12} \left(s_{12} + 2 s_{13}\right)}{2 s_{134} s_{234} s_{34}} + \frac{s_{12}}{2 s_{134} s_{234}}\,\Bigg]\,,
\end{align}
\begin{align}\label{eq:antenna_c}
&c_4^0(1,2,3,4) = \frac{1}{s_{1234}}\Bigg[\,- \frac{s_{12} s_{13} s_{14}}{2 s_{123} s_{134} s_{23} s_{34}} - \frac{s_{13} s_{24} \left(s_{12} - s_{14}\right)}{2 s_{134} s_{234} s_{23} s_{34}} - \frac{s_{13} s_{24}^{2}}{2 s_{234}^{2} s_{23} s_{34}} - \frac{s_{12} s_{13}}{s_{123} s_{134} s_{23}}\nonumber\\
&\quad- \frac{s_{12}^{2} + s_{12} s_{14} + s_{12} s_{34} - s_{13} s_{24}}{2 s_{123} s_{234} s_{23}} + \frac{s_{123} s_{12}^{2} + s_{123} s_{12} s_{14} + s_{123} s_{12} s_{34} + s_{123} s_{13} s_{24} - s_{13} s_{234} s_{23}}{2 s_{123} s_{134} s_{234} s_{23}}\nonumber\\
&\quad+ \frac{s_{24} \left(s_{12} + s_{14}\right)}{s_{234}^{2} s_{23}} - \frac{s_{12} - s_{14}}{2 s_{123} s_{234}}\,\Bigg]\,.
\end{align}

\section{Two-Loop Results}\label{app:twoloop}

The cumulative thrust distribution of \Eq{thrust_subtraction}, up to power corrections in $\tau$ and with $L_0 = \log(1/\tau)$ and $\mu = Q$, is~\cite{Becher:2008cf,Kelley:2011ng,Hornig:2011iu}
\begin{align}\label{eq:thrust_cumulant}
|{\cal M}_0(\Pi_0|\tau)|^2 &= 1+\frac{\alpha_s}{2\pi}C_F\left(-2L_0^2+3L_0-1+\frac{\pi^2}{3}\right)\\
&\quad+\left(\frac{\alpha_s}{2\pi}\right)^2\Bigg[C_F^2\left(2L_0^4-6L_0^3+\left(\frac{13}{2}-2\pi^2\right)L_0^2+\left(-\frac{9}{4}+2\pi^2-4\zeta_3\right)L_0\right.\nonumber\\
&\hspace{3cm}\left.+1-\frac{3}{8}\pi^2+\frac{5}{36}\pi^4-6\zeta_3\right)\nonumber\\
&\qquad+C_FC_A\left(-\frac{11}{3}L_0^3+\left(-\frac{169}{36}+\frac{\pi^2}{3}\right)L_0^2+\left(\frac{57}{4}-6\zeta_3\right)L_0-\frac{61}{12}-\frac{53}{108}\pi^2+\frac{11}{360}\pi^4+\frac{71}{3}\zeta_3\right)\nonumber\\
&\qquad+C_Fn_fT_R\left(\frac{4}{3}L_0^3+\frac{11}{9}L_0^2-5L_0+\frac{1}{3}+\frac{7}{27}\pi^2-\frac{16}{3}\zeta_3\right)\Bigg]+{\cal O}(\alpha_s^3)\,.\nonumber
\end{align}

It remains to find the logarithms of the second term of \Eq{thrust_subtraction} at two loops.
We expand $S(d^2) = \delta(d^2)+S^{(1)}(d^2)+S^{(2)}(d^2)+\cdots$, where the superscript $(n)$ is the term at order $\alpha_s^n$, and correspondingly for $\tilde S$, $H$ and $J$ respectively.
Expanding the integral through order-$\alpha_s^2$, we have 
\begin{align}
|{\cal M}_0(\Pi_0|d)|^2&=|{\cal M}_0(\Pi_0|\tau)|^2+\left(1+H^{(1)}(Q^2)-\frac{\alpha_s}{2\pi}\frac{\beta_0}{\epsilon}\left(
\frac{\mu^2}{Q^2}
\right)^\epsilon\right)\int dx\,\Theta(d^2-x)\left[
S^{(1)}(x)-\tilde S^{(1)}(x)
\right]\\
&\hspace{-1cm}+2\int dx\, dy\,\Theta(d^2-x-y)
\,J^{(1)}(x)\left(S^{(1)}(y)-\tilde S^{(1)}(y)\right)+\int dx\,\Theta(d^2-x)\left[
S^{(2)}(x)-\tilde S^{(2)}(x)
\right]+\nonumber\cdots\,.
\end{align}
Here, we have explicitly included the contribution from the scale dependence of the coupling through the coefficient of the one-loop $\beta$-function $\beta_0$, with
\begin{align}
\beta_0 = \frac{11}{6}C_A-\frac{2}{3}\,n_fT_R\,.
\end{align}

First, the cumulative one-loop residual soft function is
\begin{align}
\int_0^{d^2} dx\left[
S^{(1)}(x)-\tilde S^{(1)}(x)
\right]&=\frac{4\alpha_sC_F}{\pi}\mu^{2\epsilon}\frac{1}{\Gamma(1-\epsilon)}\int k_\perp^{-1-2\epsilon}dk_\perp\int_0^{\pi/2}\frac{d\theta}{\sin\theta}\\
&\hspace{2cm}\times\left[
\Theta\left(
d^2-k_\perp\frac{2Q}{\sin\theta} \left(
1-\cos\frac{\theta}{2}\right)
\right)-\Theta\left(
d^2- k_\perp\frac{Q}{\sin\theta} \sin^2\frac{\theta}{2}
\right)
\right]\nonumber\\
&=\frac{\alpha_s C_F}{2\pi}\left(\frac{\mu^2Q^2}{4d^4}\right)^\epsilon\frac{1}{\Gamma(1-\epsilon)}\frac{2}{\epsilon^2}\nonumber\\&\hspace{1cm}\times\left[1-(2-\sqrt{2})^\epsilon\left(2F_1\left(\epsilon,2(1+\epsilon),\epsilon,1+\epsilon,1-\frac{1}{\sqrt{2}},\frac{2-\sqrt{2}}{4}\right)\right.\right.\nonumber\\&\hspace{4cm}\left.\left.-F_1\left(\epsilon,2(1+\epsilon),1+\epsilon,1+\epsilon,1-\frac{1}{\sqrt{2}},\frac{2-\sqrt{2}}{4}\right)\right)\right]\nonumber\\
&=\frac{\alpha_sC_F}{2\pi}\left(\frac{\mu^2Q^2}{4d^4}\right)^\epsilon\left(
(-0.78500019563...)+(0.81308593807...)\epsilon+{\cal O}(\epsilon^2)
\right)\,.
\nonumber
\end{align}
$F_1(a,b,b',c,x,y)$ is an Appell function, a multivariable hypergeometric function.  The expansion in $\epsilon$ can be performed with a tool like {\tt MultiHypExp} \cite{Bera:2022ecn,Bera:2023pyz}, but here we have just directly integrated the $\epsilon$-expanded integrand.
The term at order-$\epsilon$ can be written exactly in terms of logarithms, dilogarithms, and trilogarithms, but is extremely unwieldy so we will not report it here. The terms written here are then sufficient to determine the logarithmic contributions to the residual soft function.

The product of the hard and residual soft function is
\begin{align}
&H^{(1)}(Q^2)\int dx\,\Theta(d^2-x)\left[
S^{(1)}(x)-\tilde S^{(1)}(x)
\right] \\
&\hspace{1cm}=\left(
\frac{\alpha_s C_F}{2\pi}
\right)^2\left(
\frac{\mu^2}{2d^2}
\right)^{2\epsilon}\left(
-\frac{2}{\epsilon^2}-\frac{3}{\epsilon}-8+\frac{7}{6}\pi^2
\right)\left(
(-0.78500019563...)+(0.81308593807...)~\epsilon+{\cal O}(\epsilon^2)
\right)\,.\nonumber
\end{align}
The convolution of the jet and residual soft function is
\begin{align}
&2\int dx\, dy\,\Theta(d^2-x-y)
\,J^{(1)}(x)\left(S^{(1)}(y)-\tilde S^{(1)}(y)\right)\\
&\hspace{1cm}=\left(
\frac{\alpha_sC_F}{2\pi}
\right)^2\left(
\frac{\mu^4Q^2}{8 d^6}
\right)^\epsilon\left(
\frac{4}{\epsilon^2}+\frac{3}{\epsilon}+7-\frac{7}{3}\pi^2
\right)\left(
(-0.78500019563...)+(0.81308593807...)~\epsilon+{\cal O}(\epsilon^2)
\right)\nonumber\,.
\end{align}
By consistency demanding that divergences cancel, the two-loop residual soft function takes the form
\begin{align}
&\int dx\,\Theta(d^2-x)\left[
S^{(2)}(x)-\tilde S^{(2)}(x)
\right]\\
&\hspace{0.5cm}=\left(
\frac{\alpha_s}{2\pi}
\right)^2C_F\left(
\frac{\mu^2 Q^2}{4d^4}
\right)^{2\epsilon}
\left[\frac{2C_F}{\epsilon^2} \left(
(0.78500019563...)-(0.81308593807...)~\epsilon
\right)-\frac{\beta_0}{\epsilon}\,(0.78500019563...)+{\cal O}(\epsilon^0)
\right]\,.\nonumber
\end{align}

\bibliography{refs}

\end{document}